\pdfoutput=1
\documentclass[a4paper, 11pt]{article}
\usepackage{jheppub, amssymb, amsmath, graphicx, hyperref, color}
\usepackage{multirow, tabularx, arydshln, slashed, orcidlink,empheq} 
\usepackage[T1]{fontenc}
\definecolor{nicered}{rgb}{.7,.1,.1}
\definecolor{nicegreen}{rgb}{.1,.5,.1}
\definecolor{darkblue}{rgb}{0,0,.5}
\hypersetup{colorlinks, citecolor=nicegreen,linkcolor=nicered, urlcolor=darkblue}
\definecolor{lightgray}{gray}{0.6}

\newcommand{\dd}{\mathrm{d}}

\newcommand{\detp}{\mathop{\det}\nolimits^{\prime}}

\newcommand{\Spp}{S^{\prime\prime}}

\newcommand{\rhot}{\bar \rho}

\newcommand{\orcid}[1]{\href{https://orcid.org/#1}{\textcolor[HTML]{A6CE39}{\aiOrcid}}}

\usepackage{tikz}
\usetikzlibrary{arrows.meta,decorations.pathreplacing}
\definecolor{cGa}{RGB}{0,130,90}    
\definecolor{cGb}{RGB}{30,90,200}   
\definecolor{cBr}{RGB}{225,125,0}   
\definecolor{cZ} {RGB}{200,30,60}   
\definecolor{cC} {RGB}{120,50,170}  

\author[a, b]{Miha Nemevšek \orcidlink{0000-0003-1110-342X}}
\emailAdd{miha.nemevsek@ijs.si}
\affiliation[a]{\normalsize \it  Faculty of Mathematics and Physics, University of Ljubljana, 
Jadranska 19, 1000 \\ Ljubljana, Slovenia}
\affiliation[b]{\normalsize \it  Jo\v zef Stefan Institute, Jamova 39, 1000 Ljubljana, Slovenia}

\author[a,b]{Nikiša Plešec \orcidlink{0009-0003-0302-5780}}
\emailAdd{nikisa.plesec@ijs.si}

\author[b,c,d]{Lorenzo Ubaldi \orcidlink{0000-0002-9567-9719}}
\emailAdd{lorenzo.ubaldi@ijs.si}
\affiliation[c]{\normalsize\it
Theoretische Natuurkunde and IIHE, Vrije Universiteit Brussel, \\
Pleinlaan 2, B-1050 Brussels, Belgium}
\affiliation[d]{\normalsize\it
Institute for Fundamental Physics of the Universe (IFPU), \\ Via Beirut 2, 34014 Trieste, Italy}

\title{False Vacuum Decay in $D$ Dimensions: Higher Orders in the Thin Wall Expansion}

\date{\today}

\abstract{
  We revisit the instanton approach to computing the false vacuum decay rate
  for the canonical linearly displaced quartic potential in the thin wall limit in 
  $D$ dimensions.
  At one loop, we obtain analytic expressions for the fluctuations of generic 
  multipoles at higher orders in the thin wall expansion in any $D$ 
  and compute the renormalized determinant using the Mellin transform, which clearly 
  separates short and long wavelength modes.
  We recover the previously known infrared contributions from the low multipoles and 
  calculate the dominant and subleading power corrections from the ultraviolet 
  fluctuations resolving the bubble wall with four complete orders in the thin wall expansion.
  We discuss the renormalization of the parameters and the action in any $D$, and show
  which logarithms remain.
  We find an improved zero-mode removal procedure that works with higher order fluctuations.
  We give explicit analytic decay rates in $D=2,3,4$ and provide numerical fits extending 
  beyond the thin wall.
}

\begin{document}

\graphicspath{{figures/}{./}}

\maketitle

\newpage

%
%
\section{Introduction}

Physical systems may undergo a first order phase transition if there exist multiple
minima in the (free) energy landscape and the system is initially in a metastable state 
with a higher energy.
In field theory, a scalar field can be found in a local minimum of a scalar potential, 
the false vacuum (FV), and quantum or thermal fluctuations may eventually bring it to 
the global minimum, which is the true vacuum (TV).
In this work, we consider tunneling in quantum field theory (QFT) at zero
temperature, although our results are applicable to thermal transitions as well.

The physical quantity of interest is the FV decay rate per unit volume, also known as the 
nucleation rate, which is usually written schematically as $\Gamma / V = A \, e^{-B}$.
Pioneering works on the nucleation rate are due to Langer~\cite{Langer:1967ax, Langer:1969bc}
and Kobzarev et al.~\cite{Kobzarev:1974cp}.
Coleman~\cite{Coleman:1977py}, along with Callan~\cite{Callan:1977pt}, provided a precise
QFT formulation in Euclidean space-time that is still widely adopted today.
The Euclidean path integral is dominated by the bounce, a saddle point satisfying 
$\delta S/\delta \phi = 0$.
The action at the extremum gives the leading contribution to the exponent $B$.
The first quantum correction~\cite{Callan:1977pt} is the one-loop functional determinant;
see also~\cite{Coleman:1985rnk, Dunne:2007rt, Dunne:2008saalburg, Devoto:2022qen}.
It gives the dimensionful prefactor $A$ that accounts for the quantum fluctuations
around the bounce and is normalized to the FV.
This is a more involved calculation, with a few closed form solutions such as the 
Fubini-Lipatov~\cite{Isidori:2001bm, Chigusa:2017dux, Andreassen:2017rzq}, 
thin wall~\cite{thinwall}, and quartic-quartic potential~\cite{Guada:2020ihz}.
In practice, one often computes only the tree level bounce action, which gives the
leading part of the exponent and is now automated by several public
tools~\cite{Guada:2018jek, Guada:2020xnz, Wainwright:2011kj, Masoumi:2016wot,
Athron:2019nbd, Chigusa:2019wxb, Sato:2019wpo}.
Then $A$ is usually estimated by na\"ive dimensional analysis: $\Gamma/V$ has dimension 
$({\rm mass})^D$, so $A \sim m^D$, where $m$ is a typical scale of the problem,
e.g., the mass of the scalar that carries the bounce, evaluated at the FV.
While this sounds reasonable, the na\"ive guess can be off by many orders of magnitude
in the thin wall limit when the two vacua are nearly degenerate.

Computing $A$ properly is harder, and few public tools attempt
it:~\texttt{BubbleDet}~\cite{Ekstedt:2023sqc} treats scalar fluctuations and a diagonal
subset of gauge fluctuations, while ELVAS computes the decay rate for the Standard Model
(SM)~\cite{Chigusa:2017dux, Chigusa:2018uuj, Baratella:2024hju}.
There have been several calculations in the literature that have gone beyond 
guesswork.
Some of these were based on an effective description of the fluctuations of 
the bubble wall~\cite{Gunther_1980, Voloshin:1985id, Garriga:1993fh, Voloshin:2004pb}, 
while others considered the underlying scalar field theory and computed the 
fluctuations around the bounce, either analytically or numerically~\cite{
konoplich1980, konoplich1983, kiselev1984, konoplich1985, konoplich1986, 
konoplich1987, kiselev1986, munster2000, munster2000preprint, munster2003, 
alford1993b, strumia1999a, strumia1999b, moss2002, Dunne:2005rt, Hur:2008yg, 
Garbrecht:2015oea, thinwall}.
The fluctuations around the thin wall bounce were studied in 
$D = 3$~\cite{munster2000} and in $D = 2$~\cite{munster2000preprint, munster2003}, 
where the result of Voloshin~\cite{Voloshin:1985id} was recovered explicitly 
at one loop.
Using an ansatz for the field expansion similar to that of~\cite{munster2000}, 
the exponent $B$ was computed analytically in the thin wall expansion up to 
${\cal O}(\Delta^4)$~\cite{thinwall, thintothick}, and the prefactor $A$ was 
computed at leading order in $D = 3, 4$~\cite{thinwall}.
Here, $\Delta$ is the dimensionless parameter that controls the tilt of the potential
and correspondingly the energy density difference between the two vacua.

In this work, we build on Ref.~\cite{thinwall} and extend it in several directions
that clarify, in particular, the separation between infrared (IR) and ultraviolet (UV) 
contributions.
We use a method based on integration by parts for the radial equations of each 
multipole and a Mellin transform for the sum over multipoles.
It allows us to push to higher orders and calculate $\ln A$ analytically from the 
leading $\Delta^{1-D}$ up to (and including) $\Delta^{4-D}$ in the thin wall expansion 
in generic $D$, and we work it out explicitly for $D = 2, 3, 4$.
Comparing our analytic decay rate to the na\"ive dimensional analysis estimate, 
we find that the latter can be significantly off.

In the thin wall limit, there is a large separation between the two physical scales: 
the large bubble radius and the small wall thickness.
The fluctuations on the scale of the bubble radius can be studied without knowing much 
about the underlying microscopic theory, by considering the fluctuations of the bubble 
wall~\cite{Gunther_1980, Voloshin:1985id, Garriga:1993fh, Voloshin:2004pb}.
In this description, the surface tension and the energy density difference between the 
two vacua are physical inputs, which already include radiative 
corrections~\cite{Voloshin:1985id, Voloshin:2004pb}.
We reproduce the known powers of $\Delta$ multiplying the exponential, which were obtained 
in these works, by considering only the IR part of the fluctuations that enter the 
calculation of $A$.
Here we are interested in computing the decay rate directly in terms of the parameters of 
the scalar potential.
We shall see that the dominant contribution to the determinant comes from fluctuations on 
the scale of the wall thickness, which are sensitive to the underlying microscopic theory.
The proper calculation of $A$ requires regularization and renormalization of ultraviolet 
divergences.
While this was clearly understood in the seminal paper~\cite{Callan:1977pt}, general tools 
for carrying out the calculations on radially symmetric backgrounds were developed 
later~\cite{Baacke:2003uw, Dunne:2005rt, Dunne:2006ct, Baratella:2025dum}.

There are two expansions involved in our calculation of the decay rate: one is the
semi-classical expansion in small $\hbar$ and the other is the thin wall expansion in
$\Delta$, the potential difference between TV and FV.
For the former, we do not go beyond the original work of Ref.~\cite{Callan:1977pt}, 
$\Gamma / V = A e^{-B/\hbar}(1+{\cal O}(\hbar))$, meaning that our result is valid up to 
one-loop order in quantum field theory.
For the latter, we have computed both $A$ and $B$ analytically up to fourth order.
Higher orders in the thin wall expansion are useful not only for precision: the result
remains a good analytic approximation~\cite{thintothick} well outside the thin wall regime,
which is relevant for supercooled phase transitions~\cite{Baratella:2018pxi,
Levi:2022bzt, Kierkla:2023von, Christiansen:2025xhv}.
We also find that the $\Delta$ dependence of the rate differs between even and odd
dimensions, with different power law behaviors, which fixes the powers to include in
numerical fits~\cite{Dine:1992wr, Adams:1993zs, Sarid:1998sn, Helmboldt:2019pan,
Levi:2022bzt, Bian:2025yfj}.

The calculation of $A$ at finite temperature is not much different from our setup here, 
and many of the methods we develop are applicable there as well. 
We leave a detailed study of finite temperature effects to dedicated future work.
Our analytic results for the decay rate are relevant to the study of first order phase 
transitions in cosmological and laboratory settings.

The discovery of gravitational waves (GW)~\cite{LIGOScientific:2016aoc, 
LIGOScientific:2017ycc, LIGOScientific:2025slb} from point sources has spurred 
interest in the possible stochastic signal from phase transitions~\cite{Caprini:2024hue}, 
which could arise from the collision of bubbles of nearly true vacua in the early universe.
The prediction of GW spectra follows~\cite{Kosowsky:1992vn, Huber:2008hg, Hindmarsh:2017gnf, 
Hindmarsh:2019phv} from the microscopic physics, where the nucleation rate and its derivative 
serve as inputs for numerical templates.
Several public codes handle phase transitions in cosmology~\cite{Wainwright:2011kj,
Ertas:2021xeh, Basler:2024aaf, Athron:2024xrh, Brdar:2025hxw, Costa:2025pew, Wu:2026sgx,
Zeng:2026zqn}, and semi-analytical expansions such as the thin to
thick~\cite{thintothick} one, used in \texttt{PT2GWFinder}~\cite{Brdar:2025hxw}, are
accurate enough for this purpose~\cite{Rosauro-Alcaraz:2026kyj} while speeding up parameter
scans.
One also employs the Euclidean action in $D = 2,3$ when considering nucleation on 
dimensionally reduced topological defects in the early universe, such as domain 
walls~\cite{Blasi:2022woz, Agrawal:2023cgp} and cosmic strings~\cite{Blasi:2024mtc}.

There has been an increasing amount of activity related to studying vacuum decay in the 
lab~\cite{rutkevich1999decay, Szasz-Schagrin:2022wkk, Lagnese:2021grb, Lencses:2022sfa, 
Lagnese:2023xjg, Zhu:2024dvz, Zenesini:2023afv, Moss:2025fpg, Pavesic:2026yiz, Vodeb:2024tvo}.
These works cover a wide range of physical applications, from cold atoms to condensed 
matter systems.
While the language and methods of treating false vacuum decay vary across different 
fields, the QFT decay rates are often used to cross-check the results from other methods.
One frequently used benchmark is the one by Voloshin~\cite{Voloshin:1985id} 
in $D = 2$, where the decay rate is given in terms of the physical kink mass 
and the energy density difference between the two vacua.
Both of these quantities can be determined independently of the decay 
rate~\cite{Szasz-Schagrin:2022wkk}.
Our results provide complementary benchmarks for such comparisons since 
we compute the decay rate directly in terms of the parameters of the 
scalar potential and include higher orders in the thin wall expansion.

Our main focus is on the simplest model that exhibits the phenomenon: a single real scalar
field with a double well quartic potential $\propto (\phi^2 - v^2)^2$, to which we add a
linear term that tilts it and breaks the degeneracy of the two
vacua~\cite{Coleman:1977py}.
Some of the methods developed here can be directly applied to other setups as well.
For example, the calculation of the counterterms in the $\overline{\rm MS}$ scheme via 
the one-loop effective potential can be generalized to models with a larger field content.
Moreover, we discuss a novel, generic zero-mode removal procedure, which we found to 
be useful in cases with subtle infinities in the Jacobians, as is the case with 
scale invariance. 
The latter is relevant to the calculation of electroweak vacuum stability in the Standard 
Model~\cite{Isidori:2001bm, Andreassen:2017rzq, Chigusa:2017dux, Baratella:2024hju}.

The paper is organized as follows.
In section~\ref{sec:recipe} we review the definition of the decay rate in $D$ dimensions 
and the relevant parts of the calculation.
In section~\ref{sec:bounce} we briefly discuss the thin wall construction of the 
bounce field profile and the associated action, first at tree level and then at 
one loop.
The one-loop counterterms cancel the UV poles of the determinant, and the running 
of the action cancels its explicit scale dependence.
In section~\ref{sec:fluctuations} we discuss the fluctuations in the Gel'fand-Yaglom 
hyper-orbital decomposition, review the IR and UV parts, rederive and simplify some 
previous results, and extend them to include new subdominant parts.
In section~\ref{sec:ZeroRem} we present a generic procedure for removing the translational
zero modes, based on a deformation of the orbital quantum number, which avoids the
subtleties of the collective coordinate Jacobian.
In section~\ref{sec:sums} we perform the sum over multipoles: we first reproduce 
the known infrared powers of $\Delta$, then set up the regularization of the 
full sum, and finally evaluate it with a Mellin transform, which turns the thin 
wall expansion into a residue calculation and makes the infrared or ultraviolet 
origin of every term explicit.
In section~\ref{sec:results} we assemble the renormalized sums into closed form rates for
$D = 2, 3, 4$ and give numerical fits that remain accurate away from the thin wall limit.
We conclude in section~\ref{sec:conclusions} and leave technical details to the appendices.

%
%
\section{Scalar potential and decay rate} \label{sec:recipe}

A prototypical scenario for studying false vacuum decay consists of a single real 
scalar field with a quartic double-well potential
plus a linear tilt~\cite{thinwall}
\begin{equation} \label{eq:Potentialold}
  V(\phi) = \frac{\lambda}{8} \left( \phi^2 - v^2 \right)^2 + 
  \lambda v^3 \Delta \left(\phi - v \right) \, .
\end{equation}
The linear offset is controlled by the parameter $\Delta$, which breaks the degeneracy 
of the two vacua.
We study this potential in $D$ Euclidean spacetime dimensions, and we take our parameters 
$(\lambda, v, \Delta)$ to be real and positive without loss of generality.
The mass dimensions of $\lambda$ and $v$ depend on $D$, while $\Delta$ is
always dimensionless and controls the energy difference between the TV and FV.
When $\Delta \ll 1$, the two vacua are nearly degenerate, and we are in the thin wall limit.
In this parametrization, $\Delta$ goes from 0 up to $\Delta_{\rm max} = 3^{-3/2}$, where 
the FV merges with the maximum into an inflection point.
For larger $\Delta > \Delta_{\rm max}$, only one minimum remains and no tunneling takes 
place.

The key object to consider is the Euclidean bounce action. 
For the tunneling problem under consideration, the bounce is $O(D)$ 
symmetric~\cite{Coleman:1977th} in $D$ dimensions, so its action can be written as
\begin{align}
  S[\phi] &= \Omega \int_0^\infty {\rm d}\rho \ \rho^{D-1} \left(
  \frac{1}{2} \left( \frac{{\rm d} \phi}{{\rm d}\rho} \right)^2 + V(\phi) \right) \, , 
  & \Omega &= \frac{2\pi^{D/2}}{\Gamma(D/2)} \, ,
\end{align} 
where $\rho$ is the Euclidean radial coordinate, and the bounce action is understood 
relative to the FV $S = S[\phi_b] - S[\phi_{\rm FV}]$.
It is useful to trade the parameters $(\lambda,v)$ in the potential with
\begin{align} \label{eq:mlambardef}
  m^2 &\equiv \lambda v^2 \, , & \bar\lambda &\equiv m^{D-4} \lambda \, .
\end{align}
The advantage of this re-parametrization is that $m$ always has mass dimension one, and 
the $\bar \lambda$ coupling is dimensionless in any $D$.
We further rescale the scalar field and coordinate to their dimensionless variants
$\varphi$ and $\bar \rho$ as
\begin{align}
  \varphi &= \frac{\phi}{v} = \sqrt{\bar\lambda} \, \frac{\phi}{m^{D/2-1}} \, , & 
  \bar \rho &= m \rho \, .
\end{align}
In terms of these, the action then becomes
\begin{align}
  S &=  \frac{1}{\bar \lambda} \, \Omega \int_0^\infty {\rm d}\bar\rho \ \bar\rho^{D-1} 
  \left( \frac{1}{2} \left( \frac{{\rm d} \varphi}{{\rm d}\bar\rho} \right)^2 - 
  \frac{1}{4} \varphi^2 + \frac{1}{8} \varphi^4 + \Delta \varphi \right) \, .
\end{align}
With the rescaled variables, the action only depends on the dimensionless $\bar \lambda$ 
and $\Delta$.
This holds for any $D$ and $\Delta$, not just in the thin wall limit, and it 
simultaneously suggests a dimensionless version of the potential
\begin{align} \label{eq:barV}
  V &= \frac{m^D}{\bar\lambda} \bar V \, , & 
  \bar V &= - \frac{1}{4} \varphi^2 + \frac{1}{8} \varphi^4  + \Delta \varphi \, ,
\end{align} 
where we dropped the constant terms that play no role in this study. 
$\bar V$ makes it explicit that the potential energy difference between FV and TV 
is controlled solely by $\Delta$.

\begin{figure}[!ht]
  \centering
  \includegraphics[width=0.75\linewidth]{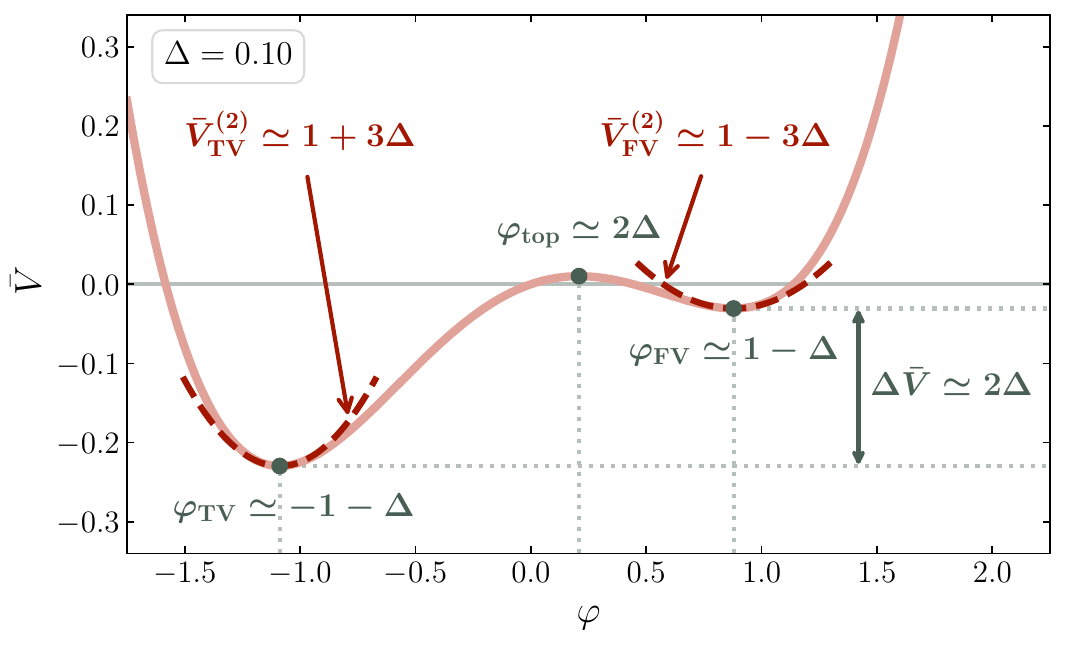}
  \caption{
  With our convention, the potential has the FV on the right and the TV on the 
  left, separated by a barrier.
  The potential energy difference between FV and TV is proportional to $\Delta$ 
  in the thin wall approximation.
  We use $V^{(2)} \equiv {\rm d}^2 V/{\rm d}\phi^2$ for the second derivative.}
  \label{fig:potential}
\end{figure}

The FV decay rate at one loop reads~\cite{Callan:1977pt}
\begin{equation} \label{CCGammaHere}
  \frac{\Gamma}{V} = \left( \frac{S}{2 \pi} \right)^{D/2} 
  \left\vert \frac{\detp S^{\prime \prime}}{\det S^{\prime \prime}_{\rm FV}} 
  \right \vert^{-1/2} e^{-S_R} \, .
\end{equation}
Here, $S$ is the tree level bounce action, and $S_R$ is the renormalized one that 
contains the one-loop counterterms and the running couplings, which characterize 
the UV infinities.
They cancel exactly against the analogous terms coming from the regularization of the 
ratio of determinants, leaving behind finite parts that are well defined and calculable
in a given renormalization scheme.
The fluctuation operator $S^{\prime \prime}$ is the second derivative of the action with 
respect to the field $\phi$ and is evaluated on the bounce, while 
$S^{\prime \prime}_{\rm FV}$ is evaluated on the FV.
The prime on the determinant means that the zero eigenvalues are removed. 
There are $D$ of them, related to translational invariance. 
Their removal is what gives the rate the correct mass dimension.
The factor $(S/2\pi)^{D/2}$ is the standard Jacobian for the $D$ removed zero modes.

\section{Renormalized bounce action} \label{sec:bounce}

Let us start with the Euclidean action using the dimensionless variables introduced 
in the previous section.
The thin wall ansatz simultaneously expands the field profile 
$\varphi(z) = \sum_{n=0} \Delta^n \varphi_n (z)$ 
in terms of a shifted dimensionless variable $z = \bar \rho - r$, together with the 
constant (non dynamical, independent of $\rho$) bounce radius 
$r \simeq \Delta^{-1} \sum_{n=0} r_{2n} \Delta^{2n}$,
which determines the position of the wall.
The construction allows us to choose the parity of $\varphi_n(z)$, which is odd(even) 
in $z \to -z$ for even(odd) $n$.
Extremizing the action, one gets the bounce profile~\cite{Coleman:1977py}, order by 
order in $\Delta$~\cite{thinwall}. 
At the leading order, we have
\begin{align}\label{TWbounce}
  \phi(\rho) &\simeq  \frac{m^{D/2-1}}{\sqrt{\bar\lambda}} \tanh \left( \frac{\bar \rho - r}{2} \right)  \, , 
  & r &\simeq \frac{r_0}{\Delta} \, , & r_0 &= \frac{D-1}{3} \, .
\end{align}
The bubble wall position corrections are given by the $r_{2n}$ coefficients\footnote{
Once we choose a fixed $z$ parity of the $\varphi_n$ expansion, i.e. $\varphi_{2n}$ being 
odd and $\varphi_{2n+1}$ even in $z$, $r(-\Delta) = -r(\Delta)$ follows, setting all
$r_{2n+1}=0$.} that get fixed by extremizing the higher orders of the action.
The bounce profile goes from the true vacuum value for $\bar \rho < r$ to the false vacuum
value for $\bar \rho > r$; there is a field gradient in the region around $r$, which is 
the wall separating the interior and the exterior of the bubble.
The wall thickness is of order $m^{-1}$, which is much shorter than 
$r/m \sim (m \Delta)^{-1}$, especially in the deep thin wall regime.
It is this separation of scales that allows one to describe the bubble in 
terms of its surface tension and the energy density difference between the 
two vacua~\cite{Coleman:1977py, Voloshin:1985id, Garriga:1993fh}.
From the bounce, one can compute the bounce action~\cite{thinwall}, which at the leading 
order in $\Delta$ is given by
\begin{equation} \label{eq:SLO}
  S \simeq S_0 = \frac{1}{\bar\lambda} \, \frac{2 \Omega r_0^{D-1}}{3 D \Delta^{D-1}} \, .
\end{equation}

\begin{figure}
  \centering
  \includegraphics[width=\textwidth]{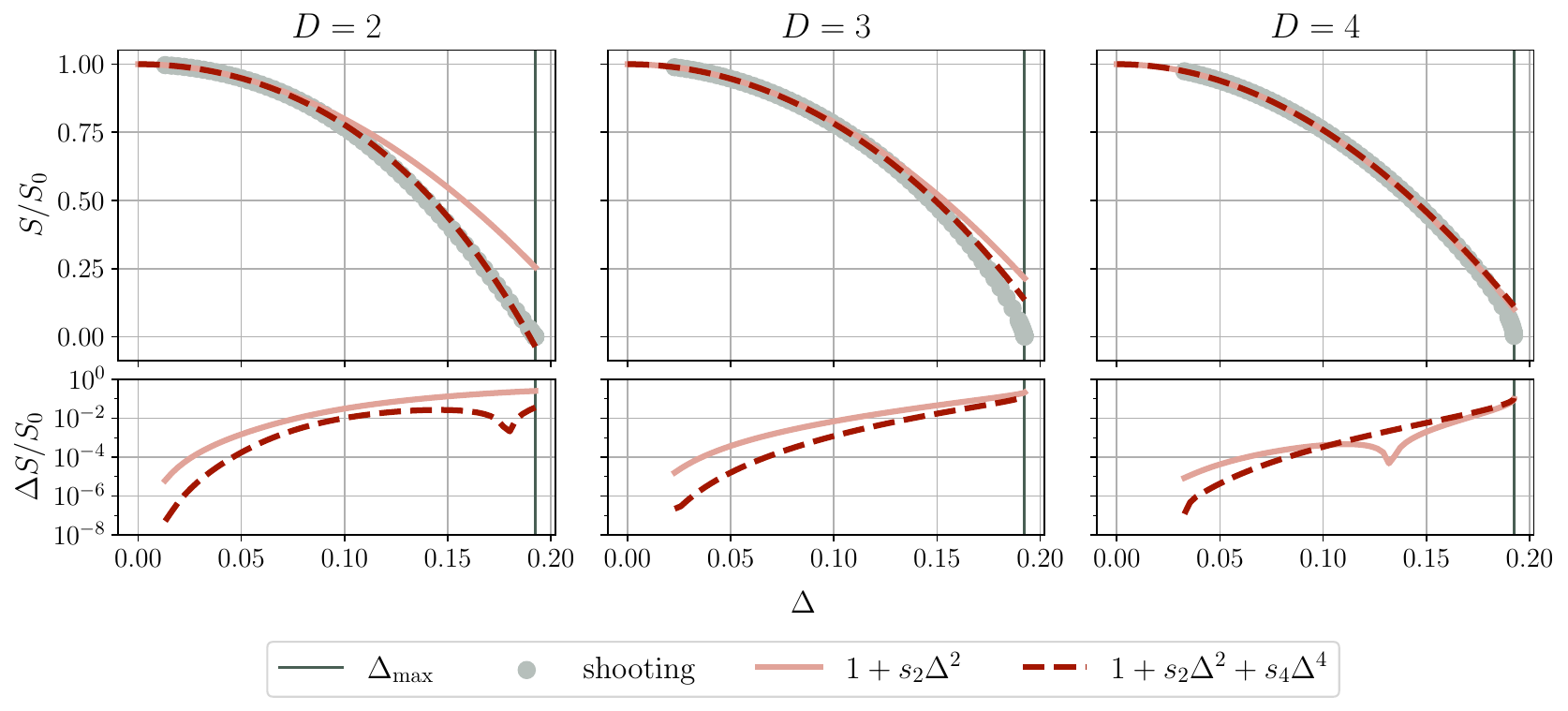}
  \caption{
  The tree level bounce action $S$ normalized to the leading thin wall order $S_0$.
  We show the $\Delta^{2(4)}$ corrections in solid (dashed) lines, while points are computed numerically. 
  The lower panel shows the absolute deviation from the numerics.}
  \label{fig:ActionCorr}
\end{figure}

Small $\Delta$ acts as a formal expansion parameter, both in the function
space and the bounce radius; this was done in~\cite{thinwall}.
It allows one to calculate higher order corrections to the action, which come in powers 
of $\Delta^2$.
\begin{align} \label{eq:SNLO}
  S &\simeq S_0 \left( 1 + \sum_{n=1} s_{2n} \Delta^{2n} \right) \, ,
\end{align}
They were calculated in~\cite{thinwall, thintothick} up to $\Delta^4$ analytically in 
closed form, and up to $\Delta^{16}$ semi-analytically for a fixed $D = 3, 4$.
The first two coefficients of the series are
\begin{align} \label{eq:s2s4}
  &s_2 = \frac{1 + D \left(25 - 8 D - 3 \pi^2 \right)}{2 (D-1)} \, ,
  \\
  &s_4 =\frac{1}{40 (D-1)^3}  \biggl( 320 D^5+80 D^4 \left(3 \pi ^2-49\right) 
  -3 D^3 \left(550 \pi ^2 + 3 \pi ^4 - 6185 \right) + 5 D^2 
  \\ \nonumber
  & \left( 426 \pi ^2+45 \pi^4 - 648 \zeta (3) - 7843 \right) 
  + D \left(3240 \zeta(3)+30635+360 \pi ^2-414 \pi ^4\right)+105 \biggr) \,.
\end{align}
These corrections are crucial for describing the semi-classical bounce action away from 
the $\Delta \simeq 0$ point around which the perturbation series is formed, as seen in 
Fig.~\ref{fig:ActionCorr}.

So far, we have computed the tree level bounce action, corresponding to the leading order, 
$S/\hbar$, in the semi-classical expansion. 
We now move on to the one-loop correction.
We rewrite the potential, up to an irrelevant constant, which drops out of the difference 
between the bounce and the false vacuum, as
\begin{align}
  V &= \frac{\lambda}{8} \phi^4 - \frac{m^2}{4}\phi^2 + g_\Delta \phi \, , & 
  g_\Delta &= \lambda v^3 \Delta = \frac{m^{D/2+1}}{\bar\lambda^{1/2}} \Delta \, ,
\end{align}
and the counterterm potential as
\begin{align} \label{eq:Vct}
  V_{\text{ct}} =  \frac{\lambda}{8} \delta_\lambda \phi^4 - \frac{m^2}{4} \delta_{m^2} \phi^2 
  + g_\Delta \delta_{g_\Delta} \phi  \, ,
\end{align}
so that the three $\delta$s are dimensionless relative shifts of $\lambda$, $m^2$, 
and $g_\Delta$ in any $D$.
Rather than extracting them diagram by diagram, as was done in~\cite{thinwall}, it is quicker to
read them off the one-loop effective potential. 
We work in dimensional regularization, analytically continuing from a fixed dimension 
$D = 2, 3, 4$ to the displaced $d = D - \epsilon$, and introducing the mass scale $\mu$ to 
preserve the dimension of the various couplings.
For a single real scalar with field-dependent mass $V^{(2)}(\phi)$ one has, in $d$ dimensions,
\begin{align} \label{eq:V1loop}
  V_{\text{eff}} = \frac{\mu^{D-d}}{2} \int \! \frac{\text{d}^dk}{(2\pi)^d} \,
  \ln \left( k^2 + V^{(2)} \right)
  = - \, \frac{\mu^{D-d}}{2} \, \frac{\Gamma(-d/2)}{(4\pi)^{d/2}}
  \left[ V^{(2)} \right]^{d/2} \, , \quad V^{(2)} \equiv \frac{{\rm d}^2V}{{\rm d}\phi^2} \, .
\end{align}
This already makes the structure of the divergences manifest: $\Gamma(-d/2)$ has poles only at
even $d$, which is why the $1/\epsilon$ poles appear in even $D$ and are absent in odd $D$.
Setting $d = D-\epsilon$ with $D$ even and using 
$\Gamma(-D/2 + \epsilon/2) \simeq (-1)^{D/2} \, 2 / [(D/2)! \, \epsilon]$, the counterterm 
potential is minus the pole of~\eqref{eq:V1loop},
\begin{align} \label{eq:Vctmaster}
  V_{\text{ct}} = \frac{(-1)^{D/2}}{(4\pi)^{D/2} \, (D/2)! \; \epsilon}
  \left[ V^{(2)}(\phi) \right]^{D/2} \, .
\end{align}
Eq.~\eqref{eq:Vctmaster} is a statement about the whole function $V$, and two features
follow from it before any dimension is chosen.
First, $V^{(2)}$ is quadratic in $\phi$, so $[V^{(2)}]^{D/2}$ has degree $D$: in $D$
dimensions, one needs counterterms up to $\phi^D$, so that for $D \leq 4$, the three terms
of~\eqref{eq:Vct} suffice.
Second, $V^{(2)}$ is even in $\phi$; hence, so is $[V^{(2)}]^{D/2}$: no odd power of
$\phi$ is generated at all, and the linear counterterm vanishes,
\begin{align} \label{eq:deltag}
  \delta_{g_\Delta} = 0 \, , &  & \text{in any } D \, .
\end{align}
The tilt of the potential is therefore not renormalized. In~\cite{thinwall} this appeared as an
automatic cancelation of the tadpoles, checked dimension by dimension; here it is manifest, and
it holds for any $D$ at once.

Expanding~\eqref{eq:Vctmaster} and matching onto~\eqref{eq:Vct} gives
\begin{align} \label{eq:deltasD2D4}
  D &= 2 : & \delta_{m^2} &= \frac{3 \lambda}{2 \pi m^2 \epsilon} = \frac{3 \bar\lambda
  }{2 \pi \epsilon} \, , 
  & \delta_{\lambda} &= 0 \, ,
  \\ \nonumber
  D &= 4 : & \delta_{m^2} &= \frac{3 \lambda}{(4\pi)^2 \epsilon} = \frac{3 \bar\lambda
  }{(4\pi)^2 \epsilon} \, ,
  & \delta_{\lambda} &= \frac{9 \lambda}{(4\pi)^2 \epsilon} = \frac{9 \bar\lambda}{
  (4\pi)^2 \epsilon} \, .
\end{align}
In $D=2$ the quartic needs no counterterm simply because $[V^{(2)}]^{1}$ is quadratic in
$\phi$.
Equivalently, the two-propagator diagrams are finite, whereas in $D = 4$ both the
quadratic and the quartic are renormalized.

{\bf Running and the renormalized action.}
In~\eqref{eq:V1loop} the factor $\mu^{D-d}$ and the field-dependent $[V^{(2)}]^{d/2}$ expand
together, so the $1/\epsilon$ pole and the $\ln (\mu^2/V^{(2)})$ it generates come with
the same coefficient. 
The residues of the poles in~\eqref{eq:deltasD2D4} therefore give the running of the couplings
\begin{align} \label{eq:anomdim}
  \frac{\text{d}\ln m^2}{ \text{d}\ln\mu} &= \epsilon \, \delta_{m^2} \, , &
  \frac{\text{d}\ln \lambda}{\text{d}\ln\mu} &= \epsilon \, \delta_{\lambda} \, .
\end{align}
Both $\bar\lambda = m^{D-4}\lambda$ and $\Delta = g_\Delta \bar\lambda^{1/2} m^{-D/2-1}$ 
are composites of these, so using $\delta_{g_\Delta} = 0$,
\begin{align} \label{eq:runGenlam}
  \frac{\text{d}\ln\bar\lambda}{\text{d}\ln\mu}
  &= \epsilon \, \delta_{\lambda} + \frac{D-4}{2} \, \epsilon \, \delta_{m^2} \, , 
  &\frac{\text{d}\ln\Delta}{\text{d}\ln\mu}
  &= \frac{1}{2} \, \frac{\text{d}\ln\bar\lambda}{\text{d}\ln\mu}
  - \frac{D+2}{4} \, \epsilon \, \delta_{m^2} \, .
\end{align}
Since $S_0 \propto 1 / (\bar\lambda \, \Delta^{D-1})$ by~\eqref{eq:SLO},
\begin{align} \label{eq:runS}
  \frac{\text{d}\ln S_0}{\text{d}\ln\mu} = - \frac{\text{d}\ln\bar\lambda}{\text{d}\ln\mu}
  - (D-1) \frac{\text{d}\ln\Delta}{\text{d}\ln\mu} \, .
\end{align}
In four dimensions~\eqref{eq:runGenlam} gives the familiar
$\beta_{\bar\lambda} = 9\bar\lambda^2/(4\pi)^2$, and $\text{d}\ln\Delta/\text{d}\ln\mu = 0$, 
the two contributions canceling exactly.
The tilt parameter is RG invariant, and the $s_{2n}$ of~\eqref{eq:SNLO} do not run in $D=4$, 
so that~\eqref{eq:runS} simplifies to 
$\text{d}\ln S/\text{d}\ln\mu = - \text{d}\ln\bar\lambda/\text{d}\ln\mu$. 
In two dimensions instead
\begin{align} \label{eq:runD2}
  \beta_{\bar\lambda} &= - \frac{3 \bar\lambda^2}{2\pi} \, ,
  &
  \frac{\text{d}\ln\Delta}{\text{d}\ln\mu} &= - \frac{9 \bar\lambda}{4\pi} \, ,
\end{align}
so $\Delta$ does run.

By~\eqref{eq:anomdim}, each coupling satisfies $\delta_X = \epsilon^{-1}\,\text{d}X/\text{d}\ln\mu$,
and since $V$ is linear in its coefficients, the same holds for the potential as a whole,
$V_{\text{ct}} = \epsilon^{-1}\, \text{d}V/\text{d}\ln\mu$. 
The pole and the logarithm therefore appear with the same coefficient. 
Adding
$S_{\text{ct}} = \Omega \int \text{d}\rho \, \rho^{D-1} (V_{\text{ct}b} - V_{\text{ct}\rm FV})$ 
to the running tree action, using~\eqref{eq:Vctmaster}, and switching to the dimensionless
variables of Sec.~\ref{sec:recipe}, $\bar\rho = m \rho$ and $V^{(2)} = m^2 \bar V^{(2)}$ 
with $\bar V^{(2)} = (3\varphi^2-1)/2$,
\begin{align} \label{eq:SRgen}
  S_R &= S + \tilde S_D \left( \frac{1}{\epsilon} + \ln \frac{\mu}{\mu_0} \right) \, ,
  \\
  \tilde S_D &= \frac{(-1)^{D/2}\, \Omega}{(4\pi)^{D/2} \, (D/2)!}
  \int_0^\infty \! \text{d}\bar\rho \; \bar\rho^{D-1}
  \left( \left[ \bar V^{(2)}_b \right]^{D/2}
  - \left[ \bar V^{(2)}_{\rm FV} \right]^{D/2} \right) \, .
  \label{eq:StildeD}
\end{align}
The powers of $m$ cancel identically between the measure and the integrand because
$[V^{(2)}]^{D/2}$ has mass dimension $D$, while $\text{d}\rho \, \rho^{D-1}$ has dimension
$-D$. 
Hence, $\tilde S_D$ is a pure function of $D$ and $\Delta$, with no dependence on
$\bar\lambda$ or $m$.
Since $S \propto \bar\lambda^{-1}$, this means that $\tilde S_D / S$ is of order 
$\bar\lambda$, and as each power of $\bar\lambda$ tracks one power of $\hbar$, the structure 
of the semi-classical expansion is manifest.

In odd $D$, there is no pole at all, $\tilde S_D = 0$, and $S_R = S$.
The final decay rate $\Gamma / V$ is a physical quantity and must be independent of 
both the $1/\epsilon$ poles and $\mu$. 
This requires the regularized functional determinant to reproduce $\tilde S_D$ with the 
opposite sign. 
Because $\tilde S_D$ is the integral of a local density, the cancelation is a
statement about integrands rather than integrals and holds for any bounce, not just in 
the thin wall approximation.
It is therefore a non-trivial check on the determinant, which has to reproduce $\tilde S_D$
order by order in $\Delta$, including the $\Delta^2$ and $\Delta^4$ corrections that we 
obtain here for the first time.

In four dimensions, where $\Delta$ is RG invariant,
\begin{align} \label{eq:SRD4}
  \tilde S_4 = - \frac{9 \bar\lambda_0}{(4\pi)^2} \, S
  \qquad \Longrightarrow \qquad
  S_R = S \left( 1 - \frac{9}{(4\pi)^2} \, \bar\lambda_0
  \left( \frac{1}{\epsilon} + \ln \frac{\mu}{\mu_0} \right) \right) \, ,
\end{align}
exactly, with $S$ the full series~\eqref{eq:SNLO}: the $s_{2n}$ are pure numbers and
$\Delta$ does not run. 
Here $\bar\lambda_0 = \bar\lambda(\mu_0)$ is the renormalized coupling at an input 
scale $\mu_0$, which we can choose to be close to the FV mass $m$, where the scalar 
mass and couplings are measured.
The explicit $\bar\lambda_0$ in~\eqref{eq:SRD4} cancels against the $\bar\lambda^{-1}$ 
in $S$, so $\tilde S_4$ is $\bar\lambda$ independent, as it must be.
In two dimensions, we have
\begin{align} \label{eq:SRD2}
  \tilde S_2 = - \frac{3}{4} \int_0^\infty \! \text{d}\bar\rho \; \bar\rho
  \left( \varphi_b^2 - \varphi_{\rm FV}^2 \right)
  = \frac{5}{6 \Delta} \left( 1 - \frac{s_2}{5} \Delta^2 - \frac{7 s_4}{5} \Delta^4
  + \ldots \right) \, .
\end{align}

{\bf Higher dimensions.}
In odd $D$ there is no counterterm and no $\ln\mu$,
exactly as in $D = 3$.
In even $D \geq 6$ two things change. 
The first: $[V^{(2)}]^{D/2}$ has degree $D$, so $D = 6$ for instance generates a $\phi^6$
counterterm and the three terms of~\eqref{eq:Vct} no longer suffice.
This is to be expected, since $\lambda$ has mass dimension $4 - D = -2$ in six dimensions,
and the quartic $\phi^4$ becomes an effective field theory, with additional higher-dimensional 
operators.

The second change is that~\eqref{eq:Vctmaster} itself stops being the whole counterterm.
It was obtained from the effective potential, that is at constant $\phi$, whereas what has to
be renormalized is the one-loop effective action,
\begin{align} \label{eq:Gamma1der}
  \Gamma_1[\phi] = \frac12 \, \text{tr} \ln \left( -\partial^2 + V^{(2)}(\phi) \right)
  = \int \! \text{d}^Dx \left[ V_1(\phi) + \frac12 Z_1(\phi) \left( \partial_\mu \phi \right)^2
  + \ldots \right] \, ,
\end{align}
of which $V_1$ is only the leading term of a derivative expansion.
Its divergences are the heat kernel coefficients $b_a$ of $-\partial^2 + V^{(2)}$, in the
conventions of~\cite{Shoji:2025jmg}, 
\begin{align} \label{eq:Lctmaster}
  {\cal L}_{\text{ct}}  = \frac{1}{(4\pi)^{D/2} \epsilon} \ \sum_{a=1}^{D/2} 
  \frac{(-1)^{\frac{D}{2}-a}}{(\frac{D}{2} -a)!} \left( V^{(2)}_{\rm FV} \right)^{\frac{D}{2} -a} 
  \ b_a[V^{(2)}] \, .
\end{align}
The first two coefficients are $b_1[V^{(2)}] = -V^{(2)}$ and $b_2[V^{(2)}] = \frac12 
[ (V^{(2)})^2 - \frac13 \partial^2 V^{(2)} ]$. 
The second term in the latter is a total derivative that drops out of $\int \text{d}^Dx$. 
This is why there are no derivatives involved up to $D=4$, and it is enough 
to use~\eqref{eq:Vctmaster}.
From $a = 3$ on, this is no longer the case,
\begin{align} \label{eq:b3}
  b_3 [ V^{(2)}] \; \xrightarrow{\ \int \text{d}^Dx \ } \;
  -\frac16 \left[ \left( V^{(2)} \right)^3
  + \frac12 \left( \partial_\mu V^{(2)} \right)^2 \right] \, ,
\end{align}
where we have integrated by parts, which is how the coefficients of~\cite{Shoji:2025jmg} 
are defined. 
The surviving two-derivative invariant gives, in $D = 6$,
\begin{align} \label{eq:Lctder}
  {\cal L}_{\text{ct}} \Big|_{\text{der}}
  = - \frac{\left( \partial_\mu V^{(2)} \right)^2}{12 \, (4\pi)^3 \, \epsilon}
  = - \frac{3 \lambda^2}{4 \, (4\pi)^3 \, \epsilon} \, \phi^2 \left( \partial_\mu \phi \right)^2 \, ,
\end{align}
where we used $\partial_\mu V^{(2)} = 3 \lambda \phi \, \partial_\mu \phi$.
On the bounce it contributes $\Omega \int \text{d}\rho \, \rho^{5} \, 
{\cal L}_{\text{ct}}|_{\text{der}}$, which in the thin wall is localized on the wall and therefore 
corrects the surface tension rather than the volume term.
The divergence of the determinant that it cancels is discussed in Sec.~\ref{sec:SumRenRecipe}.

%
%
\section{Fluctuation determinant} \label{sec:fluctuations}

The decay rate at one loop requires the evaluation of the functional determinant 
of the fluctuation operator $S^{\prime \prime}$, which is the second functional derivative 
of the action
\begin{align}
  S^{\prime \prime} = - \partial^2 + V^{(2)} \, .
\end{align}
%
%
Given the $O(D)$ symmetry of the bounce, the fluctuation potential $V^{(2)}$ is radially 
symmetric, and we can perform the separation into multipoles,
\begin{align} \label{eq:multidet}
   \left\vert \frac{\det^\prime S^{\prime \prime} }{\det S^{\prime \prime}_{\text{FV}}}\right\vert = 
   \prod_{\nu = \nu_0}^\infty  \left\vert \frac{\det^\prime S_\nu^{\prime \prime} }{
   \det S^{\prime \prime}_{\nu\text{FV}}}\right\vert^{d_\nu} \, .
\end{align}
We relabel the multipoles using the shifted angular momentum
\begin{equation} \label{eq:DefNu}
  \nu = l + \frac{D}{2} - 1 \, ,
\end{equation}
where $l$ is related to the eigenvalue of the orbital angular momentum operator, 
$\hat L^2 Y_{l m} = l(l+D-2) Y_{l m}$.
Here, $Y_{l m}$ are the hyperspherical harmonics, with $l = 0, 1, 2, \dots$,
and $m = 1, \dots, d_l$ runs over the degeneracy $d_l =(2l + D -2)(l+D-3)!/(l!(D-2)!)$. 
To compute the determinant, we need to solve for the eigenvalues 
$S^{\prime\prime}_\nu \psi_\nu = \lambda_\nu \psi_\nu$ with fixed boundary conditions. 
However, it is better to first rescale $\psi_\nu \to \rho^{(D-1)/2} \psi_\nu$, and
then solve $S^{\prime\prime}_\nu\psi_\nu = 0, \ S^{\prime\prime}_{\nu{\rm FV}}
\psi_{\nu{\rm FV}} = 0$ with the radial fluctuation operator for a fixed multipole,
\begin{equation} \label{eq:Sppnu}
  S_\nu^{\prime\prime} = -\frac{\mathrm{d}^2}{\mathrm{d} \rho^2} + \frac{\nu^2 - 
  \frac{1}{4}}{\rho^2} + V^{(2)} \, .
\end{equation}
Here, $V^{(2)}$ is evaluated on the bounce configuration, and $S_{\nu{\rm FV}}^{\prime\prime}$
is the same operator with $V^{(2)}_{\rm FV}$ in place of $V^{(2)}$.
Imposing regularity and the same normalization at the origin,
$\psi_\nu(\rho)\sim\psi_{\nu{\rm FV}}(\rho)\sim\rho^{\nu+1/2}$ as $\rho\to0$,
the Gel'fand-Yaglom theorem gives the determinant ratio in terms of the solutions at infinity,
\begin{align} \label{eq:SppDefdnu}
 \frac{\det S_\nu^{\prime \prime} }{\det S^{\prime \prime}_{\nu\text{FV}}} &= 
 R_\nu(\infty) \, , 
 &
 R_\nu(\rho) &\equiv \frac{\psi_\nu(\rho)}{\psi_{\nu{\rm FV}}(\rho)}\, , 
 &
 \quad d_\nu &= \frac{2\nu}{(D-2)!} 
 \frac{\left(\nu + \frac{D}{2}-2\right)!}{\left(\nu - \frac{D}{2} + 1 \right)!} \, ,
\end{align}
where $d_\nu$ is the degeneracy factor obtained from $d_l$ upon substituting the definition
of $\nu$. For $D=2$, the degeneracy is $d_0=1$ and $d_\nu=2$ for $l \geq 1$.
For each $\nu$, there are $d_\nu$ independent angular harmonics with the same radial
operator, so its determinant ratio enters the full product $d_\nu$ times.

Our goal is to compute $R_\nu(\rho \to \infty)$ in the thin wall expansion, which
was already developed in~\cite{thinwall}.
Here, we develop an improved method that allows us to obtain higher orders in closed form.
The details of the calculation are deferred to Appendix~\ref{app:RnuCalc}; 
in this section, we only discuss the salient features of the final result.

Two low multipoles play a special role.
The lowest one at $l = 0$ contains the single negative eigenvalue that signals the 
instability responsible for tunneling.
The next one at $l = 1$ contains the $D$ zero modes related to the translational 
invariance of the bounce.
For fixed $l$, we employ the notation $\nu_l = l + D/2 - 1$ and write
\begin{align}
  \nu_0 &= \frac{D}{2}-1 \, , 
  &  
  \nu_1 &= \frac{D}{2} \, .   
\end{align}
These have degeneracies $d_{\nu_0} = 1$ (there is only one negative eigenvalue) and 
$d_{\nu_1} = D$ corresponding to $D$ possible translations of the bounce.
In \eqref{eq:multidet}, the notation means that we have to take the absolute value of the 
$\nu_0$ negative contribution; the prime on the determinant means that we have to remove 
the zero modes corresponding to $\nu_1$. 
We discuss the removal of the zero modes in section~\ref{sec:ZeroRem}.

In the rest of this section, we analyze the solution for $R_\nu(\rho\to \infty)$.
%
%
We start with the IR part, which is valid for low multipoles $\nu \Delta \ll 1$, corresponding 
to wavelengths along the bubble wall much larger than its thickness.
We then turn to the generic multipole solution, obtained by keeping $\nu \Delta$ fixed 
in the thin wall limit, which allows us to access arbitrarily large multipoles.
The latter is crucial for the complete calculation, as the product in~\eqref{eq:multidet} 
extends to $\nu = \infty$.
To evaluate the product, we first take the logarithm of~\eqref{eq:multidet}, which turns 
the product into a sum. 
We discuss how to perform the sum via the Mellin transform and handle the UV divergences 
in section~\ref{sec:sums}.

%
\subsection{Low multipoles} \label{subsec:LowMultRnu}
We compute the determinant ratio $R_\nu$ as an expansion in the small thin wall parameter 
$\Delta \ll 1$, as for the bounce in the previous section and in more detail in 
Appendix~\ref{app:bounce}.
The multipole index $\nu$ ranges from small ${\cal O}(1)$ values up to infinity, and we need 
to decide how to set up the power counting of this perturbative expansion.
The orbital part in~\eqref{eq:Sppnu} behaves as $\nu^2/\rho^2$; in the TW limit, this is relevant 
near the wall, where $\bar\rho\sim r_0/\Delta$, so we get a $(\nu \Delta)^2$ term in the 
fluctuation operator.
Performing a small $\Delta$ expansion is sensible for low multipoles $\nu \Delta \ll 1$.
In this limit, the $\nu$ dependence appears at order $\Delta^2$.

Following this power counting, the explicit calculation in~\cite{thinwall} gives
the low-multipole form of the fluctuations
\begin{align} \label{eq:RlLow}
  R_\nu^{\text{low}}(\infty) = \Delta^2 \, \frac{3}{4} \frac{ e^{D-1} }{ \left( D - 1 \right)^2} 
  \left( \nu^2 - \nu_1^2 \right) \, ,
  \qquad {\rm valid \ for} \ \ \nu\Delta\ll1\, ,
\end{align}
which indeed starts at $\Delta^2$.
It has the correct IR behavior with a single negative mode at $\nu = \nu_0$ and $D$ 
zero modes at $\nu = \nu_1$.
However, in the UV, that is, for large $\nu$, the orbital term in \eqref{eq:Sppnu} dominates over
$V^{(2)}$, implying that the determinants on the FV and on the bounce become the same, and their 
ratio, and thus $R_\nu$, must go to one.
The result in~\eqref{eq:RlLow} is badly behaved in the UV: for $\nu \gg 1$, it grows as $\nu^2$ 
instead of approaching unity.
This is not surprising, as the derivation is not expected to work for multipoles
with $\nu\Delta\gtrsim1$.

%
\subsection{Generic multipoles at higher order} \label{subsec:GenMultFluct}
To treat the small and large multipoles simultaneously, we follow~\cite{thinwall} 
and introduce
\begin{align}
  y &\equiv \frac{\nu \Delta}{r_0} \, , &  k &\equiv \sqrt{1+y^2} \, ,
\end{align}
which are counted as ${\cal O}(1)$ parameters rather than ${\cal O}(\Delta)$ 
in the small $\Delta$ expansion.
Since the bubble radius is $r/m$, the momentum along the wall is of order 
$m \nu/r \simeq m y$, such that for $y \sim 1$ the fluctuations resolve 
the thickness of the wall.
Then the $\Delta^n$ power counting resides in the expansion of the orbital $-1/(4\rho^2)$ 
and the $V^{(2)}$ term in~\eqref{eq:Sppnu}.
Using the multiplicative expansion~\cite{thinwall} and taking the logarithm 
of $R_\nu$, we have
\begin{align} \label{eq:DefLnRnuFn}
  \ln R_\nu = \sum_{n=0} F_{2n}(y) \Delta^{2n} \, ,
\end{align}
where we anticipate that only even powers of $\Delta$
contribute.
Below we describe the explicit form of the functions $F_{2n}$ derived in 
Appendix~\ref{app:RnuCalc}, discuss their asymptotics, and explain the resulting 
power series in $\Delta$.

In the UV, $F_{2n}(y)$ admits an asymptotic expansion in odd inverse powers of $y$,
\begin{equation}\label{eq:largeyFn}
  F_{2n}(y \to \infty) \sim \sum_{j=0}^\infty \frac{f_{-2j-1}^{[2n]}}{y^{2j+1}} \, .
\end{equation}
Here, $f_{-2j-1}^{[2n]}$ are $D$ dependent coefficients, with the subscript indicating 
the power of $y$ and the superscript keeping track of the $\Delta$ order $2n$ of the 
thin wall expansion. 
We shall use the same notation for $f_j^{[2n]}$ coefficients in the IR expansions around $y \sim 0$. 
The expansion to which each coefficient $f_j^{[2n]}$ refers will be clear from the context.
We also use the notation $R_\nu^{[2n]}$, with $2n$ referring to the order at which the expansion
\eqref{eq:DefLnRnuFn} is truncated.

\paragraph{Leading order.}
In~\cite{thinwall} we solved the leading $n = 0$ order for the fluctuations with
\begin{align} \label{eq:F0}
  F_0 &= 3 r_0 \left(k - y \right) + \ln \frac{\left(k - 1\right)\left(2 k - 1\right)}{
  \left(k + 1\right)\left(2 k + 1\right)} \, .
\end{align}
The first two terms of the Laurent series in the UV are given by
\begin{align} \label{eq:F0yinf}
  F_0(y \to\infty) &\simeq \frac{f_{-1}^{[0]}}{y} + \frac{f_{-3}^{[0]}}{y^3} \, ,
  &
  f_{-1}^{[0]} &=\frac{3 \left(r_0 - 2 \right)}{2} \, ,
  &
  f_{-3}^{[0]} &=- \frac{3 \left(r_0 - 2 \right)}{8} \, .
\end{align}
This has the expected large multipole behavior, $R_\nu \xrightarrow{\nu \gg 1} 1$, 
$\ln R_\nu \simeq F_0 \xrightarrow{\nu \gg 1} 0$; an expected improvement from the low 
multipole $R_\nu^{\text{low}} \propto \Delta^2 \nu^2$, which grew quadratically for 
large $\nu$.

A strong independent check of generic multipole fluctuations is their asymptotic behavior 
discussed below, for each order in $\Delta$.
Specifically, the asymptotic coefficients of $F_0$ in~\eqref{eq:F0yinf} have to match the 
leading orders of the $I_{1,3}$ integrals in~\eqref{eq:I1Delta2} and~\eqref{eq:I3Delta2}.
In the IR, $y \sim 0$, the first three terms in the expansion are
\begin{align} \label{eq:F0y0}
  F_0(y \to 0) \simeq 2 \ln y + 3 r_0 - \ln 12 - 3 r_0 y \, .
\end{align}
The $\ln y$ term, which contains $\ln \nu \Delta$, appears {\it only} at the 
leading order in $F_0$. 
Exponentiating the three leading terms ($2 \ln y + 3 r_0 - \ln 12$) in~\eqref{eq:F0y0} gives us
\begin{align} \label{eq:RnuLowF0}
  R_\nu^{[0]} = e^{F_0} \sim \frac{y^2}{12} e^{3 r_0} 
  =  \Delta^2 \, \frac{3}{4} \frac{e^{D-1}}{(D-1)^2} \nu^2 \, , 
\end{align}
which nearly matches $R_\nu^{\text{low}}$ in~\eqref{eq:RlLow}, but does not fully reproduce
the low part of the spectrum.
We are missing the negative mode at $l=0$ and the zero modes at $l=1$, which is the 
$-\nu_1^2$ part.
We will see that with the $\Delta^2$ order of the generic multipole result, which is $F_2$, 
we will recover the correct form of~\eqref{eq:RlLow}.

\paragraph{Second order.}
A significant development in this work is a more powerful formalism, explained in 
Appendix~\ref{app:RnuCalc}, which is based on the separation of the differential equations using
integration by parts, inspired by integrations of the action in~\cite{thinwall}, and the parity 
of the bounce solution (set up in~\cite{thinwall} and elucidated more clearly in the 
Appendix~\ref{app:bounce}).
This improvement simplifies the calculation of $F_{2n}$, and we recover $F_0$ in~\eqref{eq:F0} 
in a more direct way.
Moreover, definite $z$-parity properties of integrands allow us to show that all the odd-$n$
fluctuations vanish to all orders
\begin{align} \label{eq:Fodd}
  F_{2n + 1} = 0 \, ,
\end{align}
as shown in Appendix~\ref{app:RnuCalc}.
The new approach enables us to extract the entire function $F_2$ in a closed form
\begin{align} \label{eq:F2}
  F_2 &= \frac{51}{2} r_0 \left(k - y \right) + F_2^{\text{rat}} + F_2^\psi \, .
\end{align}
Here, $F_2^{\text{rat}}$ is a rational function of $k$, given by
\begin{equation}  \label{eq:F2rat}
\begin{split}
  &r_0^2\, F_2^{\text{rat}}(k) = - \frac{\nu_1^2 k}{k^2-1} + 
  3 \frac{87 - 138 r_0 + 95 r_0^2 - 28 r_0^3 }{4k} + 
  9 \frac{r_0 - 2}{k^2} - 9 \frac{(r_0-2)^3 - 2}{8k^3}
  \\
  &  
   - \frac{9(r_0-2)^2}{8k^4} - 3 \frac{r_0 - 2}{8k^5} - \frac{2\big(69r_0^2 - 156r_0 + 118\big)
   k + 36r_0 - 81}{4k^2-1} - \frac{9}{(2k+1)^2}
  \\
  &
   - \frac{\pi^2}{2}\left(\frac{r_0-2}{k^3} + \frac{(2r_0-1)(3r_0-8)}{k}
  + 24k\left(\frac{2r_0-1}{4k^2-1} + \frac{1}{(4k^2-1)^2}\right)\right) \, ,
\end{split}
\end{equation}
with various poles at $k = 0, \pm 1/2$ and $\pm 1$.
The last term in~\eqref{eq:F2} contains the derivative of the digamma function and is given by
\begin{equation}  \label{eq:F2psi}
  F_2^\psi(k) = \left( \frac{3}{r_0 k} \frac{4 \left( r_0 - 1 \right) k^2 + 2 - r_0}{4 k^2 - 1} 
  \right)^2 \, \psi'(2k) \, .
\end{equation}

The UV behavior of $F_2$ is encoded by the Laurent expansion~\eqref{eq:largeyFn},
and we have all the second order $f^{[2]}_{-2j-1}$ coefficients.
The two leading orders are
\begin{equation} \label{eq:fnlarge}
\begin{split}
  f_{-1}^{[2]} &= - \frac{1}{4 r_0^2}
  \left( 33 r_0^3 - 138 r_0^2 + 108 r_0 - 24
  + 2\pi^2 \left( 3 r_0 - 2 \right) \left( 2 r_0 - 1 \right) \right) \, ,
  \\
  f_{-3}^{[2]} &= \frac{3 \left( r_0 - 2 \right)}{16 r_0^2}
  \left( 3 r_0 \left( 11 r_0 - 8 \right) + 4\pi^2 \left( 2 r_0 - 1 \right) \right) \, .
\end{split}
\end{equation}

In the IR, $y\to0$, we obtain the following expansion
\begin{align} \label{eq:F2y0}
  F_2 (y \to 0) = \frac{f^{[2]}_{-2}}{y^2} + f^{[2]}_1 \, y + 
  \sum_{j=0} f^{[2]}_{2j} y^{2 j} \, ,
\end{align}
which has a different functional form from~\eqref{eq:F0y0}.
The first term goes as $1/y^2$, with the coefficient given by
\begin{align} \label{eq:F2f-2}
  f^{[2]}_{-2} &= -\left(\frac{\nu_1}{r_0} \right)^2 \, ,
  & &\Rightarrow
  & \Delta^2 F_2 &\ni -\Delta^2 \left(\frac{\nu_1}{\nu \Delta} \right)^2 
  = -\left(\frac{\nu_1}{\nu} \right)^2 \, ,
\end{align}
which shows that $\Delta^2 F_2$ contains an ``order-breaking'' ${\cal O}(\Delta^0)$ term.

\paragraph{Recovery of the low multipoles.}
We first expand the determinant ratio at fixed $y$ up to order $\Delta^2$
and then take its small $y$ limit,
\begin{align} \label{eq:RnuLowF2}
  e^{F_0}\left(1+\Delta^2 F_2\right)
  &\simeq \Delta^2 \, \frac{3}{4} \frac{e^{D-1}}{(D-1)^2} \,
  \left(\nu^2-\nu_1^2\right) \, ,
\end{align}
in agreement with~\eqref{eq:RlLow}.
At fixed $\nu$, every singular term of $\Delta^{2n}F_{2n}$ contributes at order
unity to the logarithm. For $\nu>\nu_1$ these terms sum to
$\ln(1-\nu_1^2/\nu^2)$. Exponentiation gives precisely the factor
$1-\nu_1^2/\nu^2$, explaining why the expansion of the ratio already
recovers the leading low multipole result at second order.

\paragraph{Odd powers at fixed angular momentum.}
The second term in~\eqref{eq:F2y0} is linear in $y$ with $f_1^{[2]} = -51r_0/2$.
It is similar to the one in $F_0$ in Eq.~\eqref{eq:F0y0}, and both have the same origin.
When we construct the $\ln R_\nu$ solution, we get a term with the log of the ratio of 
Bessel functions (see Appendix~\ref{app:interior}),
\begin{align}\label{eq:Besselnu}
  \ln R_\nu \ni \left. \ln \frac{I_{\nu}(m_{\text{TV}} \rho)}{I_{\nu}(m_{\text{FV}} \rho)} 
  \right\vert_{0}^{r/m} 
  = \ln \frac{I_{\nu}(m_{\text{TV}} r/m
  )}{I_{\nu}(m_{\text{FV}} r/m 
  )} - 
  \frac{\nu}{2} \ln \left(\frac{m_{\text{TV}}^2}{m_{\text{FV}}^2} \right) \, .
\end{align}
Here, $m^2_{\rm TV({\rm FV})}$ is the TV/FV squared mass of the scalar given by 
$V^{(2)}|_{\rm TV({\rm FV})}$ and when evaluating the log of the ratio at $\rho \to 0$, 
we have used $I_\nu(x\to 0) \propto x^\nu$.
Although the fluctuation operator in~\eqref{eq:Sppnu} depends only on $\nu^2$,
regularity at the origin selects the Bessel function of order $\sqrt{\nu^2}=\nu$.
Its normalization therefore introduces a term linear in $\nu$ through the mass
ratio in~\eqref{eq:Besselnu}.
Expanding the second term in~\eqref{eq:Besselnu} in small $\Delta$, 
using~\eqref{eq:mTVFVexpa}, gives 
\begin{align} \label{eq:lnmTVmFV}
  \ln R_\nu \ni -\nu \ln \left( \frac{m_{\text{TV}}}{m_{\text{FV}}} \right) 
  = - \frac{r_0 y}{\Delta} \ln \left( \frac{m_{\text{TV}}}{m_{\text{FV}}} \right)
  \simeq - 3 r_0 y - \frac{51}{2} r_0 y \Delta^2 \, .
\end{align}
The two terms reproduce the linear terms in $F_0$ and $F_2$ in~\eqref{eq:F0y0} 
and~\eqref{eq:F2y0}. 
The two vacua are exchanged under $\Delta\to-\Delta$, such that
$m_{\rm TV}(\Delta)=m_{\rm FV}(-\Delta)$. Consequently, the logarithm
of their mass ratio is an odd function of $\Delta$ to all orders.

At fixed $\nu$, this term accounts for all the odd powers of $\Delta$
in $\ln|R_\nu|$. We can therefore factor out this dependence and write
\begin{align} \label{eq:improvedRnulow}
 R_\nu &\simeq \Delta^2 \, \frac{3}{4} \frac{e^{D-1}}{(D-1)^2}
 \left(\nu^2-\nu_1^2\right)
 \left(\frac{m_{\rm FV}}{m_{\rm TV}}\right)^\nu \, , &
 \nu\Delta &\ll 1 \, .
\end{align}
The remaining relative corrections contain only even powers of $\Delta$,
starting at order $\Delta^2$.

\paragraph{Higher orders.}
We have computed the thin wall fluctuations analytically up to $F_2$. 
All the odd orders vanish~\eqref{eq:Fodd}, which follows from the reflection of the
bounce~\eqref{eq:bounceReflection}, as we show in Appendix~\ref{app:RnuCalc}.

The multipole structure is quite similar for all the higher even orders 
$F_{2n}$, as discussed in Appendix~\ref{app:HigherOrders}.
In the UV at large $y$, every $F_{2n}$ consists of the Laurent expansion~\eqref{eq:largeyFn}
with odd negative powers.
This was already the case for $F_{0,2}$ and is what the regularization of 
Sec.~\ref{sec:SumRenRecipe} requires.

In the IR at low multipoles when $y \sim 0$, each $F_{2n}$ contains two terms, whose coefficients 
we know at all orders, and an unknown Taylor series that needs to be computed for each 
higher order.
The two known terms come from the zero mode restoration and from an explicit calculation.
The explicit one comes from~\eqref{eq:lnmTVmFV}.
Including higher orders in the $\Delta$ expansions of $m_{\rm TV}$ and $m_{\rm FV}$, we can 
extract the terms linear in $y$ which belong in $F_{2n}(y \sim 0)$.
The other one comes from the zero modes. 
We have seen that $R_\nu$ must contain the factor $(\nu^2 - \nu_1^2)$.
For $\nu>\nu_1$ we can expand the logarithm of this factor as follows.
\begin{equation}\label{eq:logzero}
  \ln R_\nu (y \to 0) \ni \ln(\nu^2-\nu_1^2) = \ln \nu^2 - \sum_{n=1}^\infty 
  \frac{1}{n} \left( \frac{\nu_1}{\nu} \right)^{2n} \, .
\end{equation}
Combining the resummed factor $1-\nu_1^2/\nu^2$ with the leading $\nu^2$
from $e^{F_0}$ gives $\nu^2-\nu_1^2$. This expression also gives the zero
at $\nu_1$ and the negative sign at $\nu_0$, including $\nu_0=0$ in $D=2$.
The term $\ln \nu^2$ is from $F_0$, and the $n = 1$ term in the sum is from the $1/y^2$ term 
in $F_2$, see~\eqref{eq:F2y0} and~\eqref{eq:F2f-2}. 
The $n \geq 2$ terms in~\eqref{eq:logzero} come from a single $1/y^{2n}$ term in $F_{2n}$, 
which feeds back into the $\Delta^0$ order. 
In Appendix~\ref{app:HigherOrders} we show that for $n\geq1$ this gives
\begin{equation} \label{eq:F2ny0}
\begin{split}
  F_{2n}(y \to 0) &= -\frac{1}{n} \left( \frac{\nu_1}{r_0 y} \right)^{2n} + f_1^{[2n]} y
  + \sum_{j \geq 0} f_{2j}^{[2n]} y^{2j} \, ,
  \\
  f_1^{[2n]} &= - r_0 \left[ \ln \frac{m_{\text{TV}}}{m_{\text{FV}}} \right]_{\Delta^{2n+1}} \, .
\end{split}
\end{equation}
The remaining terms form a Taylor series in even powers of $y$.

%
%
\section{Orbital deformation for zero removal} \label{sec:ZeroRem}

Whenever a continuous family of distinct bounce solutions produces the same Euclidean 
action, we get zeros in the functional determinant.
In the case of the thin wall potential, the only zero modes are the $D$ translations.
The bubble with the new phase can nucleate anywhere, and $\partial_\mu \phi_b$ are the 
$D$ zero eigenfunctions of the $S''$ fluctuation operator.
These zero modes would make the path integral divergent, and the standard way of dealing 
with this is to introduce collective coordinates and trade the Gaussian parameters for 
integration over Euclidean space-time.
This gives us the space-time volume factor in the final rate, as well as the 
$(S/(2 \pi))^{D/2}$ Jacobian.

In addition to the integral measure, we must remove the $d_{\nu_1} = D$ zero eigenvalues in the 
$l = 1$ sector, as indicated by $\det'$.
Each eigenvalue has a mass dimension of $[m^2]= 2$, so the total rate becomes dimensionful
with $[\Gamma/V] = D$.
When using the Gel'fand-Yaglom approach, all the eigenvalues $S'' \chi_n = \lambda_n \chi_n$
are multiplied together, such that
\begin{align}
  \frac{\det S''}{\det S''_{\text{FV}}} = \frac{\prod_n \lambda_n}{
  \prod_n \lambda_{n \text{FV}}} = \prod_\nu R_\nu^{d_\nu} \, .
\end{align}    
Inside $R_{\nu_1}$ we have all the $\nu_1$ ($l = 1$) eigenvalues multiplied together 
into $R_{\nu_1} = 0$, and we have to disentangle the zero $\lambda_0 = 0$ eigenvalue 
(corresponding to its $\chi_0$ eigenstate) from the rest at $l = 1$.
We are thus decomposing the zero eigenvalue $R_{\nu_1} = \lambda_0 R_{\nu_1}'$, which we 
would like to factor out and compute the remaining ratio $R_{\nu_1}'$.
Since the zero is contingent on a couple of requirements that extremize the action, it 
can be distorted by changing the boundary conditions~\cite{McKane:1995vp} 
or by shifting the fluctuation operator~\cite{Baacke:2003uw,Dunne:2005rt}, such that 
$S'' \to S'' + \delta S''$.

One possible deformation is to shift $S''_\nu$, given in~\eqref{eq:Sppnu}, by an infinitesimal constant $S''_{\nu_1} + 
\mu_\epsilon^2$.
All the eigenvalues, including zero, are then lifted by the constant $\mu_\epsilon^2$,
and we have
\begin{align} \label{eq:R1pLimit}
  R_{\nu_1}' &= \lim_{\mu_\epsilon^2 \to 0} \partial_{\mu_\epsilon^2} 
  R_{\nu_1}(\mu_\epsilon^2) \, ,
\end{align}
where $R_{\nu_1}(\mu_\epsilon^2)$ is the determinant ratio of the shifted operator on the 
bounce and the FV.
We followed this procedure in~\cite{thinwall} (see Appendix B, eqs. (B.62)--(B.68)), where 
we implemented the shift at the second order in the $\Delta$ expansion on the fluctuation potential $V^{(2)} \to V^{(2)} + \Delta^2 \mu_\epsilon^2$ 
and explicitly solved for the perturbed $R_{\nu_1}(\mu_\epsilon^2)$.
This gave us the reduced determinant at the leading order for any $D$
\begin{align} \label{eq:R1p}
  R^\prime_{\nu_1}(\infty) &= \frac{e^{D-1}}{12 \, m^2} \, .
\end{align}

In general, we can deform the $S''$ with any deformation $\delta S''(t)$ with 
$\delta S''(0) = 0$, which can be a function of $\rho$, and $t$ being a smooth 
differentiable parameter characterizing its strength.
It has to be chosen such that it lifts the zero when $t \neq 0$, with 
$\partial_t \lambda_0(0) \neq 0$, and the Dirichlet eigenvalues will depend on $t$, 
such that
\begin{align} \label{eq:R1t}
  R_{\nu_1}(t) &= \lambda_0(t) \, R_{\nu_1}'(t) \, ,
  &
  R_{\nu_1}'(t) &= \frac{\prod_{n \ne 0} \lambda_n(t)}{\prod_n \lambda_{n, \text{FV}}(t)} \, ,
  &
  R_{\nu_1}'(0) &= R_{\nu_1}' \, .
\end{align}  
Taking the derivative with respect to $t$ gives
\begin{align}
  \partial_t R_{\nu_1}(t) \bigr|_{t=0} &= \partial_t \lambda_0(t) \bigr|_{t=0} 
  \, R_{\nu_1}' \, ,
\end{align}
where the second term from the product rule vanishes because $\lambda_0(0) = 0$.
For the constant shift above, this simply means $t = \mu_\epsilon^2$ and $\lambda_0(t) = t$
because the entire spectrum shifts by the same constant to $\lambda_n + t$ and for the 
zero $\lambda_0(t) = \lambda_0 + t = t$.
It also implies that $\partial_t \lambda_0(t)|_{t=0} = 1$ and therefore 
$R_{\nu_1}' = \partial_t R_{\nu_1}(t)|_{t=0}$, in agreement with~\eqref{eq:R1pLimit}.
The spectral shift thus gives us the $R_{\nu_1}'$ directly but requires re-computing the 
shifted $R_{\nu_1}(t)$.
This is what we did at leading order in~\cite{thinwall}, and here it would require going 
to higher orders in $\Delta$ and reading off the slope of deformed $R_{\nu_1}$ at the origin.

The route we choose here is to derive a general expression for $R_{\nu_1}'$ that does 
not require any new calculations of fluctuations or the bounce; we will only take a derivative 
of $R_\nu$ with respect to multipoles and weight it by an integral over the bounce.
Consider an orbital deformation, where instead of a constant spectral shift $\delta S'' = t$, 
we vary the orbital $1/\rho^2$ part of the radial operator.
This moves us from the zero $l = 1$ multipole $S''_{\nu_1}$ to the general $S''_\nu$, whose
determinant we already know
\begin{align}
  \delta S'' &= \frac{q}{\rho^2} \, , & q &= \nu^2 - \nu_1^2 \, ,
\end{align}
where we denoted the continuous deformation parameter with $q$ (although $\nu$ is (half)integer, 
we consider it continuous near $\nu_1$) instead of $t$ to distinguish the two deformations.
Adding $q/\rho^2$ to the operator thus brings us to $S''_\nu = S''_{\nu_1} + q/\rho^2$, and 
the same applies for the FV part.
Thus, the determinant ratio for this type of deformation is precisely $R_\nu$ that 
we have computed up to the $\Delta^2$ order.
We can take the angular derivative from the previously computed $R_\nu$ with
$\partial_q R_\nu = 1/(2 \nu) \partial_\nu R_\nu$ by using the chain rule $\dd q = 
2 \nu \, \dd \nu$, and we have
\begin{align}
    \partial_q R_\nu \bigr |_0 = \frac{1}{2 \nu_1} \partial_\nu R_\nu \bigr |_{\nu_1} = 
    \partial_q \lambda_0(q) \bigr|_0 \, R_{\nu_1}' \, .
\end{align}
Contrary to the constant shift, we do not know the form of $\lambda_0(q)$, so we 
cannot simply evaluate its derivative $\partial_q \lambda_0|_{q=0}$ that we need here.
However, we can use the Hellmann-Feynman~\cite{Hellmann:1937, Feynman:1939zza} theorem, 
which states that we can trade the derivative of the eigenvalue for the derivative of 
the operator under the integral.
The expectation values are taken with respect to the $\chi_0$ state,
\begin{equation}
  \left( S''_{\nu_1} + \delta S''(t)\right) \chi_0(t) = \lambda_0(t) \chi_0(t) \, ,
\end{equation}
and using the expectation values with $\chi_0 = \chi_0(0)$, the theorem gives
\begin{equation}
  \left. \partial_t \lambda_0(t)\right|_0 = \frac{\langle \chi_0| \left. 
  \partial_t \delta S''(t) \right|_0 |\chi_0\rangle} {\langle\chi_0|\chi_0\rangle} \, .
\end{equation}
Applying this to the two deformations above, we have
\begin{align}
  & \text{spectral:} & \left.\partial_{\mu_\epsilon^2} \lambda_0 \right|_0 & = 1 \, ,
  &
  & \text{angular:} & \left.\partial_q\lambda_0\right|_0 &=
  \frac{\langle\chi_0|\rho^{-2}|\chi_0\rangle}{\langle\chi_0|\chi_0\rangle} \, ,
\end{align}
which shows why the constant shift gave us directly $R_{\nu_1}'$ and the orbital shift 
receives a rescaling factor, sort of a point-like Jacobian at zero deformation.

The final step is to realize that the zero mode is proportional to the derivative 
of the bounce profile,
\begin{align}
  \partial_\mu \phi_b(\rho) &= \frac{x_\mu}{\rho} \dot \phi_b(\rho) \, ,
  &
  \chi_0(\rho) &\propto\rho^{(D-1)/2} \, \dot \phi_b(\rho) \, ,
\end{align}
which follows directly from taking the derivative of the bounce equation and from 
the rescaling that removed the $(D-1)/\rho$ friction term.
The scalar product is taken with the 1D $\dd \rho$ integral measure, and we can write
\begin{align} \label{eq:R1pNu}
  R_{\nu_1}' &= \frac{\langle \chi_0 | \chi_0 \rangle}{\langle \chi_0 | \rho^{-2} |\chi_0 
  \rangle} \partial_q R_\nu \Bigr|_{q=0} = \frac{\int_0^\infty \dd \rho \, \rho^{D-1} 
  \dot \phi_b^2}{\int_0^\infty \dd \rho \, \rho^{D-3} \dot \phi_b^2} \, \frac{1}{2 \nu_1} 
  \partial_\nu R_\nu \Bigr|_{\nu_1} \, .
\end{align}
This is an exact all-order result that applies to arbitrary potentials\footnote{This 
approach also simplifies the calculation of the reduced determinants $R_{\nu_0}'$ and 
$R_{\nu_1}'$ in the SM with the Fubini-Lipatov~\cite{Fubini:1976jm, Lipatov:1976ny} 
instanton and known forms of $R_\nu$.
It reproduces the $l=1$ result and simplifies the calculation of the dilatation
mode~\cite{Andreassen:2017rzq, Chigusa:2018uuj}, because the non-normalizable 
$\langle \chi_D| \chi_D \rangle$ cancels in the physical combination 
$J_D/\sqrt{R_{\nu_0}'}$ that enters the rate and reproduces the known results without 
rescaling or regularizing $\chi_D$.
}, not just the thin wall.
The dimensions of these two integrals are different, and we see that $R_{\nu_1}'$ 
has a dimension of $m^{-2}$ by rescaling $\bar \rho = m \rho$.
We have translated the angular derivative of the determinant into the spectral slope 
$R_{\nu_1}' = \partial_q R_\nu|_0/\partial_q \lambda_0|_0$, with a prefactor that depends 
only on an integral over the bounce, which we already know to higher orders from~\cite{thinwall}.
In the TW calculation, we can explicitly bring out the dimension of $R_{\nu_1}'$ by 
rescaling $\rho$, which leaves us with the product of two $\Delta$-dependent factors that 
we can evaluate to the order of $\Delta$ that we have under control in $R_\nu$.

In the bounce dependent prefactor, we rescale the Euclidean coordinate and use the dimensionless 
$z = m \rho - r$ that describes the dimensionless profile $\varphi(z)$
\begin{equation}
  \frac{\int_0^\infty \dd\rho\,\rho^{D-1}\dot\phi_b^2} {\int_0^\infty \dd \rho \,
  \rho^{D-3}\dot\phi_b^2} 
  = \frac{1}{m^2} \frac{\int_{-r}^\infty \dd z\,(r+z)^{D-1} \varphi^{\prime 2}}
  {\int_{-r}^\infty \dd z\,(r+z)^{D-3} \varphi^{\prime 2}} \, .
\end{equation}
The dimensionful normalization of the $\phi_b$ cancels in the ratio, and we expand 
$\varphi = \varphi_0 + \Delta \varphi_1 + \ldots$.
Our entire bounce construction has fixed parity in $\varphi_n(z)$, which are even(odd) 
in $z$ for odd(even) $n$, and $\varphi'_n(z)$ are odd(even).
The linear $z$ terms with $\varphi_0^{\prime 2}$ therefore vanish, and the remaining 
ones are
\begin{equation}
  \frac{\int_{-\infty}^\infty \dd z \, z^2 \varphi_0^{\prime 2}}
  {\int_{-\infty}^\infty \dd z \, \varphi_0^{\prime 2}} =\frac{\pi^2}{3} - 2 \, .
\end{equation}
We expand the radius that enters into the $\rho^p$ terms, and the relative correction 
$2\Delta^2 \varphi'_0 \varphi'_2$ is common to both the numerator and denominator, and 
it cancels.
Combining these expansions, we have
\begin{align}
  \frac{\int_0^\infty \dd\rho\,\rho^{D-1}\dot\phi_b^2} {\int_0^\infty \dd\rho \,
  \rho^{D-3}\dot\phi_b^2}
  &\simeq \frac{r^2}{m^2} \left(1 + \frac{2D-5}{r^2} \left( \frac{\pi^2}{3} - 2 \right) \right)
  \nonumber \\ \label{eq:R1pMoments}
  &\simeq \frac{1}{m^2} \left( \frac{r_0}{\Delta} \right)^2 \left[ 1 + \Delta^2 
  \left( \frac{2r_2}{r_0} + \frac{2D-5}{r_0^2} \left( \frac{\pi^2}{3} - 2 \right) 
  \right) \right] \, .
\end{align}

Moving on to the second term in~\eqref{eq:R1pNu}, we first need to establish the 
correct form of $R_\nu$ and then take its derivative.
The full form of $R_\nu$ has to contain the zero at $\nu_1$, and we can decompose 
it into $R_\nu = (1 - \nu_1^2/\nu^2)[R_\nu/(1 - \nu_1^2/\nu^2)]$.
The bracket has a finite nonzero limit at $\nu=\nu_1$, and the singular terms 
$-\Delta^{2n}(\nu_1/(r_0y))^{2n}/n$ in the expansion of $\ln R_\nu$ at each $2n$ order 
sum into the logarithm of the explicit zero factor. 
Subtracting this logarithm gives, at fixed $y$,
\begin{equation}
  \ln\frac{R_\nu}{1-\nu_1^2/\nu^2} = F_0(y) + \Delta^2 \left( F_2(y) + 
  \frac{\nu_1^2}{r_0^2y^2} \right) + \cdots \, .
\end{equation}
The subtraction term removes the singular contribution already contained in $F_2$ 
and avoids double counting the zero factor.
With this understanding, the proper form for taking the derivative is given by
\begin{equation}
  R_\nu \simeq \left(1 - \frac{\nu_1^2}{\nu^2} \right) \exp \left[ F_0(y) + 
  \Delta^2 \left( F_2(y)+\frac{\nu_1^2}{r_0^2y^2} \right) \right] \, .
\end{equation}
When we take the derivative of the second term $\partial_q \exp(\ldots)$, it will 
be multiplied by zero when $\nu = \nu_1$, so only the derivative of the first term  
$\partial_q(1-\nu_1^2/\nu^2)|_{q=0} = 1/\nu_1^2$ matters, and we obtain
\begin{equation} \label{eq:R1pAngularTW}
  \left. \partial_q R_\nu\right|_0 \simeq \frac{1}{\nu_1^2}
  \exp \left[ F_0 \left(\frac{\nu_1\Delta}{r_0}\right) + \Delta^2 \left(
  F_2\left(\frac{\nu_1\Delta}{r_0}\right) +\frac{1}{\Delta^2}\right) \right] \, .
\end{equation}

Thus, we do not even need to take the derivatives of $F_{0,2}$; we only evaluate 
the $F$s in the series of $\Delta$ in the small $y$ limit.
Recall that the leading order IR expansion of $F_0$ is 
\begin{align}
  F_0(y) &= 2 \ln y + D - 1 - \ln 12 - 3 r_0 y + \left( \frac{3 r_0}{2} + 
  \frac{1}{6} \right) y^2 + \cdots \, .
\end{align}
Exponentiating the $2 \ln y$ term gives $\exp F_0 \sim e^{D-1}/12 \, y^2 \ldots$, which means 
that the $\partial_q R_\nu$ starts at $\Delta^2$ and cancels the $\Delta^{-2}$ from the ratio 
in the prefactor~\eqref{eq:R1pMoments}.
Combining the prefactor with~\eqref{eq:R1pAngularTW} gives us
\begin{align}
  \ln &\left( m^2 R_{\nu_1}' \right) \simeq D - 1 - \ln 12 - \frac{3D}{2} \Delta
  \\ \nonumber
  & + \Delta^2 \left[ \lim_{y \to 0} \left( F_2(y) + \frac{\nu_1^2}{r_0^2y^2} \right)
  + \left( \frac{3r_0}{2} + \frac{1}{6} \right) \frac{\nu_1^2}{r_0^2}
  + \frac{2r_2}{r_0} + \frac{2 D - 5}{r_0^2} \left(\frac{\pi^2}{3} - 2\right) \right] \, .
\end{align}
and we need the constant part of the $F_2(y \sim 0)$ expansion as well
\begin{align}
  F_2(y) + \frac{\nu_1^2}{r_0^2y^2} &\sim \frac{83}{4}-\frac{3\pi^2}{2} + \frac{27r_0}{8} 
  - \frac{5/8+\pi^2}{r_0} + \frac{\pi^2/3-49/24}{r_0^2} \, .  
\end{align}
Putting together all of the above, we get the final TW zero removal at the NLO order
\begin{equation} \label{eq:R1pTW}
  R_{\nu_1}' \simeq \frac{1}{m^2} \frac{e^{D-1}}{12} \exp \left [-\frac{3D}{2}\Delta
  + \left( \frac{18D+105}{8} -\frac{3\pi^2(D+1)}{2(D-1)} \right)\Delta^2 \right ] \, .
\end{equation}
The leading term reproduces the known expression in~\eqref{eq:R1p} and is
corrected by the exponent.
Expanding it to second order gives us the $R_{\nu_1}'$ up to the $\Delta^2$ order,
and this is the correction that we take into account in the final rate.

%
%
\section{Multipole sums} \label{sec:sums}

Let us turn to the final steps in the calculation of the determinant, the sum over multipoles.
%
Taking the log and using the separation into multipoles we have
\begin{equation}\label{eq:multisumdef}
  -\frac{1}{2}\ln \left\vert \frac{\det^\prime S^{\prime\prime}}{\det S^{\prime\prime}_{\rm FV}} 
  \right\vert = -\frac{1}{2}\sideset{}{'}\sum_{\nu = \nu_0}^\infty d_\nu \ln |R_\nu| = 
  -\frac{1}{2} \left( \ln |R_{\nu_0}| + D \ln (m^2 R_{\nu_1}^\prime) + \sum_{\nu = 
  \nu_2}^\infty d_\nu \ln R_\nu \right) \, .    
\end{equation}
In the first term, $R_{\nu_0}$ is obtained from~\eqref{eq:improvedRnulow} and is negative; taking 
its absolute value takes care of the prescription with the absolute value on the left
hand side. 
We discussed in the previous section how to perform the removal of zero modes at
$\nu = \nu_1$: one has to replace $R_{\nu_1} = 0$ with $R^\prime_{\nu_1}$ given in~\eqref{eq:R1pTW}.
This is the second term, with the factor $D$ coming from the degeneracy $d_{\nu_1}=D$. It implements the prime on both the determinant and the sum,
and gives the final decay rate the correct mass dimensions.

In the third term, we have to perform the remaining sum over multipoles, starting at 
$\nu = \nu_2$.
We do so in section~\ref{sec:GenRenSum}, after explaining the UV divergent structure 
in~\ref{sec:SumRenRecipe}.
First, it is instructive to consider the low multipoles and truncate the sum at 
$\nu = \hat \nu \sim 1/\Delta$, rather than at $\nu = \infty$, in order to understand 
the origin of the powers of $\Delta$ obtained in previous works.

%
\subsection{IR sum and previous works} \label{subsec:LowMultSum}

Let us discuss how the sum over the IR spectrum alone reproduces the powers 
of $\Delta$ obtained in previous effective descriptions of the bubble 
fluctuations~\cite{Gunther_1980, Voloshin:1985id, Garriga:1993fh, Voloshin:2004pb}.
Factoring out the translational Jacobian, the determinant part of the 
rate has the following $\Delta$ dependence:
%
\begin{align} \label{eq:ApowersOld}
  \left|\frac{{\det}'\Spp}{\det \hat \Spp} \right|_{\rm IR}^{-1/2}
  &\propto \Delta^{2 , \, 2/3, \, 4} \, , & D &= 2, 3, 4 \, .
\end{align}
We shall show here that these powers come from the IR part of the 
fluctuations and compute them for generic $D$.
The sum is thus constructed from the low multipole $R_\nu^{\text{low}}$s
\begin{align} \label{eq:DetSppLow}
 \left|\frac{{\det}'\Spp}{\det \hat \Spp} \right|_{\rm IR}^{-1/2}
  &\propto \Delta^{-p/2} \, ,  
  &
  \Sigma_D^{\text{low}} = \sideset{}{'}\sum_{\nu  = \nu_0}^{\hat \nu \sim 1/\Delta} 
  d_\nu \ln |R_\nu^{\text{low}}| \, ,
\end{align}
where $\hat \nu \sim 1/\Delta$ is the cutoff used for $R_\nu^{\text{low}}$ and
we start the sum at $\nu_0 = D/2 - 1$.
The prime denotes the dropped $\nu_1$ zero mode, the removal of which we discuss in 
Sec.~\ref{sec:ZeroRem} above.
To obtain the power $-p/2$ in~\eqref{eq:DetSppLow}, we look for the
coefficient of $\ln\Delta$ in $\Sigma_D^{\text{low}}$,
\begin{align} \label{eq:SigmaDpDef}
  \Sigma_D^{\text{low}}\bigr|_{\ln\Delta} &= p \ln \Delta \, .
\end{align}
For later convenience, we rearrange the logarithm of~\eqref{eq:RlLow} into
\begin{align} \label{eq:lnRlsplit}
  \ln R_\nu^{\text{low}} = c + 2 \ln \Delta + 2 \ln \nu +
  \ln \left( 1 - \frac{\nu_1^2}{\nu^2} \right) \, .
\end{align}

The constant piece $c$ turns out to be irrelevant since it multiplies a sum that does not 
produce a log of $\Delta$.
To see how this works, we write the degeneracy factor for any $D$ as 
\begin{align}
  d_\nu = \sum_{j = 0}^{D - 2} c_j \, \nu^j \, , 
\end{align}
where the $c_j$ coefficients are even(odd) for even(odd) $D$.
For specific $D=2,3,4$, we have a monomial and $c_{0,1,2} = \{2,2,1\}$ with the rest being 
zero, and beyond $D=4$, we get polynomials with powers of $\nu$ jumping by two units.
For any fixed power of $\nu^j$, the sum is then given by a difference of Hurwitz zetas or 
Bernoulli polynomials
\begin{align} \label{eq:dnuSumD}
  \sum_{\nu = \nu_0}^{\hat \nu} \nu^j = - \zeta \left(-j, 1 + \hat \nu \right) + \zeta \left(-j, \nu_0 \right)  
  = \frac{B_{j+1}(\hat \nu + 1) - B_{j+1}(\nu_0)}{j + 1} \, ,
\end{align}
which evaluate to the following expressions for specific $D$
\begin{align} \label{eq:dnuSumD234}
  \sum_{\nu  = \nu_0}^{\hat \nu} d_\nu = \sum_{j=0}^{D-2} c_j \sum_{\nu = \nu_0}^{\hat \nu} \nu^j - \delta_{D,2} = 
  \begin{cases}
    1 + 2 \sum_{\nu=1}^{\hat \nu} 1 		= \underline{1} + 2 \hat \nu \, , &  D = 2 \, ,
    \\
    2 \sum_{\nu=1/2}^{\hat \nu} \nu 	= \hat \nu^2 + \hat \nu + \underline{\frac14} 
    \, , &  D = 3 \, ,
    \\
    \sum_{\nu=1}^{\hat \nu} \nu^2 		= \frac{\hat \nu^3}{3} + \frac{\hat \nu^2}{2}
    + \frac{\hat \nu}{6}   \, , &  D = 4 \, ,
  \end{cases}
\end{align}
where we were careful in $D = 2$ to count the $\nu_0$ mode with $d_\nu = 1$ instead 
of $c_0 = 2$.
Replacing $\hat \nu = 1/\Delta$, we see that we do not get any logs.

With this result, we have already obtained the log coefficient from the second term 
in~\eqref{eq:lnRlsplit}, which multiplies the same sum with the $2 \ln \Delta$ constant.
To get the entire $p|_{d_\nu}$ contribution to the power in~\eqref{eq:SigmaDpDef}, we pick out 
the constant part of $\hat \nu^0 \to (1/\Delta)^0$ of Bernoulli polynomials in~\eqref{eq:dnuSumD234},
which is just the Bernoulli number
\begin{align} \label{eq:dnuSumConst}
  \sum_{\nu  = \nu_0}^{\hat \nu} d_\nu \biggr|_\text{const} 
  = \sum_{j=0}^{D-2} \frac{c_j}{j + 1} \left(B_{j+1} + \delta_{j 0} - B_{j+1}(\nu_0) \right) - \delta_{D,2} \, .
\end{align}
We need to carefully remove the $d_{\nu_1} = D$ zero modes at $l = 1$ and multiply everything 
by 2 to extract the coefficient in front of $\ln \Delta$ from the degeneracy sum
\begin{align}
  p \bigl|_{d_\nu} = \left \{
    2 \left( \underline{1} - 2 \right) 			= -2 \, , 			
    2 \left(\underline{\frac{1}{4}} - 3 \right) = -\frac{11}{2} \, ,
    2 \left(0 - 4 \right) 			= -8  			
  \right \} \, .
\end{align}
For even $D$, the $c_j$ are also even, the Bernoulli numbers with odd index vanish, 
$B_{j+1} \to 0$ except for $B_1 = -1/2$.

The last two terms of~\eqref{eq:lnRlsplit} also give us a log, this time from the sum 
that has a $\Delta$ dependence since $\hat \nu \sim 1/\Delta \gg 1$, and the precise 
separation does not affect the log coefficient.
The upper end of the sum becomes large in the TW, and we can justify the Euler-Maclaurin 
(EuMac) approximation
\begin{align} \label{eq:SigmaDEM}
\begin{split}
  \sum_{\nu_0}^{\hat \nu} \sigma_D &\simeq \int_{\nu_0}^{\hat \nu} \sigma_D \, \text{d} \nu + 
  \frac{\sigma_D(\hat \nu) + \sigma_D(\nu_0)}{2} 
  \\
  &+ 
  \sum_{k=1}^{\lfloor q \rfloor} \frac{B_{2k}}{(2k)!} 
  \left(\sigma_D^{(2k-1)}(\hat \nu) - \sigma_D^{(2k-1)}(\nu_0) \right) + {\cal R}_q \, ,
\end{split}
\end{align}
with ${\cal R}_q$ the remainder. 
Applying the EuMac approximation to the third term in~\eqref{eq:lnRlsplit}, we get
\begin{align}
  \sigma_2 &= 4 \ln \nu \, , &
  \textstyle \int &= 4 \hat \nu \ln \hat \nu - 4 \hat \nu \, , \tfrac12 \sigma_2 = 
  \underline{2 \ln \hat \nu} \, ,
  \\
  \sigma_3 &= 4 \nu \ln \nu \, , &
  \textstyle \int &= 2 \hat \nu^2 \ln \hat \nu - \hat \nu^2 \, ,
  \tfrac12 \sigma_3 = 2 \hat \nu \ln \hat \nu \, , \tfrac{1}{12} \sigma'_3 = 
  \underline{\tfrac{1}{12} (4 \ln \hat \nu} + 4 ) \, ,
   \\
  \sigma_4 &= 2\nu^2\ln\nu \, , &
  \textstyle \int &\sim \hat \nu^3 \ln \hat \nu \, , 
  \tfrac12 \sigma_4 \sim \hat \nu^2 \ln \hat \nu \, , \,
  \tfrac{1}{12} \sigma'_4 \sim \hat \nu \ln \hat \nu \, , \, 
  \tfrac{B_4}{4!} \sigma'''_4 \sim \tfrac{1}{\hat \nu} \, .
\end{align}
Reading off the coefficients in front of $\hat \nu^0 \ln \hat \nu$ and taking into account
the $\ln \hat \nu \to - \ln \Delta$ proportionality\footnote{The precise position of the 
splitting point is irrelevant; multiplying the splitting point by a positive constant $\kappa$,
$\hat \nu = \kappa/\Delta$, would not change the coefficient of the $\ln \Delta$.} 
adds $\{-2, -1/3, 0 \}$, respectively, to the power of $p$.

We continue with the last term of~\eqref{eq:lnRlsplit}, which, at large
multipoles, behaves as $\sigma_D \simeq -d_\nu \nu_1^2/\nu^2 + \dots$.
The $\hat \nu^0 \ln \hat \nu$ term arises when we multiply the expansion with $d_\nu$, 
and a $1/\nu$ term appears under the integral.
Of $D = 2, 3, 4$, this occurs only in $D = 3$, where $d_\nu = 2 \nu$ combines with the expansion of
the log, such that
\begin{align}
  D &=3 : & -2 \nu \frac{9}{4 \nu^{2}} &= -\frac{9}{2\nu} \, , 
  & \int^{\hat \nu} &= -\frac{9}{2} \ln \hat \nu \, ,
\end{align}
which gives a $+9/2$ contribution to $p$.
Collecting all of the pieces above, we have
\begin{align} \label{eq:mpover2}
  -\frac{p}{2} = 
  \left \{
    -\frac{-2 - 2 + 0}{2} = 2 \, , 	
    -\frac{-\frac{11}{2} - \frac{1}{3} + \frac{9}{2}}{2} = \frac{2}{3}\, , 
    -\frac{-8 + 0 + 0}{2} = 4  	
  \right \} \, ,
\end{align}
for $D = 2, 3, 4$, which reproduces the previously known powers in~\eqref{eq:ApowersOld},
showing that they indeed have a purely IR origin.

The same three steps go through for any $D$.
The first contribution is the constant part~\eqref{eq:dnuSumConst} of the degeneracy 
sum with the $d_{\nu_1} = D$ zero modes removed, multiplied by the factor of 2 of 
$2 \ln \Delta$ in~\eqref{eq:lnRlsplit}, giving us
\begin{align} \label{eq:pdnuGen}
  p \bigl|_{d_\nu} = 2 \left( \sum_{j=0}^{D-2} \frac{c_j}{j + 1}
  \left(B_{j+1} + \delta_{j0} - B_{j+1}(\nu_0) \right) - \delta_{D,2} - D \right) \, .
\end{align}

The second one comes from the third term of~\eqref{eq:lnRlsplit}, where we use the 
EuMac approximation.
At the upper end, a $\hat \nu^0 \ln \hat \nu$ term appears only when all the powers of 
$\nu$ in front of the log are removed.
For $j = 0$, this is the $\sigma_D(\hat \nu)/2$ term, which gives $c_0 \ln \hat \nu$.
For $j \geq 1$, we need $j$ derivatives, 
$\partial_\nu^j \left( \nu^j \ln \nu \right) = j! \ln \nu + \text{const.}$, and
the EuMac series contains only the odd ones, so that $j = 2 k - 1$ comes with
$2 c_j \, j! \, B_{2k}/(2k)! = 2 c_j B_{j+1}/(j+1)$, while the even $j \geq 2$ never 
produce a log.
Since the odd Bernoulli numbers vanish beyond $B_1$, we can write all the cases at once,
and with $\ln \hat \nu \to - \ln \Delta$ we have
\begin{align} \label{eq:plnnuGen}
  p \bigl|_{\ln \nu} = - 2 \sum_{j=0}^{D-2} \frac{c_j}{j + 1} \left(B_{j+1} 
  + \delta_{j0} \right) \, ,
\end{align}
which reproduces the $\{-2, -1/3, 0 \}$ terms above.

The third one comes from expanding the log at large $\nu$ in the last term 
of~\eqref{eq:lnRlsplit}
\begin{align}
  d_\nu \ln \left( 1 - \frac{\nu_1^2}{\nu^2} \right) = - \sum_{n \geq 1} \frac{\nu_1^{2n}}{n}
  \sum_{j=0}^{D-2} c_j \, \nu^{j - 2n} \, ,
\end{align}
where a $1/\nu$ term appears when $j = 2n - 1$ and integrates into 
$\ln \hat \nu \to -\ln \Delta$, such that
\begin{align} \label{eq:pnu1Gen}
  p \bigl|_{\nu_1} = \sum_{n \geq 1} \frac{c_{2n-1}}{n} \, \nu_1^{2n} \, .
\end{align}
Only the odd $c_j$ enter here, and this piece is there for odd $D$ only; in $D = 3$ with 
$n = 1$, it gives the $2 \cdot (3/2)^2 = 9/2$.

Adding up~\eqref{eq:pdnuGen},~\eqref{eq:plnnuGen} and~\eqref{eq:pnu1Gen}, the 
$B_{j+1} + \delta_{j0}$ terms cancel.
To evaluate the Bernoulli polynomials at $\nu_0$, we note that the degeneracy factor 
for $D \geq 3$ can be written as a product of monomials
\begin{align} \label{eq:dnuProd}
  d_\nu = \frac{2 \nu}{(D-2)!} \prod_{i=1}^{D-3} \left( \nu - \nu_0 + i \right) \, ,
\end{align}
that vanish at all the points $\nu_0 - 1, \nu_0 - 2, \ldots$ that lie below the start 
of the sum, down to $\nu = 0$ for even and $\nu = 1/2$ for odd $D$.
Using the recursion $B_{j+1}(x+1) = B_{j+1}(x) + (j+1) x^j$, we can move the argument
of the $B_j$ polynomials from $\nu_0$ down to these points
\begin{align} \label{eq:BernShift}
  \sum_{j=0}^{D-2} \frac{c_j}{j+1} \, B_{j+1}(\nu_0) = 
  \sum_{j=0}^{D-2} \frac{c_j}{j+1} \, B_{j+1}(\nu_0 - \lfloor \nu_0 \rfloor) + 
  \sum_{\nu = \nu_0 - \lfloor \nu_0 \rfloor}^{\nu_0 - 1} d_\nu \, ,
\end{align}
where the last sum over $d_\nu$ vanishes because the $d_\nu$ polynomial is zero 
for each term.
%
%
For even $D \geq 4$, only the even $j \geq 2$ appear and $B_{j+1}(0) = B_{j+1} = 0$
such that only the zero-mode removal survives\footnote{The 
$D = 2$ case is special because $d_{\nu_0} = 1$ instead of $c_0 = 2$. 
Subtracting the overcounted mode from~\eqref{eq:pdnuGen} cancels the $c_0 B_1 = -1$, 
and the result is the same.}.
For odd $D = 2m+1$, only the odd $j = 2n-1$ appear and the Bernoulli polynomials
get evaluated at their midpoint to produce Bernoulli numbers $B_{2n}(1/2) = \left( 2^{1-2n} - 1 \right) B_{2n}$.
Collecting all of the steps above, we get to the compact form
\begin{align} \label{eq:mpover2Gen}
  -\frac{p}{2} = D + 
  \begin{cases}
    0 \, , & \text{ even } D \, ,
    \\
    \sum_{n=1}^{m}\frac{c_{2n-1}}{2n} \left( \left( 2^{1 - 2n} - 
    1 \right) B_{2n} - \left(\frac{D}{2}\right)^{2n} \right) \, ,
    & \text{ odd } D = 2m+1 \, .
  \end{cases}
\end{align}

\begin{figure}[ht]
  \centering
  \includegraphics[width=\textwidth]{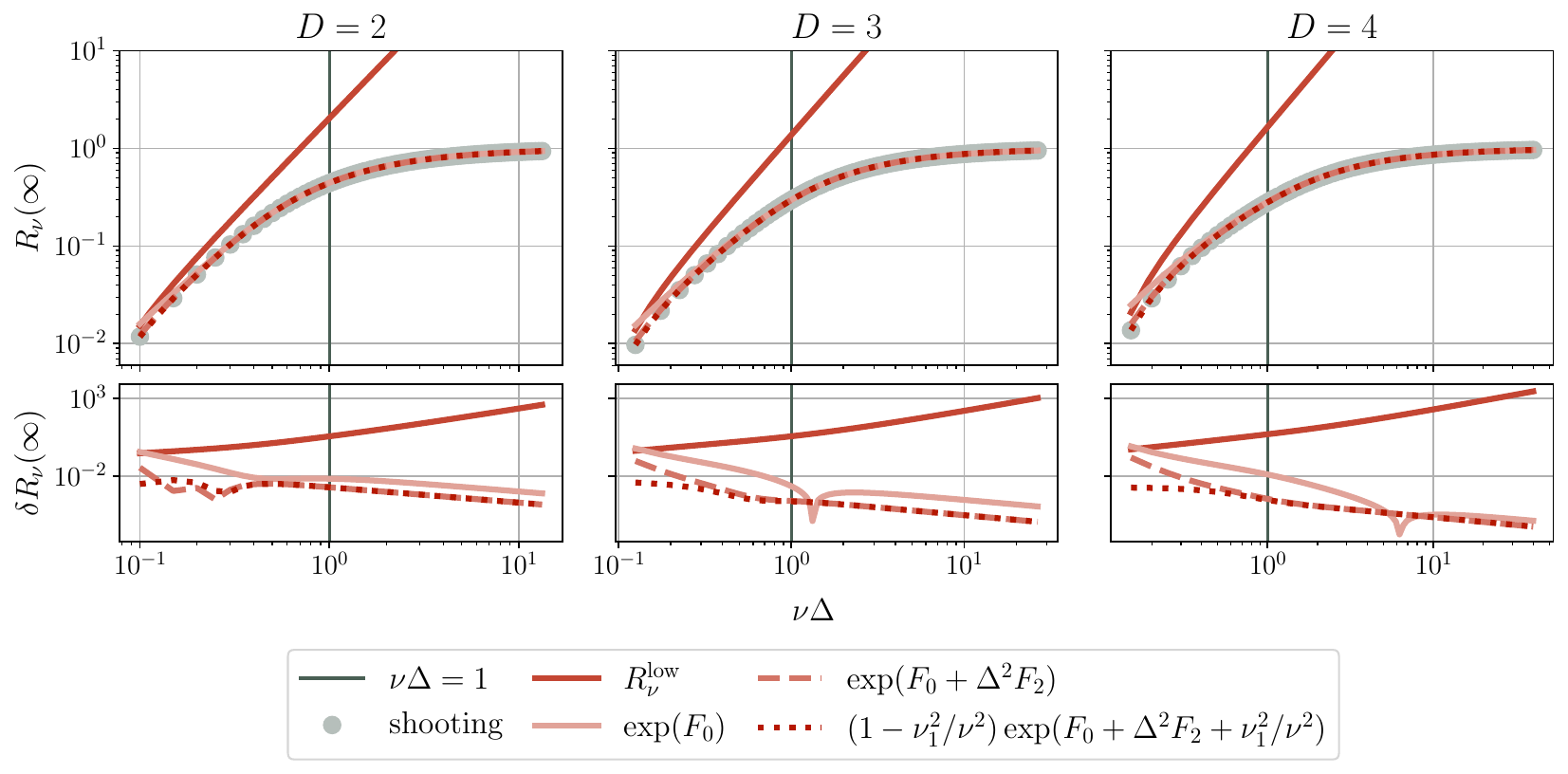}
  \caption{The numerical $R_\nu$ (points) for $\Delta = 0.05$ in $D = 2, 3, 4$, compared with
  $R_\nu^{\text{low}}$ of~\eqref{eq:RlLow}, the generic form at leading and second order, 
  $\exp(F_0)$ and $\exp(F_0 + \Delta^2 F_2)$, respectively, and the generic form~\eqref{eq:RnuGenZM} 
  with all the zero-mode terms.
  The vertical line marks $\nu = 1/\Delta$, the upper end of the IR sum~\eqref{eq:DetSppLow}, 
  and the lower panels show the relative deviation from the numerics.}
  \label{fig:RnuLowGen}
\end{figure}

In the above calculation, we used $R_\nu^{\text{low}}$ all the way up 
to $\hat \nu \sim 1/\Delta$, where we know that the low multipole 
expansion breaks down.
%
%
Fig.~\ref{fig:RnuLowGen} shows how well $R_\nu^{\text{low}}$ describes the fluctuations in 
this range, compared with the numerical $R_\nu$ and the generic form of Sec.~\ref{subsec:GenMultFluct}.
For the latter, we take $F_0$ and $F_2$ together with the zero-mode terms $-(\nu_1/\nu)^{2n}/n$ 
of all orders from~\eqref{eq:F2ny0}, which sum to $\ln (1 - \nu_1^2/\nu^2)$,
\begin{align} \label{eq:RnuGenZM}
  R_\nu \simeq \left( 1 - \frac{\nu_1^2}{\nu^2} \right) \exp \left( F_0 + \Delta^2 F_2 
  + \frac{\nu_1^2}{\nu^2} \right) \, ,
\end{align}
where the last term in the exponent removes the $n = 1$ term, which is already part of $F_2$.
$R_\nu^{\text{low}}$ is off by about $30\%$ already at $\nu \Delta \simeq 0.1$, and at the 
upper end of the sum, $\nu \simeq 1/\Delta$, it is larger than the numerical $R_\nu$ by 
a factor of $\sim 5$.
The generic form~\eqref{eq:RnuGenZM} instead agrees with the numerics to better than a percent
at all $\nu$, with a remainder of order $\Delta^4$.
The zero-mode terms are important only at the lowest $\nu$, where $\exp(F_0)$, which has none 
of them, and $\exp(F_0 + \Delta^2 F_2)$, which has only the first one, deviate from the numerics, 
while~\eqref{eq:RnuGenZM} does not.
This is clearly visible in $D = 3, 4$.
In $D = 2$, the effect is smaller because there $\nu_1/\nu \leq 1/2$, and beyond the first multipole 
the higher zero-mode terms are comparable to the $\Delta^4$ remainder, which at $\Delta = 0.05$ is 
larger than in $D = 3, 4$.
For smaller $\Delta$, the improvement is as clear as in $D = 3, 4$.
Summed over the $\sim \Delta^{1-D}$ modes close to $1/\Delta$, counting degeneracies, the ${\cal O}(1)$ error of 
$\ln R_\nu^{\text{low}}$ adds up to a contribution of the same order as the leading term of 
$\Sigma_D$, which is $\propto \Delta^{1-D}$.

In summary, we have shown that the powers of $\Delta$ 
in~\eqref{eq:ApowersOld} can be obtained by summing over the low multipoles.
This sum gets the coefficient $p$ of $\ln\Delta$ right, independently of 
where we place the cutoff $\hat\nu \sim 1/\Delta$.
However, as is clear from Fig.~\ref{fig:RnuLowGen}, it cannot be used to 
calculate the leading term of $\Sigma_D$, which requires the fluctuations 
at generic multipoles.

At leading order in the thin wall expansion, the short wavelength fluctuations are 
already accounted for in the physical surface tension and the energy density 
difference between the two vacua~\cite{Voloshin:1985id, Voloshin:2004pb}.
Here, we would like to compute their contribution explicitly in terms of 
the parameters of the scalar potential.
As we shall see, finite parts remain after renormalization, which are 
parametrically larger than the IR logarithms in the thin wall limit.

%
\subsection{Regularization of the full sum} \label{sec:SumRenRecipe}

Let us turn to the full sum in~\eqref{eq:multisumdef}, which extends to $\nu = \infty$.
The degeneracy factor introduced in~\eqref{eq:SppDefdnu}
up to $D=4$ is 
\begin{equation}
 d_\nu = \frac{2}{(D-2)!}\nu^{D-2} \propto y^{D-2}   \, .
\end{equation}
Together with the large $y$ asymptotic expansions
of $F_{2n}(y)$ [see~\eqref{eq:largeyFn}], which enter into $\ln R_\nu = \sum F_{2n}(y) \Delta^{2n}$
and go as inverse odd powers of $y$, we have schematically
\begin{equation}
  \sideset{}{'}\sum_{\nu = \nu_0}^\infty d_\nu \ln |R_\nu|
  \xrightarrow[]{\ \nu \to \infty \ } \int^\infty {\rm d}y \  y^{D-2} \left( 
  \frac{f_{-1}}{y} + \frac{f_{-3}}{y^3} + \ldots \right) \, .
\end{equation}
For the moment, we are not interested in the $\Delta$ power counting, but in 
the behavior at large multipoles.
The structure of UV divergences is clear: 
logarithmic in $D=2$, linear in $D=3$, quadratic
plus logarithmic in $D=4$. They match what
one expects for the scalar field theory under
consideration, and must be regularized.
We adopt the prescription derived 
in~\cite{Dunne:2006ct, Baratella:2025dum, Shoji:2025jmg}, 
which gives the following regularized sum $\Sigma_D$,
\begin{equation}\label{eq:regpresc}
\Sigma_D =  \sideset{}{'}\sum_{\nu = \nu_0}^\infty d_\nu \left(\ln |R_\nu| - \sum_{j=1}^{\lfloor D/2 \rfloor} \frac{I_{2j-1}}{\nu^{2j-1}}  \right) + \tilde I_{D-1}   \, .
\end{equation}
In $D = 2$, $d_{\nu_0} = 1$ and the subtraction starts at $\nu_1 = 1$, since $\nu_0 = 0$.
Here the sum in the parentheses runs over positive integers up to the floor of $D/2$, with
\begin{align}
I_{2j-1} & = \binom{1/2}{j} \int_0^\infty {\rm d}\rho \ \rho^{2j-1} \left( \left[ V^{(2)} \right]^j - \left[ V^{(2)}_{\rm FV} \right]^j  \right)  \, , 
\label{eq:Iasdef}
\\
\begin{split}
\tilde I_{D-1} & = -\frac{2(-1)^{D/2}\Omega}{(4\pi)^{D/2} (D/2)!}
\int_0^\infty {\rm d}\rho \ \rho^{D-1} \left( \left[ V^{(2)} \right]^{D/2} - \left[ V^{(2)}_{\rm FV} \right]^{D/2}  \right)
\\
& \qquad \times \left(\frac{1}{\epsilon} + \ln\frac{\mu\rho}{2} + \gamma_E + c_D   \right) \, ,     
\end{split}
\label{eq:Itildedef}
\\
c_2 & = 0 \, , \qquad c_4 = 1 \, ,
\end{align}
and nonvanishing $\tilde I_{D-1}$ only in even $D$.
This amounts to the $\overline{\rm MS}$ prescription in dimensional regularization, the same 
we used to compute the renormalized action $S_R$, which is important for the consistency of 
the calculation.
In $D=2$ we have to remove the term with $I_1$ in the sum and add back $\tilde I_1$; in $D=3$ 
we only have to remove $I_1$; in $D=4$ we have to remove two terms in the sum, $I_1$ and $I_3$,
and add back $\tilde I_3$, and so on.
The subtracted multipole sum is then finite.

Equation~\eqref{eq:regpresc} is generic up to $D=4$, and applies in any regime, not only 
in the thin wall. 
As we took the log of the functional determinant, the combination $S_R + \frac{1}{2} \Sigma_D$
that enters in the decay rate~\eqref{CCGammaHere} must be independent of $(1/\epsilon + \ln\mu)$. 
Comparing~\eqref{eq:Itildedef} to \eqref{eq:StildeD}, we have\footnote{
In~\eqref{eq:Itildedef} we use $\ln\frac{\mu \rho}{2} = \ln\frac{\mu}{m} + \ln\frac{r}{2} + \ln\frac{m\rho}{r}$.
}
\begin{equation}\label{eq:ItSDcanc}
  \tilde I_{D-1} = -2 \tilde S_D \left(\frac{1}{\epsilon} + \ln\frac{\mu}{m} + \ln\frac{r}{2} 
  + \gamma_E +c_D \right) + \frac{2}{(D-2)!} I_{D-1}^{\ln} \, ,    
\end{equation}
which makes the cancelation of $(1/\epsilon + \ln \mu)$ manifest.
This must happen, as the decay rate is a physical observable.
The last term in~\eqref{eq:ItSDcanc}, switching to dimensionless variables, is given by
\begin{equation} \label{eq:Itlog}
  I_{D-1}^{\ln} = \binom{1/2}{D/2} \int_0^\infty {\rm d}\bar\rho \ \bar\rho^{D-1} \left( \left[
  \bar V^{(2)} \right]^{D/2} - \left[\bar  V^{(2)}_{\rm FV} \right]^{D/2}  \right) \ln \frac{\bar\rho}{r} \, ,
\end{equation}
where we have used the identity
\begin{equation}
 \frac{2}{(D-2)!}\binom{1/2}{D/2} = - \frac{2(-1)^{D/2}\Omega}{(4\pi)^{D/2}(D/2)!} \, .   
\end{equation}
We can write
\begin{equation}
  \tilde I_{D-1} = \frac{2}{(D-2)!} \left[I_{D-1}   \left(\frac{1}{\epsilon} + \ln\frac{\mu r}{2m} 
  + \gamma_E + c_D   \right) + I_{D-1}^{\ln} \right]\, .
\end{equation}

With these generic formulae in hand we can specialize to our thin wall expansion.
We already evaluated the leading order terms in $I_{1,3}$ and $\tilde I_{1,3}$ in~\cite{thinwall}. 
In this work we include the $\Delta^2$ corrections and adopt the notation
\begin{equation}
  I_p = I_p^{[0]}+ \Delta^2 I_p^{[2]} \, .   
\end{equation}
We find
\begin{align} \label{eq:I1Delta2}
  I_1 &\simeq \frac{3 r_0 (r_0 - 2)}{2\Delta}
  - \frac{\Delta}{4 r_0} \left( 33 r_0^3 - 138 r_0^2 + 108 r_0 - 24
  + 2\pi^2 \left( 3 r_0 - 2 \right) \left( 2 r_0 - 1 \right) \right)
  \, ,
  \\ \label{eq:I3Delta2}
  I_3 &\simeq -\frac{3r_0^3(r_0-2)}{8 \Delta^3}  + \frac{3r_0(r_0-2)}{16 \Delta}\left(33 r_0^2 - 24 r_0 + 
  8 \pi^2 r_0 - 4\pi^2 \right) 
  \, .
\end{align}
These act as an important check on our calculation of the fluctuations: the coefficients of the
asymptotic expansions
$ F_{0,2}(y \to \infty) = f_{-1}^{[0,2]}/y + f_{-3}^{[0,2]}/y^3$ must be such that
\begin{align}
  f_{-p}^{[0,2]} &= \left(\frac{\Delta}{r_0}\right)^p I_p^{[0,2]} \, ,
\end{align}
for the sum over multipoles to be finite. 
This is checked explicitly by comparing~\eqref{eq:F0yinf} and~\eqref{eq:fnlarge} to~\eqref{eq:I1Delta2} 
and~\eqref{eq:I3Delta2}.

For the log contribution of~\eqref{eq:Itlog}, we find
\begin{align} \label{eq:I3}
I^{\ln}_1 &= - \frac{3 r_0^2}{4\Delta}
  + \frac{\Delta}{8} \left( 3  \left( 11 r_0^2 - 24 r_0 + 8 \right)
  + 4\pi^2 \frac{\left( 3 r_0^2 - 1 \right)}{r_0} \right)
  \, , \\
  I^{\ln}_3 &= \frac{3 r_0^4}{32 \Delta^3}
  - \frac{1}{64 \Delta} \left( 3r_0 \left( 33 r_0^3 - 48 r_0^2 + 112 r_0 - 80 \right)
  + 8\pi^2 r_0\left( 3 r_0^2 + r_0 - 5 \right) \right)
  \, . 
\end{align}
We now have all the ingredients to perform the sum in~\eqref{eq:regpresc} in the TW expansion.

{\bf Higher dimensions.}
Two features of~\eqref{eq:regpresc} are special to $D \leq 4$, and both follow from the
degeneracy factor.
Up to four dimensions $d_\nu = 2 \nu^{D-2}/(D-2)!$ is a single power of $\nu$; from $D = 5$ on
it is a polynomial,
\begin{align} \label{eq:dnuD56}
  d_\nu \Big|_{D=5} &= \frac{\nu \left( 4 \nu^2 - 1 \right)}{12} \, , &
  d_\nu \Big|_{D=6} &= \frac{\nu^2 \left( \nu^2 - 1 \right)}{12} \, ,
\end{align}
odd in $\nu$ for odd $D$ and even for even $D$.
The consequence is immediate.
A term $I_{2j-1}/\nu^{2j-1}$ of the asymptotic series, weighted by a monomial $\nu^k$ of the degeneracy,
gives $\sum_\nu \nu^{k-(2j-1)}$, which diverges as a power for $k \geq 2j-1$ and logarithmically for
$k=2j-2$.
Each monomial of $d_\nu$ therefore places exactly one logarithmic divergence, at $k=2j-2$, which happens
exclusively in even $D$,
and it is only these that have to be renormalized.
In odd $D$ the exponents $k$ are odd, so there are no
logarithmic divergences.

In $D = 6$ there are two log divergent terms, at $j = 3$ and $j = 2$, so the single
$\tilde I_{D-1}$ of~\eqref{eq:regpresc} becomes $\tilde I_5 + \tilde I_3$.
Each is weighted by the coefficient of the monomial that produced it, $1/12$ and $-1/12$
respectively~\cite{Shoji:2025jmg}, rather than by the coefficient of~\eqref{eq:Itildedef}, and we note the
opposite sign of the second.
Their integrals differ in character.
The one in $\tilde I_3$ is the $j = 2$ case of~\eqref{eq:Iasdef}, unchanged from $D = 4$,
since the heat kernel coefficients contain no derivative term that survives integration by
parts below $j = 3$.
The one in $\tilde I_5$ does not follow from~\eqref{eq:Iasdef}, 
but also contains the term $(\partial_\mu V^{(2)})^2$
of~\eqref{eq:b3}.
That is what cancels against 
the two-derivative counterterm~\eqref{eq:Lctder} 
in the sum $S_R + \Sigma_D / 2$.
The finite parts accompanying the poles, the analogue of $c_D$ in~\eqref{eq:Itildedef}, have
to be evaluated anew in both cases.

\subsection{Renormalized sum via Mellin transform} \label{sec:GenRenSum}

We want to evaluate the sum in~\eqref{eq:regpresc} as an expansion in the small $\Delta$ parameter.
In~\cite{thinwall} the leading order result, proportional to $1/\Delta^{D-1}$, was obtained via
the Euler-Maclaurin method. In this work we adopt a different strategy and use the Mellin transform (MT)
method instead, which is better suited and cleaner when going beyond the leading order.

Take a generic harmonic sum $\Sigma(x) = \sum_\nu a_\nu \sigma(\omega_\nu x)$, where
$x \in \mathbb R^+$, $a_\nu$ are the coefficients, $\sigma(x)$ is the kernel function, and
$\omega_\nu$ are the frequencies.
By definition, the MT of the sum is given by
\begin{align} \label{eq:MTGen}
  \Sigma^*(s) &= \sum_\nu a_\nu \int_0^\infty \dd x \, x^{s-1} \sigma \left(\omega_\nu x \right)
  = \sum_\nu a_\nu \omega_\nu^{-s} \int_0^\infty \dd y \, y^{s-1} \sigma \left(y \right)
  = \Lambda(s) \sigma^* \left( s \right) \, ,
\end{align}
where $\Lambda(s) = \sum_\nu a_\nu \omega_\nu^{-s}$ is the Dirichlet sum, and we exchanged
the integral and the sum, assuming it converges.
This gives us the MT of the sum with poles of $\Sigma^*(s)$ positioned in the complex $s \in \mathbb C$
plane. 
In our case, these are always integers $s \in \mathbb Z$ (no fractional powers of $\Delta$) that
lie on the real axis, denoted by the dots in Fig.~\ref{fig:F0F2poles}.
Using the inverse MT, we recover the complete original sum, or even just parts of it (powers of
$x \sim \Delta$ and logs that we are interested in), via Cauchy contour integration,
\begin{align} \label{eq:IMTGen}
  \Sigma(x) &= \frac{1}{2 \pi i} \int_{c - i \infty}^{c + i \infty} \dd s \, x^{-s} \sigma^*(s) \Lambda(s)  \, .
\end{align}
The position of $c$ on the real $s$ axis must lie within the fundamental strip of convergence, 
$c \in \langle \alpha, \beta \rangle$, that exists when the sum is finite.
The edges $\alpha$ and $\beta$ are determined by the powers of $y$ that characterize
how the kernel $\sigma(y)$ behaves at the asymptotes $y=0$ and $y = \infty$.
Picking up the poles of $\sigma^*(s) \Lambda(s)$ via the residue theorem translates 
the position of the pole at $s = p$ to powers of 
$x^{-s \to -p}$, and the summand 
coefficient is given by the residue.
Simple poles $\propto 1/(s-p)$ give power terms $x^{-p}$, and higher order ones $\propto 1/(s-p)^n$ 
multiply them with a polynomial of $\ln x$ up to the power of $n - 1$.

The translation from the generic setup to the thin wall sum, given~\eqref{eq:regpresc}, is
\begin{equation} \label{eq:MTtranslate}
\begin{split}
  a_\nu &= d_\nu \, , \quad \omega_\nu = \nu \, , \quad x = \frac{\Delta}{r_0} \, , \quad
  y = \nu x \, , \\
  \sigma(y) &= F(y) - \sum_{j = 1}^{\lfloor D/2 \rfloor} \frac{f_{-(2j-1)}}{y^{2j-1}} \, , \\
  F(y) & \equiv \ln R_\nu = \sum_{n=0}F_{2n}(y)\Delta^{2n} \, , \quad f_{-(2j-1)} = \left( \frac{\Delta}{r_0} \right)^{2j-1} I_{2j-1} = \sum_{n=0} f_{-(2j-1)}^{[2n]} \Delta^{2n} \, .
  \end{split}
\end{equation}
Since $I_{2j-1} \propto (r_0 / \Delta)^{2j-1}$, the leading term in $f$ is ${\cal O}(\Delta^0)$.
The Dirichlet sum for $D=2,3,4$, recalling that $d_\nu = \frac{2}{(D-2)!} \nu^{D-2} \equiv \delta_D \nu^{D-2}$, is
\begin{align} \label{eq:DirchletSum}
  \Lambda(s) = \sum_{\nu = \nu_2}^\infty \frac{\delta_D}{\nu^{s - D + 2}} = \delta_D \, 
  \zeta \left(s - D + 2, \nu_2 \right) \equiv Z_D(s) \, ,
\end{align}
where $\zeta(s,a)$ is the Hurwitz zeta function\footnote{For higher $D > 4$, the degeneracy 
$d_\nu$ is not a single term; it becomes a polynomial in $\nu$, and we get $\Lambda$ as a finite sum 
of $\zeta$ functions.}.
The series for $Z_D$ converges for $\text{Re}(s)>D-1$, and its continuation has a single pole 
at $s = D - 1$ with residue $\delta_D$, for $D=2,3,4$.
In the following sum we retain only the $n=0,1$ terms in both $F$ and the subtractions in~\eqref{eq:MTtranslate}.
We include the zero-mode terms with $n\geq2$ separately in Sec.~\ref{subsec:Sigzm}.
We thus compute
\begin{align} \label{eq:SumIMT}
  \hat \Sigma_D(\Delta) & \equiv \sum_{\nu = \nu_2}^\infty d_\nu \sigma(\nu x) = \frac{1}{2 \pi i} 
  \int_{c - i \infty}^{c+i \infty} \dd s 
  \, \left(\frac{r_0}{\Delta} \right)^s F^*(s) Z_D(s) \, .
\end{align}
Both in~\eqref{eq:DirchletSum} and \eqref{eq:SumIMT},
we start the sum with an off-set $\nu_2 = D/2 + 1$. 
We will add back the $\nu_0$ and $\nu_1$ modes 
at the end.

The asymptotic subtraction in~\eqref{eq:regpresc} is an ultraviolet operation: it removes the
large-$\nu$ tail of $\ln R_\nu$ up to $1/\nu^{2 \lfloor D/2 \rfloor - 1}$, which is what makes
the multipole sum converge.
In the variable $y$ it amounts to subtracting the pure powers $f_{-(2j-1)}/y^{2j-1}$, and it
does so at all $y$, not only in the asymptotic region, so it changes the kernel at the
infrared end as well: as $y \to 0$ it is the most singular of the subtracted powers that
dominates $\sigma(y)$.
This is what moves the convergence strip, which we determine below.

On the transform itself the subtraction has no effect at all, because the MT of a pure power
vanishes identically,
\begin{align} \label{eq:MTpower}
  \int_0^\infty \dd y \ y^{s-1} \, y^{-p} = 0 \, ,
\end{align}
for the same reason that a scaleless integral vanishes in dimensional regularization.
Splitting $\int_0^\infty \dd y$ into $(0,1) \oplus (1,\infty)$ and continuing each piece into
its forbidden region gives $1/(s-p)$ from the small $y$ end and $-1/(s-p)$ from the large $y$
end: an infrared and an ultraviolet pole that cancel.
Applied to $F$, this says that the subtraction cancels the ultraviolet pole of $F^*$ at
$s = 2j-1$, whose residue is $-f_{-(2j-1)}$, and puts an infrared pole of exactly the same
residue in its place.
The transform is therefore unchanged, $\sigma^*(s) = F^*(s)$, which is why $F^*$ appears
in~\eqref{eq:SumIMT}.
The poles of $F^*$ at $s = 2j-1$ are therefore untouched, and we read their residues
$-f_{-(2j-1)}$ off the large $y$ expansion of $F$ as in~\eqref{eq:ResFstar}: they are
ultraviolet poles, with the asymptotic coefficients $I_{2j-1}$ of~\eqref{eq:Iasdef} as
residues.
What the subtraction changes is the strip in which the contour may be placed.
The fundamental strip of $F^*$ itself is $\langle 0, 1 \rangle$, whereas the sum
in~\eqref{eq:SumIMT} is that of $\sigma$, whose strip the subtracted powers push upwards.
The contour $c$ must lie in the common convergence strip of the subtracted kernel $\sigma$ and of $Z_D$,
which we determine below.
%
%

To carry out the sum, we need the MT of $F$.
From~\eqref{eq:MTtranslate} we can write
$F^*(s)= \sum_{n} \Delta^{2n} F_{2n}^*(s)$.
A pole of $\Delta^{2n} F_{2n}^* Z_D$ at $s = p$
contributes
\begin{align} \label{eq:MTorder}
  {\cal R}^{[2n]}_{p,D} &\equiv \Delta^{2n} \, \text{Res}_{s=p} \left( F_{2n}^*(s) Z_D(s) x^{-s} \right)
  \; \propto \; \Delta^{2n - p} \, ,
\end{align}
so that the order in $\Delta$ is fixed by the pole position alone.
The physical meaning of each pole follows from which end of the $y$ integration in~\eqref{eq:MTGen} 
produced it: the $y\to 0$ end is an IR contribution, $y\to \infty$ gives a UV contribution.
The pole at $s = D-1$ of $Z_D$ comes from large $\nu$,
which means large $y$, so it is a UV one. 
Two consequences follow before any transform is computed.
First, apart from the zero-mode contribution at $s=2n$ for $n\geq1$, the rightmost pole 
we collect is at $s = D-1$, giving $\Delta^{2n+1-D}$.
The leading term ($n=0$) is $\Delta^{1-D}$, the same power as in the leading term of the 
bounce action.
Second, the ultraviolet poles of each function separately sit at one parity: those of $F^*$
at odd $s$, because the large $y$ expansion of $F(y)$ only contains inverse odd powers of
$y$, and those of $Z_D$ at $s = D-1, D-3, \ldots$, odd in even $D$ and even in odd $D$.

\begin{figure}[htbp]
  \centering
  \resizebox{0.85\linewidth}{!}{%
  \includegraphics{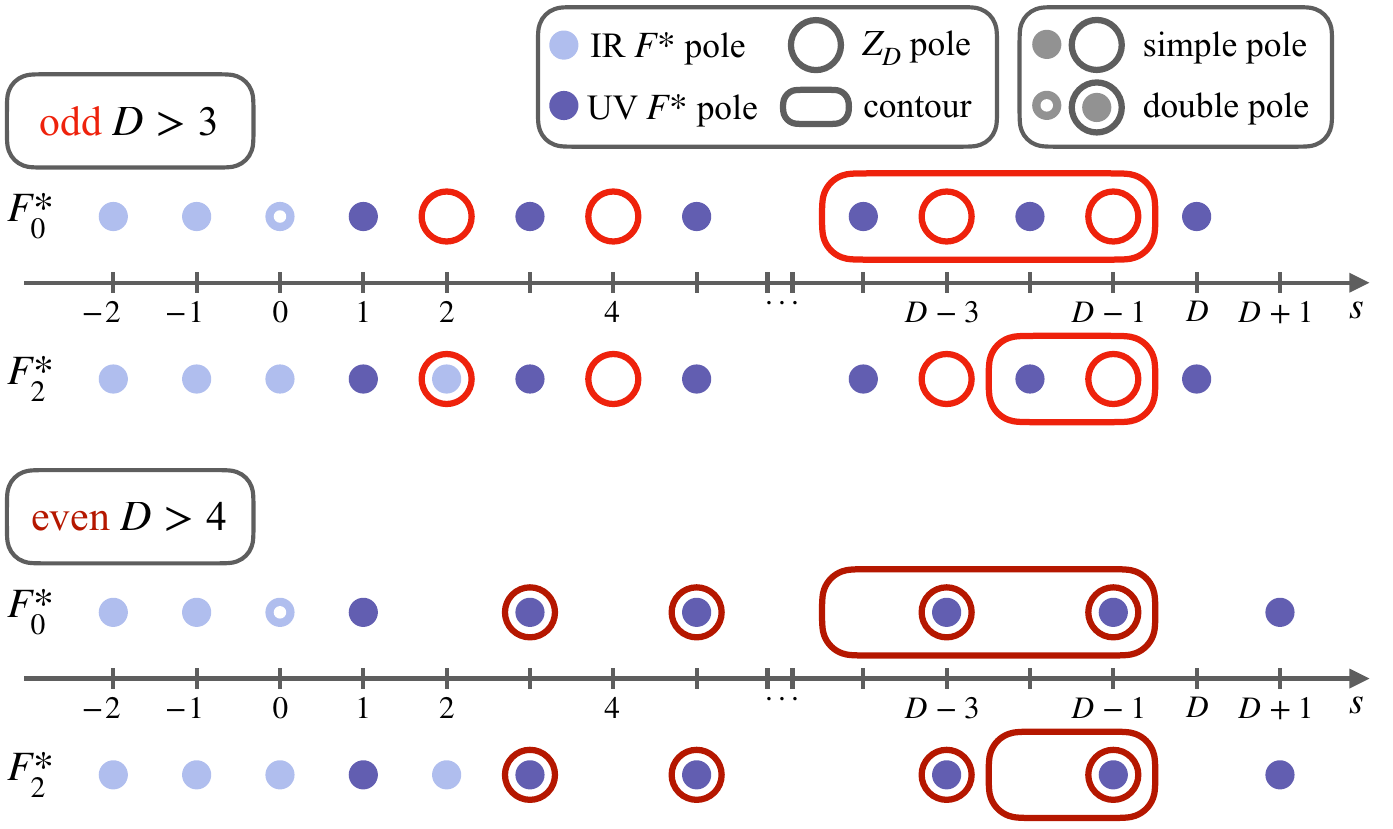}%
}
\caption{
Poles of $F_0^*(s) Z_D(s)$ and $F_2^*(s) Z_D(s)$ in the Mellin sum~\eqref{eq:SumIMT},
for general $D$.
The dots are the poles of $F_0^*$ and $F_2^*$ from Fig.~\ref{fig:F0F2poles}.
All poles at $s \leq 0$ are IR, as is the zero-mode pole of $F_2^*$ at $s = 2$, while the poles at
odd $s > 0$ are UV.
The circles mark the poles of $Z_D$, in red for odd and in dark red for even $D$, and a circle
around a dot is a double pole, where a pole of $Z_D$ coincides with the one of $F^*$.
The rounded contours enclose the poles whose residues we collect, from the contour position $c$
down to where we truncate the expansion, at $s = D-4$ for $F_0^*$ and $s = D-2$ for $F_2^*$.}
\label{fig:F0F2ZDevenodd}
\end{figure}

In even $D$ the two families coincide, so by~\eqref{eq:MTorder} the ultraviolet can populate
only orders of a single parity,
\begin{align} \label{eq:MTparity}
  \text{UV only at } {\cal O}(\Delta^{k}) \text{ with } \quad
  k = 1 - D + 2 j \, , \qquad j = 0, 1, 2, \ldots \, \quad {\rm in \ even} \ D \, ,
\end{align}
while the infrared populates every order $k \geq 0$.
An order with $k < 0$ of the other parity then receives nothing at all, which is why
$\Sigma_4$ has no $\Delta^{-2}$ term, and every order $\Delta^{2j}$ with $j \geq 0$ is purely
infrared, including the $\Delta^0$ term where the surviving $\ln \Delta$ lives.

In odd $D$ the two families do not coincide, and the poles of $F^*$ at odd $s$ fall at the
opposite parity.
The lowest of them, at $s = 1$, still contributes nothing: once the low multipoles
of~\eqref{eq:regpresc} are restored, its coefficient is the regularized
$\sum_{\nu \geq \nu_0} d_\nu / \nu$, which vanishes in every odd dimension we have checked.
In $D = 3$ this is the only such pole inside the contour, so
\eqref{eq:MTparity} holds there as well and the $1/\Delta$ term of $\Sigma_3$ is absent.
This is particular to $D = 3$, however.
From $D = 5$ on the subtraction in~\eqref{eq:regpresc} removes $I_3/\nu^3$ as well, which
raises the lower edge of the convergence strip and brings $s = 3$ inside the contour. 
There the analogous coefficient does not vanish: $\sum_{\nu \geq \nu_0} d_\nu/\nu^3 =
-\pi^2/24$ in $D = 5$, leaving a $\Delta^{-3}$ term in $\Sigma_5$ at the opposite parity.
We therefore use~\eqref{eq:MTparity} for $D = 2, 3, 4$, where it holds, and we will see the
pattern realized in each of those dimensions in Sec.~\ref{sec:results}.

Next we write explicitly the leading $F_0^*$ and next-to-leading $F_2^*$ parts and discuss their 
poles, then we turn to the convergence strips and the evaluation of the sum.

\subsubsection{Mellin transforms of $\mathbf{F_0}$ and $\mathbf{F_2}$} \label{subsec:MellinF0F2}

\begin{figure}[ht]
  \centering
  \resizebox{0.85\linewidth}{!}{%
  \includegraphics{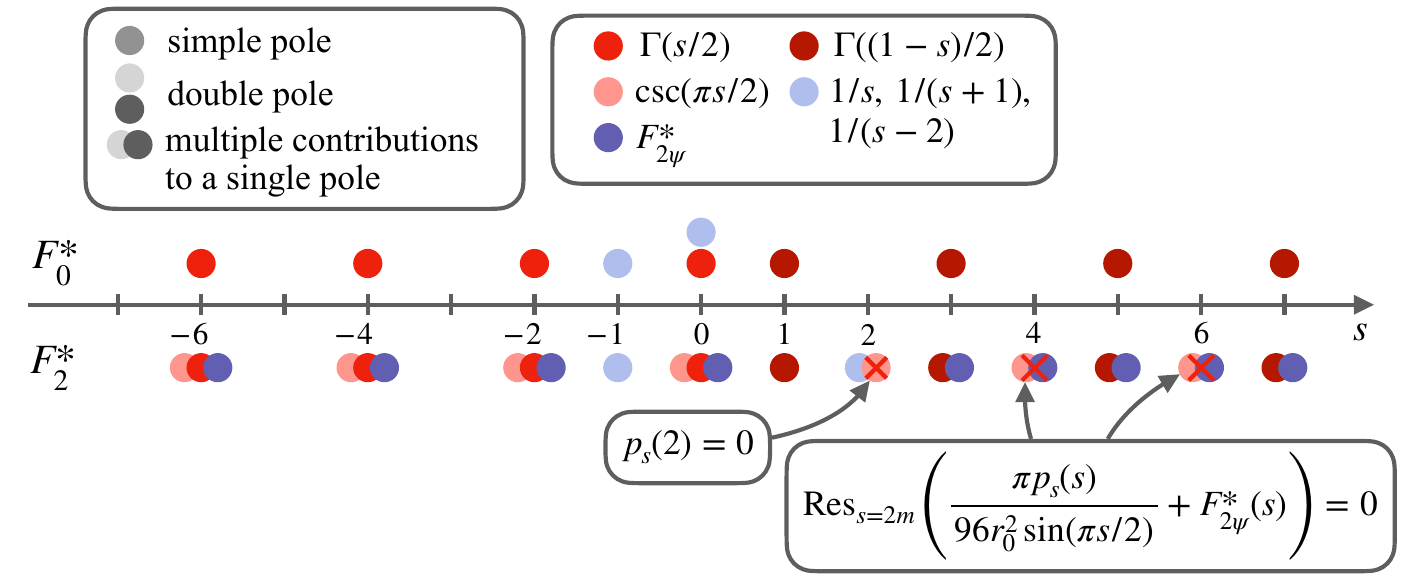}%
}
\caption{Poles of $F_0^*(s)$ and $F_2^*(s)$ in~\eqref{eq:F0star} and~\eqref{eq:F2star}, for a generic $D$.
The poles of $\Gamma(s/2)$ and $\Gamma((1-s)/2)$ come from the small $y$ (IR) and
large $y$ (UV) expansion of $F$, respectively.
Vertically stacked dots are double poles, from the product of two simple poles, and horizontally
overlapping dots are several additive contributions to the same simple pole.
In $F_0^*$, the pole of $\Gamma(s/2)$ and the $1/s$ in the bracket give the double pole at $s=0$.
In $F_2^*$, the red crosses mark the poles that are absent.
At $s=2$ the cosecant pole is removed by the zero $p_s(2)=0$, so only the zero-mode pole from
the bracket remains, and at $s = 4, 6, \ldots$ the cosecant poles cancel against those of $F_{2\psi}^*$.}
\label{fig:F0F2poles}
\end{figure}

{\bf Leading order $\mathbf{F_0^*}$.}
At leading order, we take $F_0$ in~\eqref{eq:F0} and obtain its MT as
\begin{align} \label{eq:F0star}
  F_0^* = 
  \frac{1}{2 \sqrt \pi} \Gamma\left(\frac s2 \right) \Gamma\left(\frac{1-s}{2} \right)
  \left( \frac{3 r_0}{1 + s} - \frac{3}{s} + \frac{1 - s}{s}
  {}_2F_1 (s)\right) \, ,
\end{align}
where ${}_2 F_1(s) \equiv {}_2 F_1(1, s/2; 3/2; -1/3)$.
The position of the poles of $F_0^*$ is shown in~Fig.~\ref{fig:F0F2poles}.
Since the $\Gamma(x)$ function has simple poles at nonpositive integers, the first Gamma
function $\Gamma(s/2)$ has poles at $s = 0, -2, -4, \ldots$ (red dots), and the
second one $\Gamma((1-s)/2)$ at $s = 1, 3, 5, \ldots$ (dark red dots).
The hypergeometric function is entire, i.e.\ it has no poles in $s$, so the bracket in~\eqref{eq:F0star}
has only two poles, at $s = -1$ and $s = 0$ (light blue dots).
The pole at $s = 0$ does not cancel, since ${}_2 F_1(0) = 1$ and the bracket goes as $-2/s$.
Together with the pole of $\Gamma(s/2)$, it gives a double pole at $s=0$,
which produces a $\ln \Delta$ term in the expansion.
This is an IR log, which contributes to the power $p$ that we computed from the low multipoles in~\eqref{eq:mpover2}.
The double pole at $s=0$ can also be read off directly from the small $y$ limit of $F_0$ in~\eqref{eq:F0y0},
\begin{align} \label{eq:F0toF0sIR}
  F_0(y \sim 0) &= 2 \ln y + 3 r_0 - \ln 12 \, , & F_0^*(s \sim 0) = -\frac{2}{s^2} + 
  \frac{3 r_0 - \ln 12}{s} \, .
\end{align}

{\bf Next-to-leading order $\mathbf{F_2^*}$.}
Let us turn to the MT of $F_2$ in~\eqref{eq:F2} that can be computed in a nearly closed form.
Collecting all the rational parts of $F_2$ gives us a similar structure to $F_0^*$ with the two 
$\Gamma$ functions and the hypergeometric ${}_2F_1$ being the same as in $F_0^*$ in~\eqref{eq:F0star}.
We find
\begin{align} \label{eq:F2star}
  F_2^* &= \frac{\Gamma(s/2)\Gamma((1-s)/2) }{2 \sqrt \pi}  
  \left( \frac{51}{2}\frac{r_0}{1 + s} + \frac{\nu_1^2}{r_0^2}\frac{1}{s - 2} - \frac{p_c(s)}{8 r_0^2}
  + \frac{1 - s}{6 r_0^2} \, p_F(s) \, {}_2F_1 (s) \right) 
  \nonumber \\
  & + \frac{\pi \, p_s(s)}{96 r_0^2 \sin \frac{\pi s}{2}} + F_{2\psi}^{*}(s) \, .
\end{align}
The only part that is not in closed form is the last piece $F_{2\psi}^*$, which comes from the $\psi'$ term~\eqref{eq:F2psi}.
It is given by the convergent integral in~\eqref{eq:F2psistar} below, which we evaluate numerically for a fixed $D$.
The three $p_i(s)$ functions are given by
\begin{align} \label{eq:F2starpoly}
  p_F(s) &= 156 r_0 - 69 r_0^2 - 103 - 3 s + \pi^2 \left( 1 - 12 r_0 + s \right) \, ,
  \\
  \begin{split}
    p_c(s) &= r_0^3 \left( 177 - 9 s \right) + 6 r_0^2 \left( 9 s - 
    58 \right) + r_0 \left( 315 - 112 s + s^2 \right)
    \\
    &- 2 \left( 79 - 55 s + s^2 \right) + 4 \pi^2 \left( 1 + s + 6 r_0^2 
    - r_0 \left( 6 + s \right) \right) \, ,      
  \end{split}
  \\
  p_s(s) &= 27 \left( r_0 - 2 \right) \left( 20 - 2 s + r_0 \left( s - 2 \right) \right)
  + 2^{4-s} \, 3^{s/2+1} \left( 22 - 12 r_0 + s \right) \, ,
\end{align}
and the $\psi'$ part is left as an integral in $k$
\begin{align} \label{eq:F2psistar}
  F_{2\psi}^{*}(s) &= \int_1^\infty \dd k \, k \left(k^2 - 1\right)^{\frac{s-2}{2}}
  \left( \frac{3}{r_0 k} \frac{4 \left( r_0 - 1 \right) k^2 + 2 - r_0}{4 k^2 - 1} \right)^2 \psi'(2k) \, .
\end{align}
The poles of $F_2^*$ are also shown in Fig.~\ref{fig:F0F2poles}.
The two Gamma functions give the same poles as in $F_0^*$ and are shown
by (dark) red dots.
In addition, the cosecant term has poles at all even integers (pink dots), and $F_{2\psi}^*$ at
$s = 0, -2, -4, \ldots$, from the integrand near $k = 1$, and at every integer $s \geq 3$, from its
large-$k$ tail (dark blue dots).
The two poles from the terms inside the parentheses 
in the first line of~\eqref{eq:F2star} are at $s=-1$, coming from the linear $y$ term in~\eqref{eq:F2y0}, 
and at $s = 2$, corresponding to the zero mode. 
Unlike in $F_0^*$, there is no additional $1/s$, so the pole at $s = 0$ is simple, like
the other poles at $s = -2n$, in agreement with the absence of $\ln y$ terms in~\eqref{eq:F2y0}.
Their residues are the coefficients $f_{2n}^{[2]}$ of the small $y$ expansion.
On the positive axis, the factor $1 - s$, which multiplies the hypergeometric function, removes its contribution 
to the residue at $s = 1$, although the pole remains in the complete $F_2^*$.

The cosecant term in~\eqref{eq:F2star} also seemingly introduces poles at the positive even integers,
which are absent from the UV expansion of $F_2$.
Let us see how they disappear. 
At $s = 2$, its coefficient vanishes, $p_s(2) = 0$, while $F_{2\psi}^*$ is regular. 
Hence, the residue comes entirely from the explicit pole in the bracket
\begin{equation}
  \text{Res}_{s=2} F_2^*(s) = f_{-2}^{[2]} = -\frac{\nu_1^2}{r_0^2} \, ,
\end{equation}
as required by~\eqref{eq:F2f-2}. 
At the remaining positive even integers, the cosecant poles cancel against 
those of the analytically continued $F_{2\psi}^*$,
\begin{align}
  \text{Res}_{s = 2m} \left( \frac{\pi p_s(s)}
  {96r_0^2\sin(\pi s/2)} + F_{2\psi}^*(s) \right) &= 0 \, , & m &\geq 2 \, .
  \label{eq:csc_psi_cancel}
\end{align}
Thus the rational and $\psi'$ parts separately contain even UV tails, but these disappear when the two 
are added, in agreement with the odd-power expansion discussed in Sec.~\ref{subsec:GenMultFluct}. 
The only positive even pole that remains is the IR zero-mode pole at $s=2$. 
All poles of $F_2^*$ are simple, and double poles arise only when these simple poles coincide with 
those of $Z_D$.

The IR and UV origins of the poles are summarized in Table~\ref{tab:MTdict}.

\begin{table}[ht]
  \centering
  \renewcommand{\arraystretch}{1.3}
  \begin{tabular}{l|l|c}
    in the Mellin plane & in the multipole sum & origin
    \\ \hline
    poles of $\Gamma(s/2)$ at $s = 0, -2, \ldots$ & $y \to 0$, i.e.\ $\nu \ll 1/\Delta$ & IR
    \\
    bracket poles at $s = -1$ and $s = 0$ & $y \to 0$, the linear and $\ln y$ terms & IR
    \\
    poles of $\csc(\pi s/2)$ of $F_2^*$ at $s = 0, -2, \ldots$ & $y \to 0$  & IR
    \\
    zero-mode pole of $F_{2n}^*$ at $s = 2n$ & $y \to 0$, the $\nu_1$ mode & IR
    \\
    poles of $\Gamma((1-s)/2)$ at odd $s > 0$ & $y \to \infty$, i.e.\ $\nu \sim 1/\Delta$ & UV
    \\
    poles of $Z_D$ at $s = D-1$ & $y \to \infty$ & UV
  \end{tabular}
  \caption{Dictionary between the Mellin plane and the multipole sum.
  For the latter we use the variable $y$, related to the multipole $\nu$ as $y =\Delta \nu / r_0$.
  Bracket poles refer to those from the big round
  brackets in~\eqref{eq:F0star} and \eqref{eq:F2star}.
  Poles at $s \leq 0$ are IR, while at $s > 0$ are UV, with the single exception of $s=2n$ from the zero mode in $F_{2n}^*$.
  }
  \label{tab:MTdict}
\end{table}

\subsubsection{Contours, poles, logarithms, residues} \label{subsec:FZD}
With the MTs of $F_0$ and $F_2$ in place, let us return to the sum in~\eqref{eq:SumIMT}.
We first fix the contour, then establish how far down in $\Delta$ the expansion can be
pushed, then isolate the logarithms, and finally collect the residues.
The explicit expressions for $D = 2, 3, 4$ follow in Sec.~\ref{sec:results}.

{\bf Convergence strips and contours.}
The integration contour has to lie in the strip where the transform of the subtracted kernel and the series for $Z_D$ converge.
$Z_D$ requires $\text{Re}(s) > D - 1$, while the strip $\langle \alpha, \beta \rangle$ 
of $F^*$ is set by the behavior of $F$ at the two ends: small $y$ fixes $\alpha$, and 
large $y$ fixes $\beta$.
At the leading order, $F_0$ goes as $\ln y$ at small $y$ and as $1/y$ at large $y$, so 
its strip is $\langle 0, 1 \rangle$, which does not overlap with $\text{Re}(s) > D - 1$, 
and the sum diverges.
The asymptotic terms $I_{2j-1}/\nu^{2j-1}$ that we subtract are pure powers of
$y^{-(2j-1)}$.
They cancel the large $y$ tail of $F$ up to this order and dominate at small $y$, which 
moves the strip to $\langle 2 \lfloor D/2 \rfloor - 1, 2\lfloor D/2 \rfloor + 1 \rangle$.
At the next-to-leading order, the zero-mode term $f_{-2}^{[2]}/y^2$ of $F_2$ in~\eqref{eq:F2y0} 
raises the lower edge to $\alpha = \max(2 \lfloor D/2 \rfloor - 1, 2)$.
Together with $\text{Re}(s) > D-1$ the common strip is
$\langle \max(D-1,\, 2), \, 2 \lfloor D/2 \rfloor + 1 \rangle$, and we place the contour just
above its lower edge, $c = \max(D-1,\, 2) + 1/2$, so that the zero-mode pole at $s = 2$
always lies to its left, as in Fig.~\ref{fig:F0F2ZDevenodd}.

{\bf Valid orders of the expansion.}
Closing the contour to the left, a pole at $s = p$ of $\Delta^{2n} F_{2n}^* Z_D$ gives a term
$\Delta^{2n-p}$, as in~\eqref{eq:MTorder}, multiplied by $\ln \Delta$ if the pole is double.
What we want is the leading term in the $\Delta$ expansion of the sum and as many 
subleading ones as our knowledge of the $F_{2n}$ allows.
So the question is, which poles are we entitled to collect, and down to
which $s$?

Setting aside the zero-mode terms discussed below, the pole of $Z_D$ at $s=D-1$ gives the leading power $\Delta^{2n+1-D}$ at order $n$.
The leading term of the sum is thus $\Delta^{1-D}$, from $F_0$, the same power as the leading
term of the bounce action.
A fixed power of $\Delta$ needs only finitely many $F_{2n}$, which is what makes the
expansion usable at all.
There is one exception: the zero-mode terms $y^{-2n}$ of~\eqref{eq:F2ny0} have their pole at
$s = 2n$, which moves to the right together with $2n$ and gives $\Delta^0$ at every order.
They are the only poles that do not recede as $n$ grows, so we set them aside here and resum
them at the end of this subsection.

With $F_0$ and $F_2$ at hand, we can then reach $\Delta^{4-D}$, one order short of
$\Delta^{5-D}$, where $F_4$ sets in, provided two things hold.
The first is $F_3 = 0$, from~\eqref{eq:Fodd}, since $F_3$ would start precisely at
$\Delta^{4-D}$.
The second is the absence of $1/y^3$ and $1/y^2$ terms in $F_4$, see~\eqref{eq:F2ny0}, which
would contribute at $\Delta$ and at $\Delta^2$, that is at the last order we keep in $D = 3$
and in $D = 2$ respectively.
Both hold, and the expansion is complete from $\Delta^{1-D}$ down to $\Delta^{4-D}$.

This is what fixes the lower end of the contour: we do not collect poles all the way to
$s \to -\infty$, but stop where the orders we can no longer control would begin.
Imposing $2n - p \leq 4 - D$ gives $p \geq D - 4$ for $F_0^*$ and $p \geq D - 2$ for $F_2^*$,
the rounded contours of Fig.~\ref{fig:F0F2ZDevenodd}, so that
\begin{align} \label{eq:SigmaHatD}
  \hat \Sigma_D &\simeq \sum_{D-4 \leq p < c} {\cal R}_{p,D}^{[0]} + \sum_{D-2 \leq p < c}
  {\cal R}^{[2]}_{p,D} \, ,
\end{align}
with ${\cal R}^{[2n]}_{p,D}$ defined in~\eqref{eq:MTorder}.

{\bf Role of $\mathbf{Z_D}$.}
The poles of $F_0^*$ and $F_2^*$ sit at the same $s$ in every $D$, and the dimension changes
only their residues, through $r_0$ and $\nu_1$.
The whole $D$ dependence of the pole structure is therefore carried by $Z_D$, which for
$D = 2, 3, 4$ has a single simple pole, at $s = D - 1 = 1, 2, 3$, and for $D > 4$ several, at
$s = D-1, D-3, \ldots$; these are the red circles in Fig.~\ref{fig:F0F2ZDevenodd}.
Where those circles land is what separates even from odd dimensions.
In even $D$ they sit at odd $s$, on top of the UV poles of $F^*$, and each pair merges into a
double pole.
In odd $D$ they sit at positive even $s$, where $F^*$ has no UV pole at all, so they stay
simple; the one positive even $s$ at the orders considered here at which $F^*$ does have a pole is $s = 2$, the IR zero-mode pole of
$F_2^*$, and that is where the lowest circle lands.
This is the Mellin-plane form of the counting of Sec.~\ref{sec:SumRenRecipe}: there a monomial
$\nu^k$ from $d_\nu$ makes $\sum_\nu \nu^{k-n}$ logarithmically divergent at $n = k+1$,
here the pole of $Z_D$ at $s = k+1$ lands on the UV pole of $F^*$ at the same $s$.
It is also the statement that dimensional regularization produces poles only in even $D$, the
counterpart of $\tilde I_{D-1} = 0$ in odd $D$.

{\bf Where the logarithms come from.}
A $\ln \Delta$ appears only when a pole is double, and it is the factor $x^{-s}$
in~\eqref{eq:SumIMT} that produces it: expanding
$x^{-(s-p)} = 1 - (s-p) \ln x + \ldots $ around the pole, the
$1/(s-p)^2$ part of the integrand picks up the $\ln x = \ln (\Delta/r_0)$.
There are three ways to obtain a double pole.

The first is a pole of $Z_D$ falling on a UV pole of $F^*$, which happens in even $D$ only.
These logarithms are of ultraviolet origin, the Mellin-plane image of the divergence of the
multipole sum, and they cancel against the added-back $\tilde I_{D-1}$
of~\eqref{eq:Itildedef}.
This is no accident: the prescription~\eqref{eq:regpresc} was built so that they do, and they
never reach the final $\Gamma$.

The second is the double pole of $F_0^*$ at $s = 0$, present in every $D$, which comes from
the $\ln y$ in the small $y$ expansion~\eqref{eq:F0toF0sIR}.
It is infrared and it survives, contributing at $\Delta^0$ since $n = 0$ and $p = 0$.

The third arises in odd $D$ only, where the pole of $Z_D$ at $s = 2$ falls on the zero-mode
pole of $F_2^*$.
It is infrared as well, it also survives, and it also contributes at $\Delta^0$, this time
with $n = 1$ and $p = 2$.
We will see this explicitly in $D = 3$ in Sec.~\ref{sec:results}.

The counting is then simple: one surviving logarithm in even $D$, two in $D=3$, both at
${\cal O}(\Delta^0)$.
For higher odd $D$, the same happens at each $s=2n \leq D-1$,
where a pole of $Z_D$ coincides with the zero-mode pole of
$F_{2n}^*$.
In $D=5$, for example, we get an additional logarithm from
$F_4^*$ at $s=4$.
Together with the $\nu_0$ term $\ln |R_{\nu_0}|$, which we add back by hand, these infrared
logarithms reproduce the exponent in~\eqref{eq:mpover2} that we obtained independently from
the low multipoles.

{\bf Residues.}
The residues of $F_{2n}^*$ follow directly from the expansions of $F_{2n}$.
A term $f \, y^{-p}$ in the small $y$ expansion gives a pole at $s = p$ with residue $f$,
while the same term in the large $y$ expansion gives a pole at $s = p$ with residue $-f$.
Writing $f_{-p}^{[2n]}$ for the coefficient of $y^{-p}$ in $F_{2n}$, we have
\begin{align} \label{eq:ResFstar}
  \text{Res}_{s=p} F_{2n}^* =
  \begin{cases}
    \phantom{-} f_{-p}^{[2n]} \, , & \text{IR poles, } y \sim 0 \, ,
    \\
    - f_{-p}^{[2n]} \, , & \text{UV poles, } y \sim \infty \, ,
  \end{cases}
\end{align}
and at the UV poles the coefficients match the asymptotic integrals [see~\eqref{eq:MTtranslate}],
\begin{align} \label{eq:fUVIp}
  f_{-p}^{[2n]} &= \left( \frac{\Delta}{r_0} \right)^p I_p^{[2n]} \, ,
  & p &= 1, 3, \ldots
\end{align}
The same symbol serves both cases without ambiguity, since the IR poles sit at $p \leq 0$ and
at the zero-mode pole $p = 2n$ for $n \geq 1$, while the UV poles sit at odd $p > 0$.
All of these poles of $F_{2n}^*$ are simple, the only exception being the double pole of
$F_0^*$ at $s = 0$.
In the following residue formulas we specialize to $D = 2, 3, 4$.
We now go down from the contour, starting with the pole that produces the leading term.

{\it The pole of $Z_D$ at $s = D-1$.}
Setting $u = s - D + 1$, the Hurwitz zeta function gives
$Z_D = \delta_D \left( 1/u - \psi(\nu_2) + {\cal O}(u) \right)$, while
$x^{-s} = x^{1-D} \left( 1 - u \ln x + \ldots \right)$.
If $F_{2n}^*$ is regular here, the pole of the product is simple, only the leading term of
each expansion contributes, and
\begin{align} \label{eq:ResDm1reg}
  {\cal R}^{[2n]}_{D-1,D} &= \Delta^{2n} \, \delta_D \, \left( \frac{\Delta}{r_0} \right)^{1-D} \, F_{2n}^*(D-1) \, .
\end{align}
This case is realized by $F_0^*$ in odd $D$, where it gives the leading term
with no logarithm attached.
If instead $F_{2n}^*$ has a simple pole here as well,
$F_{2n}^* = \text{Res}_{s=D-1} F_{2n}^* / u + \text{FP}^{[2n]}_{D-1,D} + {\cal O}(u)$ with
$\text{FP}$ the finite part, the product has a double pole, the subleading terms of the two
expansions above are picked up, and
\begin{align} \label{eq:ResDm1D}
  {\cal R}^{[2n]}_{D-1,D} &= \Delta^{2n} \, \delta_D \, \left( \frac{\Delta}{r_0} \right)^{1-D} \left[
  \text{FP}^{[2n]}_{D-1,D} - \left( \psi(\nu_2) + \ln (\Delta/r_0) \right) \,
  \text{Res}_{s=D-1} F_{2n}^* \right] \, .
\end{align}
This case is realized by both $F_0^*$ and $F_2^*$ in even $D$, and it is where the ultraviolet
logarithms discussed above are produced. 
It is realized as well by $F_2^*$ at $s = 2$ in $D = 3$, where the pole
of $F_2^*$ is the zero-mode one and the logarithm is infrared.

{\it Simple poles below.}
Everywhere else $Z_D$ is regular, and a simple pole of $F_{2n}^*$ gives
\begin{align} \label{eq:ResSimple}
  {\cal R}^{[2n]}_{p,D} &= \Delta^{2n} \, Z_D(p) \, \left( \frac{\Delta}{r_0} \right)^{-p} \, \text{Res}_{s=p} F_{2n}^* \, .
\end{align}
Going down in $s$ these are: the zero-mode pole of $F_2^*$ at $s = 2$, with $f_{-2}^{[2]}$
from~\eqref{eq:F2f-2}; the UV pole at $s = 1$, for both orders, with the coefficient
from~\eqref{eq:fUVIp}; the IR pole of $F_2^*$ at $s = 0$, with the constant term $f_0^{[2]}$
of~\eqref{eq:F2y0}; and the IR poles of $F_0^*$ at $s = -1$ and $s = -2$, with
\begin{align} \label{eq:f12IR}
  f_1^{[0]} &= -3 r_0 \, , & f_2^{[0]} &= \frac{1 + 9 r_0}{6} \, .
\end{align}
In each dimension one entry of this list is promoted to the treatment
of~\eqref{eq:ResDm1reg}--\eqref{eq:ResDm1D}, the one that the pole of $Z_D$ reaches: the UV
pole at $s = 1$ in $D = 2$, the zero-mode pole at $s = 2$ in $D = 3$, and the UV pole at
$s = 3$ in $D = 4$.
Note that in $D = 2$ the zero-mode pole lies above the pole of $Z_D$, the only case in which
the leading term does not come from the rightmost pole inside the contour.
Which poles lie inside the contour in each dimension can be read off
Fig.~\ref{fig:F0F2ZDevenodd}.

{\it The double pole of $F_0^*$ at $s = 0$.}
Here $Z_D$ is regular in every $D$, while $F_0^*$ has a double pole, by~\eqref{eq:F0toF0sIR},
\begin{align}
  Z_D &= \delta_D \left( \zeta(2-D,\nu_2) + s \, \zeta'(2-D,\nu_2) + {\cal O}(s^2) \right) , \\
  F_0^* &= - \frac{2}{s^2} + \frac{3 r_0 - \ln 12}{s} + \ldots \, .
\end{align}
Together with $x^{-s} = 1 - s \ln x + \ldots$ this gives
\begin{align} \label{eq:ResF0s0D}
  {\cal R}_{0,D}^{[0]} = \delta_D \left( -2 \zeta' \left(2 - D, \nu_2 \right) +
  2 \ln \frac{\Delta}{r_0} \, \zeta \left(2 - D, \nu_2 \right) + \left(3 r_0 - \ln 12 \right) \zeta(2 - D, \nu_2)\right) \, ,
\end{align}
where the first two terms come from the $1/s^2$ part and the last one from the $1/s$ part.
This is the infrared logarithm that survives in every dimension.

\subsubsection{Zero modes} \label{subsec:Sigzm}

The zero-mode terms of the higher orders, which we set aside above, all contribute at 
${\cal O}(\Delta^0)$, since the zero mode at $\nu_1$ has to appear at every order in 
$\Delta$, and we resum them
\begin{align}
  \Delta^{2n} F_{2n}(y) &\ni -\frac{\Delta^{2n}}{n} \left( \frac{\nu_1}{r_0 y} 
  \right)^{2n} \, , &
  &
  \sum_{n=1}^\infty -\frac{1}{n} \left( \frac{\nu_1}{\nu} \right)^{2n} = \ln \left( 1 - 
  \frac{\nu_1^2}{\nu^2} \right) \, .
\end{align}
This holds for any $D$ and $\nu > \nu_1$. In $D = 2, 3, 4$, the remaining constant term from the $n \geq 2$ zero-mode 
terms is
\begin{align} \label{eq:ZeroModeConstantRD}
  \Sigma^{\text{zm}}_D &= \sum_{\nu = \nu_2}^\infty d_\nu \left( \ln \left( 1 - \frac{\nu_1^2}{\nu^2} \right) +
  \frac{\nu_1^2}{\nu^2} \right) \, ,
\end{align}
where we subtracted the $n = 1$ term, which is part of $F_2$ and is already included 
in the residue at $s = 2$ above.
This subtraction also makes the sum converge in $D = 3, 4$, while higher $D$s require
additional subtractions.

\section{Summary of rates in \texorpdfstring{$\mathbf{D = 2, 3, 4}$}{D=2,3,4}} 
\label{sec:results}
We have discussed so far all the ingredients of the calculation in generic dimensions.
In this section we write explicitly our final results in $D=2,3,4$, which are the most relevant 
for phenomenology.
We start with the analytic thin wall rate $\Gamma/V$ in Sec.~\ref{subsec:AnalyticResults}
and then discuss the various parts that enter the renormalized sum $\Sigma_D$, pointing out 
their IR or UV origin.
This is followed by the numerical fitting of the rate, which we explain in Sec.~\ref{subsec:NumFits}.

%
\subsection{Analytic results} \label{subsec:AnalyticResults}

{\bf Decay rates.}
The physical object of interest is the decay rate per unit volume, given by
\begin{align} \label{eq:GammaD}
  \frac{\Gamma}{V} \simeq \left( \frac{m^2 S}{2 \pi} \right)^{D/2}
  \exp \left[ - S - \tilde S_D \left(\frac{1}{\epsilon} +  \ln \frac{\mu}{\mu_0} \right) - \frac12 \Sigma_D \right] \, ,
\end{align}
where $S$ is the action given in~\eqref{eq:SNLO}, with the coupling $\bar\lambda$ understood as renormalized at
the scale $\mu_0$.
The term $\tilde S_D$ is nonzero only in even $D$ and is given in~\eqref{eq:StildeD}.
The renormalized sum $\Sigma_D$ from the functional determinant is given explicitly in~\eqref{eq:SigmaDAssembly}.
The combination $\tilde S_D(1/\epsilon + \ln\mu)$
cancels against the corresponding one in $\Sigma_D/2$~\eqref{eq:regpresc}, coming from the
term $\tilde I_{D-1}$, defined in~\eqref{eq:Itildedef}.
As a result, the rate is finite and does not depend on $\mu$, as it must be for a physical observable.
We set $\mu_0 = m$, as in~\cite{thinwall}, and with this choice, the rates in $D = 2, 3, 4$ 
are 
\begin{align} \label{eq:GammaD234}
  \frac{\Gamma}{V} \bigg|_{D = 2} &= \frac{m^2 S}{2 \pi} \, \frac{9 \Delta^2}{\pi}
  \exp \bigg[ -S + \frac{18 - \pi \sqrt3}{18 \Delta} 
  \\ \nonumber
  & - \frac{\Delta}{2} \left( \frac{287}{4} - \frac{795 \pi}{16} + \frac{164 \sqrt3 \pi}{9}
  - \frac{\sqrt3 \pi^3}{3} + \frac23 F_{2\psi}^*(1) \right) + \left( 3 \pi^2 - 10 \right) \Delta^2 \bigg] \, ,
  \\ 
  \frac{\Gamma}{V} \bigg|_{D = 3} &= \left( \frac{m^2 S}{2 \pi} \right)^{3/2} \Delta^{2/3}
  \exp \bigg[ -S - \frac{20 + 9 \ln 3}{54 \Delta^2} - \frac{407}{54} - \frac{\pi^2}{6} - \frac{31}{3} \ln 2
  \\ \nonumber
  & + \left( \frac{38}{3} + \frac{5 \pi^2}{8} \right) \ln 3 + 2 \zeta'(-1) - \frac49 F_{2\psi}^*(2) \bigg] \, ,
  \\ 
  \frac{\Gamma}{V} \bigg|_{D = 4} &= \left( \frac{m^2 S}{2 \pi} \right)^2 \frac{4 \Delta^4}{\pi^2}
  \exp \bigg[ -S - \frac{27 - 2 \sqrt3 \pi}{96 \Delta^3} - \frac{\zeta(3)}{4 \pi^2}
  \\ \nonumber
  & + \frac{1}{2 \Delta} \left( \frac{129}{16} + \frac{9 \pi^2}{8} - \frac{135 \pi}{32} + \frac{23 \sqrt3 \pi}{12}
  - \frac{\sqrt3 \pi^3}{6} - F_{2\psi}^*(3) \right) \bigg] \, ,
\end{align}
where $F_{2 \psi}^*(1,2,3) \simeq (11, 0.7, 0.06)$ are numbers computed in~\eqref{eq:FP21D2},
\eqref{eq:FPF2D3s2}, and~\eqref{eq:FPF2D4s3}, and each $\Sigma_{D = 2,3,4}$ is given below 
in~\eqref{eq:Sigma2Final},~\eqref{eq:Sigma3Final}, and~\eqref{eq:Sigma4Final}.
These are the main results of our paper. 

Next, we discuss how the renormalized sum $\Sigma_D$ is obtained for each particular 
$D$, starting from the general definition
\begin{align} \label{eq:SigmaDAssembly}
  \Sigma_D = \ln |R_{\nu_0}| + D \ln \left( m^2 R'_{\nu_1} \right) + \Sigma^{\text{zm}}_D
  - \sum_{\substack{\nu=\nu_0,\nu_1\\ \nu>0}} d_\nu \sum_{j=1}^{\lfloor D/2 \rfloor} \frac{I_{2j-1}}{\nu^{2j-1}} + \hat \Sigma_D + \tilde I_{D-1} \, ,
\end{align}
where the individual terms are organized by their IR/UV origin.
The first two terms are pure IR: the absolute value of the negative $l=0$ mode~\eqref{eq:RlLow}
and the $D$-fold degenerate zero-mode removal from~\eqref{eq:R1pTW}.
The third term collects the zero-mode contributions with $n\geq2$, summed from
$\nu_2$ to infinity in~\eqref{eq:ZeroModeConstantRD}.
Since $\hat\Sigma_D$ starts at $\nu_2$, the fourth term includes the asymptotic
subtractions for $\nu_0$ and $\nu_1$, except in $D=2$, where only $\nu_1$ contributes.
The fifth term is the Mellin sum $\hat \Sigma_D$ from~\eqref{eq:SigmaHatD}. 
%
The last term $\tilde I_{D-1}$ is the renormalized add-back from the UV integrals~\eqref{eq:Itildedef}
that contains the $\mu$ scale dependence,
and is nonvanishing only in even $D$.

\begin{figure}[ht]
  \centering
  \resizebox{0.85\linewidth}{!}{%
  \includegraphics{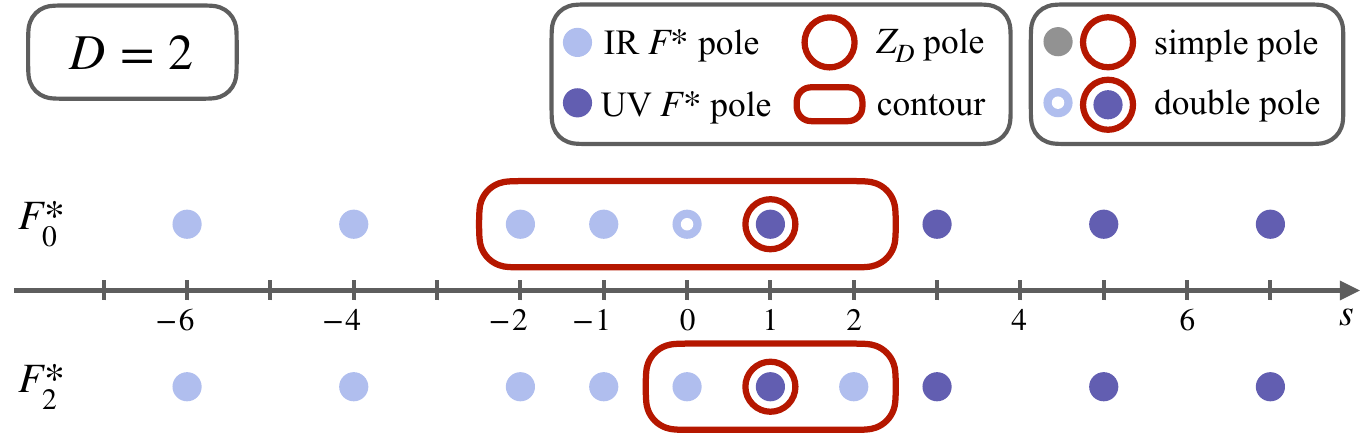}%
}
\caption{Poles of $F_0^*(s) Z_2(s)$ and $F_2^*(s) Z_2(s)$ in $D = 2$.
The contour at $c = 5/2$ encloses the poles that give $\hat\Sigma_2$ up to ${\cal O}(\Delta^2)$.}
\label{fig:F0F2ZDpolesD2}
\end{figure}

{\bf Two dimensions.}
The $D = 2$ case is slightly special in its counting of the modes.
Some general even $D$ results were already obtained in~\cite{thinwall}, but most of the $D=2$
results are new and derived self-consistently here.
The specialty is in the degeneracy factor, which is constant, $d_\nu = 2$, except for the
negative mode: $\nu_0 = 0$ is non-degenerate, 
$d_{\nu_0} = 1$, which the general
$d_\nu = 2 \nu^{D-2}/(D-2)!$ does not capture.
Since $\nu_0 = 0$, the asymptotic subtraction cannot start there and starts at $\nu_1 = 1$
instead~\cite{Dunne:2006ct},
so only its $\nu_1$ term is added back, such that
\begin{align} \label{eq:Sigma2Assembly}
  \Sigma_2 = \ln |R_{\nu_0}| + 2 \ln (m^2 R'_{\nu_1}) + \Sigma^{\text{zm}}_2 - 2 I_1 +
  \hat \Sigma_2 + \tilde I_1  \, .
\end{align}
The first four terms evaluate to
\begin{align}
  \ln |R_{\nu_0}| &= 2 \ln \Delta + 1 + \ln \frac34 + \left( \frac{13}{8}-\frac{3\pi^2}{2} \right) \Delta^2 \, ,
  \\
  2 \ln(m^2 R'_{\nu_1}) &= 2 - 2 \ln 12 - 6 \Delta + \left( \frac{141}{4} - 9 \pi^2 \right) \Delta^2 \, ,
  \\
  \Sigma^{\text{zm}}_2 &= -2 \ln 2 - 2 + \frac{\pi^2}{3} \, , 
  \quad
  I_1 = -\frac{5}{6 \Delta} + \Delta \left(\frac{19}{12} - \frac{\pi^2}{2} \right) \, .
\end{align}

The structure of the Mellin sum $\hat\Sigma_2$ is understood from Fig.~\ref{fig:F0F2ZDpolesD2}, where the convergence
strip is $\langle 2, 3 \rangle$ and we place the contour at $c = 5/2$.
It encloses the poles of $F_0^*$ at $s = 1, 0, -1, -2$ and those of $F_2^*$ at $s = 2, 1, 0$, 
so we need the following ${\cal R}_{s, D}$ residues
\begin{align} \label{eq:SigmaHat2}
  \hat \Sigma_2 = {\cal R}^{[0]}_{1,2} + {\cal R}^{[0]}_{0,2} + {\cal R}^{[0]}_{-1,2} + {\cal R}^{[0]}_{-2,2}
  + {\cal R}^{[2]}_{2,2} + {\cal R}^{[2]}_{1,2} + {\cal R}^{[2]}_{0,2} \, ,
\end{align}
which we give explicitly in Appendix~\ref{app:SummaryD234}.
The final term in~\eqref{eq:Sigma2Assembly} is the UV add-back in $D=2$, which is given by
\begin{align}
  \tilde I_1 &= -\frac{5}{3\Delta} \left(\gamma_E + \ln\frac{\mu}{6m\Delta}\right) - \frac{1}{6\Delta}
  \\
  & + \Delta \left[ \left(\frac{19}{6} - \pi^2\right) \left(\gamma_E + \ln\frac{\mu}{6m\Delta}\right)
  + \frac{91}{12} - 2\pi^2 \right] \, .
\end{align}
%
%
where we dropped the pole that comes with $\ln \mu$.
Assembling all of the pieces into~\eqref{eq:Sigma2Assembly}, the final $D = 2$ determinant, organized
by the powers of $\Delta$, is given by
%
%
\begin{align} \label{eq:Sigma2Final}
\begin{split}
  \Sigma_2 &= \underbrace{-\frac{18 - \pi \sqrt{3}}{9\Delta}
     - \frac{5}{3\Delta}\ln\frac{\mu}{m}}_{\mathrm{UV}}
   + \underbrace{-4\ln\Delta + \ln\frac{\pi^2}{81}}_{\mathrm{IR}}
  \\
  &+ \underbrace{\Delta \left[
  \frac{285}{4} - \frac{795\pi}{16} + \frac{164\sqrt{3}\pi}{9} - \frac{\sqrt{3}\pi^3}{3} 
  + \frac{2}{3} F_{2\psi}^*(1) + \left(\frac{19}{6} - \pi^2\right)\ln\frac{\mu}{m}
  \right]}_{\mathrm{UV}}
  \\
  &+ \underbrace{\frac{\Delta}{2} + \left(20 - 6\pi^2\right)\Delta^2}_{\mathrm{IR}} \, ,
\end{split}
\end{align}
where $F_{2 \psi}^*(1) \simeq 11$ is calculated in~\eqref{eq:FP21D2}.
The leading contribution is from the UV, with the same $1/\Delta$ scaling as the Euclidean 
action $S$.
The UV $\ln \Delta$'s that appear from the double poles at $s = 1$ (dark blue dots with the red circle 
for $F_{0,2}^*$ in Fig.~\ref{fig:F0F2ZDpolesD2}) cancel against those from $\tilde I_1$.
The only remaining log term is $-4 \ln \Delta$, in agreement with~\eqref{eq:mpover2}.
It comes from the IR contributions $\mathcal R^{[0]}_{0,2}$ (with $-6\ln\Delta$)
and $\ln |R_{\nu_0}|$ (with $2\ln\Delta$).
In $D=2$ this log still plays a somewhat important role since it is the first subdominant term
after the leading $1/\Delta^{D-1}$.
The same happens in $D=3$ because the $1/\Delta$ term cancels.
In $D=4$ the $1/\Delta$ correction precedes the logarithm.
Note that the two IR/UV series are mostly mismatched in the powers of $\Delta$ and
only overlap at the linear $\Delta$ order.
Finally, our $D=2$ calculation is valid from $1/\Delta$ up to $\Delta^2$, so we get four orders 
of a reliable analytic expansion in the determinant.

\begin{figure}[ht]
  \centering
  \resizebox{0.85\linewidth}{!}{%
  \includegraphics{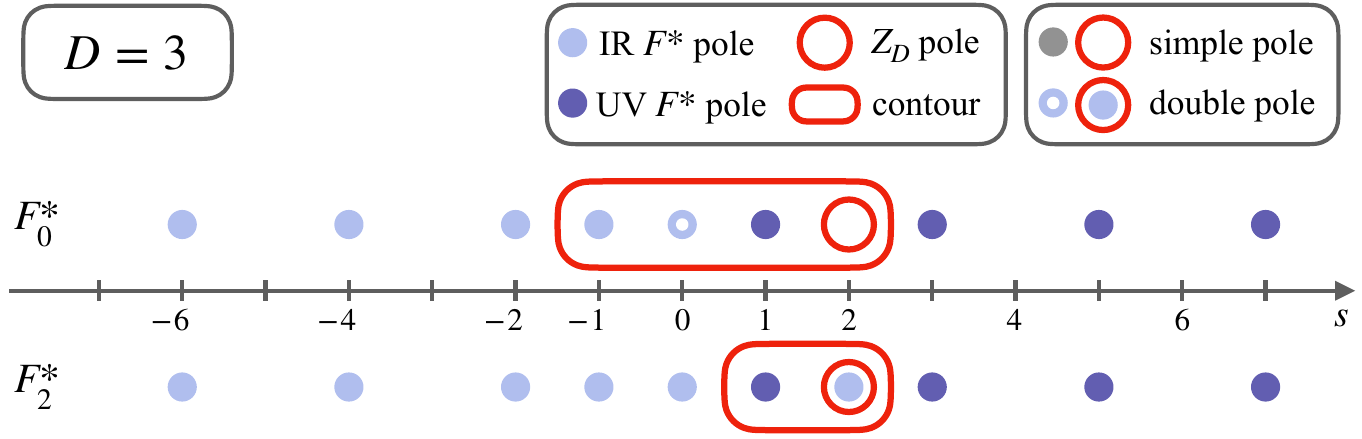}%
  }
  \caption{Poles of $F_0^*(s) Z_3(s)$ and $F_2^*(s) Z_3(s)$ in $D = 3$.
  The contour at $c = 5/2$ encloses the poles that give $\hat\Sigma_3$ up to ${\cal O}(\Delta)$.}
  \label{fig:F0F2ZDpolesD3}
\end{figure}

{\bf Three dimensions.}
Here no renormalized parts appear, and~\eqref{eq:SigmaDAssembly} is
\begin{align} \label{eq:Sigma3Assembly}
  \Sigma_3 = \ln |R_{\nu_0}| + 3 \ln (m^2 R'_{\nu_1}) + \Sigma^{\text{zm}}_3 - 4 I_1 + \hat \Sigma_3 \, ,
\end{align}
where $-4 I_1 = -I_1 (1/\nu_0 + 3/\nu_1)$ are the $\nu_0$ and $\nu_1$ terms of the subtraction.
The first four terms of~\eqref{eq:Sigma3Assembly} are given by
\begin{align}
  \ln|R_{\nu_0}| &= 2 \ln \Delta + 2 + \ln \frac38 - \frac32 \Delta \, ,
  \\
  3 \ln (m^2 R'_{\nu_1}) &= 6 - 3 \ln 12 - \frac{27}{2} \Delta \, ,
  \\
  \Sigma^{\text{zm}}_3 &= -\frac{15}{2} + \frac{9}{2} \gamma_E - \frac{\ln 2}{6} 
  + 3 \ln 3 - 6 \zeta'(-1) \, , 
  & - 4 I_1 &= \frac{16}{3 \Delta} - \frac{16}{3} \Delta \, .
\end{align}
The Mellin sum contour in Fig.~\ref{fig:F0F2ZDpolesD3} can still be kept at $c = 5/2$ and 
now encloses the poles of $F_0^*$ at $s = 2, 1, 0, -1$ and those of $F_2^*$ at $s = 2, 1$, 
such that we need to sum the following residuals from $F_{0,2}^*$
\begin{align} \label{eq:SigmaHat3}
  \hat \Sigma_3 = {\cal R}^{[0]}_{2,3} + {\cal R}^{[0]}_{1,3} + {\cal R}^{[0]}_{0,3} + {\cal R}^{[0]}_{-1,3}
  + {\cal R}^{[2]}_{2,3} + {\cal R}^{[2]}_{1,3} \, .
\end{align}
The final result in $D = 3$, separated by its UV/IR origin, is then
\begin{align} \label{eq:Sigma3Final}
\begin{split}
  \Sigma_3 &= \underbrace{\frac{20 + 9 \ln 3}{27 \Delta^2}}_{\text{UV}}
  + \underbrace{-\frac{4}{3}\ln\Delta + \frac{14}{3}
  + \frac{7}{6}\ln 2 - \frac{53}{12}\ln 3 - 4\zeta'(-1)}_{\text{IR}}
  \\
  &+ \underbrace{\frac{281}{27} + \frac{\pi^2}{3} + \frac{39}{2}\ln 2 - \left(\frac{251}{12} 
  + \frac{5\pi^2}{4}\right)\ln 3 + \frac{8}{9}F_{2\psi}^*(2)}_{\text{UV}} \, .
\end{split}
\end{align}

The $D=3$ determinant series in $\Delta$ behaves a bit differently from the $D=2$ case.
The UV still has the same $1/\Delta^{D-1}$ leading term~\cite{thinwall}, now corrected
by $\Delta^2$ from $F_2$, which gives the second line of ${\cal O}(\Delta^0)$.
There are no UV logarithms since there are no double poles in the UV, as is clear from Fig.~\ref{fig:F0F2ZDpolesD3}.
%
%
Both odd powers of $\Delta$ cancel.
The $1/\Delta$ term cancels against the $\nu_0$ and $\nu_1$ subtraction terms
(see~\eqref{eq:Sigma3Orderm21}).
At linear order, the $s=1$ residue of $F_2^* Z_3$ cancels against the corresponding
subtraction, while the $s=-1$ residue of $F_0^* Z_3$ cancels against the sum of
the negative and reduced zero-mode contributions (see~\eqref{eq:Sigma3Order1}).
We still get IR $\ln \Delta$ terms from the $F_0^*$'s double pole at $s=0$, 
from $\ln |R_{\nu_0}|$, and from the double pole of $F_2^*$ at $s=2$ (see 
Fig.~\ref{fig:F0F2ZDpolesD3}).
Together, they give $(-47/6+2+9/2)\ln\Delta = -4/3 \ln\Delta$ and hence
the determinant factor $\Delta^{2/3}$ in~\eqref{eq:mpover2}.
Including the $S^{3/2} \propto \Delta^{-3}$ factor from the translational 
zero modes, we recover the $\Delta^{-7/3}$ power multiplying the exponential 
in the decay rate~\cite{Gunther_1980, Garriga:1993fh, Voloshin:2004pb}.
Finally, the IR and UV contributions overlap at the constant $\Delta^0$ order.

\begin{figure}[ht]
  \centering
  \resizebox{0.85\linewidth}{!}{%
  \includegraphics{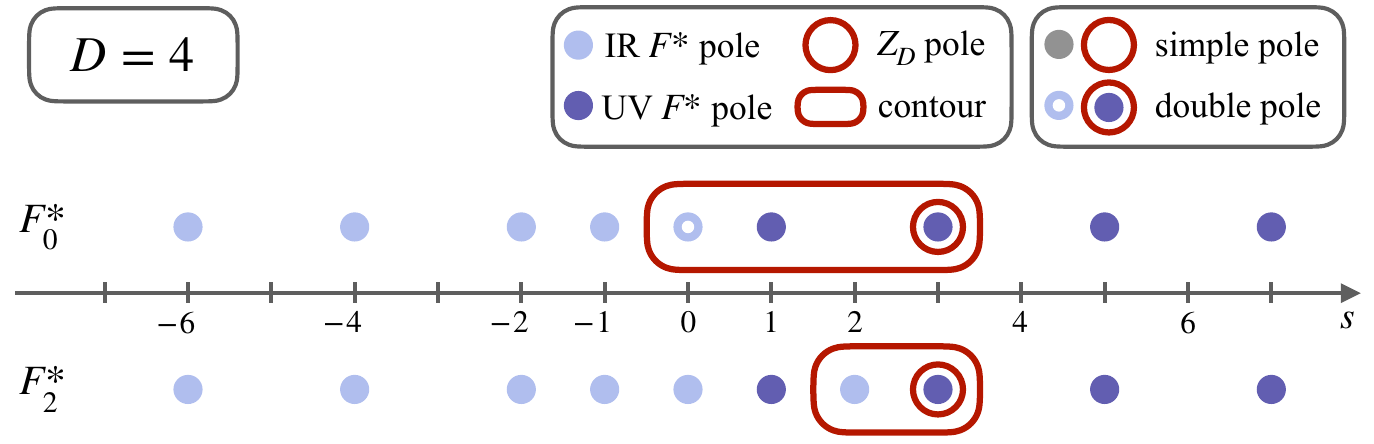}%
  }
  \caption{Poles of $F_0^*(s) Z_4(s)$ and $F_2^*(s) Z_4(s)$ in $D = 4$.
  The contour at $c = 7/2$ encloses the poles that give $\hat\Sigma_4$ up to ${\cal O}(\Delta^0)$.}
  \label{fig:F0F2ZDpolesD4}
\end{figure}

{\bf Four dimensions.}
Here~\eqref{eq:SigmaDAssembly} reads as
\begin{align} \label{eq:Sigma4Assembly}
  \Sigma_4 = \ln |R_{\nu_0}| + 4 \ln (m^2 R'_{\nu_1})  + \Sigma^{\text{zm}}_4
  - 3 I_1 - \frac32 I_3 + \hat \Sigma_4 + \tilde I_3 \, ,
\end{align}
where $-3 I_1 - 3/2\, I_3 = -(I_1 + I_3) - 4 (I_1/2 + I_3/8)$ are the $\nu_0$ and $\nu_1$ terms 
of the subtraction and $\tilde I_3$ the renormalized add-back.
The IR part of~\eqref{eq:Sigma4Assembly} consists of
\begin{align}
  \ln|R_{\nu_0}| &= 2 \ln \Delta + 3 - \ln 4
    - 3\Delta + \left(\frac{185}{8} - \frac{13\pi^2}{6}\right)\Delta^2 \, ,
  \\
  4 \ln(m^2 R_{\nu_1}') &= 12 - 4 \ln 12
    - 24\Delta + \left(\frac{177}{2} - 10\pi^2\right)\Delta^2 \, ,
  \\
  \Sigma^{\text{zm}}_4 &= \ln\frac{16\pi^4}{3} - 10 \, .
\end{align}
On the UV side, we have the two asymptotic subtractions
\begin{align}
  I_1 &= -\frac{3}{2\Delta} \, , 
  &
  I_3 &= \frac{3}{8\Delta^3} - \frac{3(9 + 4\pi^2)}{16\Delta} \, .
\end{align}
as well as the renormalized add-back, where we again omit the $1/\epsilon$ pole,
\begin{align} \nonumber
  \tilde I_3 &= \frac{3}{8\Delta^3} \left(\gamma_E+\frac54 +\ln\frac{\mu}{2 m \Delta}\right)
  \\
  & \quad + \frac{1}{\Delta}\left[ -\frac{3(9+4\pi^2)}{16} \left(\gamma_E+1+\ln\frac{\mu}{2 m \Delta}\right)
    -\frac{51}{64}-\frac{\pi^2}{8} \right] \, .
\end{align}
Moving on to the final Mellin sum, the contour is now shifted to $c = 7/2$ and encloses 
the poles of $F_0^*$ at $s = 3, 1, 0$ and those of $F_2^*$ at $s = 3, 2$, as shown in 
Fig.~\ref{fig:F0F2ZDpolesD4},
\begin{align} \label{eq:SigmaHat4}
  \hat \Sigma_4 = {\cal R}^{[0]}_{3,4} + {\cal R}^{[0]}_{1,4} + {\cal R}^{[0]}_{0,4} + {\cal R}^{[2]}_{3,4} 
  + {\cal R}^{[2]}_{2,4} \, .
\end{align}
All of these are evaluated in Appendix~\ref{app:SummaryD234}'s Eq.~\eqref{eq:ResD4} and
the final result in $D = 4$ is given by
\begin{align} \label{eq:Sigma4Final}
\begin{split}
  \Sigma_4 &= \underbrace{\frac{1}{\Delta^3}\left(\frac{27 - 2\sqrt{3}\pi}{48}
  + \frac{3}{8}\ln\frac{\mu}{m}\right)}_{\text{UV}}
  \\
  &\underbrace{+\frac{1}{\Delta}\left[-\frac{129}{16} - \frac{9\pi^2}{8} + \frac{135\pi}{32} 
  - \frac{23\sqrt{3}\pi}{12} + \frac{\sqrt{3}\pi^3}{6} + F_{2\psi}^*(3) - 
  \frac{3(9+4\pi^2)}{16}\ln\frac{\mu}{m} \right]}_{\text{UV}}
  \\
  &\underbrace{-8\ln\Delta + 4\ln\frac{\pi}{2} + \frac{\zeta(3)}{2\pi^2}}_{\text{IR}} \, .
\end{split}
\end{align}
It shares some similarities with $D=2$, in that the UV leads with $1/\Delta^{D-1}$ and then
corrects with a $\Delta^2$ suppression in the second line.
Again, the UV comes with $\ln\Delta$'s from the double poles in Fig.~\ref{fig:F0F2ZDpolesD4} 
which cancel against $\tilde I_3$.
In the IR we get $-8 \ln \Delta$ which matches~\eqref{eq:mpover2}.
As in lower dimensions, the IR logarithm is of order $\Delta^0\ln\Delta$,
which is further suppressed compared to the leading order.

%
\subsection{Numerical fits} \label{subsec:NumFits}

Armed with the analytic solutions of $\Sigma_D$ from the previous section, we want to 
understand how far from the thin wall limit they continue to provide a good approximation 
of the functional determinant. 
In order to check it, we compute $\Sigma_D$ numerically in a range of $\Delta$ covering 
both thin and thick wall configurations. 
We then combine analytic and numeric results to produce a fitting function that is accurate 
in the whole range of $\Delta$ in which tunneling takes place.

The numerics cannot reach very small $\Delta$.
The bounce starts exponentially close to the true vacuum, with $\varphi(0) - \varphi_{\rm TV}$ 
of order $e^{-r_0/\Delta}$, and once this difference approaches numerical precision, the 
starting point can no longer be tuned finely enough and the shooting method~\cite{Coleman:1977py} 
no longer gives an accurate bounce.
Our grids therefore start at $\Delta_{\rm min} \approx 0.02$, $0.03$, and $0.04$ in 
$D = 2, 3, 4$, and end about $3 \times 10^{-5}$ below $\Delta_{\rm max}$, denser close to $\Delta_{\rm max}$.
At each $\Delta$ we find the bounce first, and then solve the fluctuation equation for 
$R_\nu$ multipole by multipole, up to $\nu_{\max} = \max(100, \lfloor 40 \, r_0/\Delta \rfloor) + D/2 - 1$.
We then evaluate the sum~\eqref{eq:regpresc} with $I_{2j-1}$ and $\tilde I_{D-1}$, 
computed on the numerical bounce, at $\mu = m$, and add the tail beyond the last multipole 
from the large $\nu$ fall-off of the summand.
Below $\Delta_{\rm min}$ the analytic results take over, and their agreement with the 
numerics, where both are available, makes us confident that they describe $\Sigma_D$ 
also where the numerics cannot reach.

\begin{figure}[ht]
  \centering
  \includegraphics[width=\textwidth]{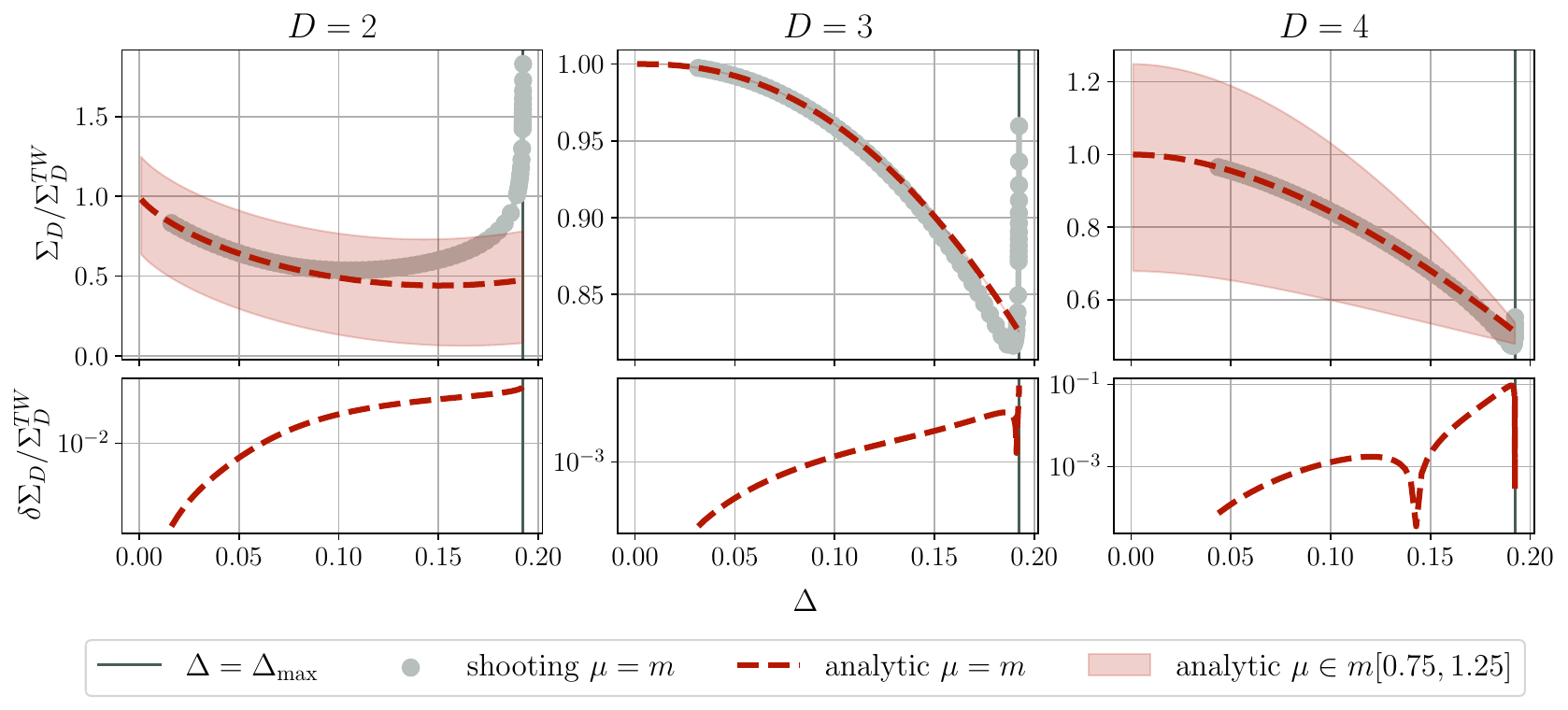}
  \caption{The numerical sums $\Sigma_D$ (points) and the analytic results~\eqref{eq:Sigma2Final},
  \eqref{eq:Sigma3Final} and~\eqref{eq:Sigma4Final} at $\mu = m$ (dashed), normalized to the 
  leading thin wall term $\Sigma_D^{\rm TW}$, which is the first term of each.
  The band shows the analytic results for $0.75 \, m < \mu < 1.25 \, m$.
  This $\mu$ dependence cancels in the rate~\eqref{eq:GammaD}, and in $D = 3$ there is none.
  The lower panels show the relative deviation of the analytic results from the points.}
  \label{fig:SumNum}
\end{figure}

Fig.~\ref{fig:SumNum} compares the numerical points with the analytic results~\eqref{eq:Sigma2Final},
\eqref{eq:Sigma3Final}, and~\eqref{eq:Sigma4Final}.
The two agree to better than $1\%$ up to $\Delta \simeq 0.06$ in $D = 2$ and 
$\Delta \simeq 0.16$ in $D = 3, 4$.
At small $\Delta$, the deviation in the lower panels grows as $\Delta^4$, of order 
$10^2 \, \Delta^4$ in $D = 2$ and $10 \, \Delta^4$ in $D = 3, 4$, as expected from the first 
correction that is not included in the analytic results, and its size gives an estimate 
of that correction.
The band shows the analytic results for $\mu$ between $0.75 \, m$ and $1.25 \, m$.
It is not an uncertainty: the rate~\eqref{eq:GammaD} is fully calculated at one loop and 
is $\mu$ independent, and we have $\Sigma_D$ analytically at this one-loop order.
What the band measures is the scale dependence that $\Sigma_D$ cancels.
Since $S_R + \Sigma_D/2$ is $\mu$ independent, the width of the band is the $\mu$ dependence of
the renormalized one-loop action alone, and therefore the error one would make by stopping
there and not computing the determinant.
That error does not go away in the thin wall limit: it stays at about a third of the leading
term of $\Sigma_D$ over the whole range shown, because the scale dependence sits in the
ultraviolet contribution, which grows as $\Delta^{1-D}$, while the infrared one, $p \ln \Delta$,
is relatively suppressed.
In $D = 3$ there is no band, since $\tilde S_3 = 0$: in odd dimensions there is nothing to
renormalize and no scale to vary.

Close to $\Delta_{\rm max}$ the sums grow, and $\Sigma_D$ diverges at $\Delta_{\rm max}$.
This divergence comes from the way we parametrize the potential.
We parametrize the asymmetry between the two vacua of our potential~\eqref{eq:barV} with 
the linear term $\Delta \varphi$.
Measuring the field from the false vacuum instead removes the linear term and gives the 
cubic parametrization of~\cite{thintothick}, where the asymmetry is set by the cubic term 
relative to the mass and quartic terms.
There, the sums are measured in units of the false vacuum mass $m_{\text{FV}}$ and do not 
diverge in $D = 3, 4$~\cite{thintothick}.
The divergence of $\Sigma_D$ therefore comes from the map between the two
parametrizations~\cite[App.~A and~G]{thintothick}, since $m_{\text{FV}}$ vanishes at $\Delta_{\rm max}$.
Since the sums of~\cite{thintothick} are well described by polynomials in the cubic parameter up to this point, the
map gives a divergence that is logarithmic in $1 - \Delta/\Delta_{\rm max}$, and turns the rest into a series in powers
of $(1 - \Delta/\Delta_{\rm max})^{1/2}$.
With this, we build an analytic-informed form of the fit function,
\begin{align} \label{eq:SigmaFit}
  \Delta^{D-1} \Sigma_D = p \, \Delta^{D-1} \ln \Delta
  + b \ln \left( 1 - \frac{\Delta}{\Delta_{\rm max}} \right)
  + \sum_{i = 0}^N c_i \left( 1 - \frac{\Delta}{\Delta_{\rm max}} \right)^{i/2} \, .
\end{align}
The last two terms are inspired by the map, and the logarithm with $b$ is the divergence at $\Delta_{\rm max}$.
The factor $\Delta^{D-1}$ removes the leading divergence at $\Delta \to 0$.
In this limit, the last two terms give only powers of $\Delta$, so we add the first term for the logarithm of our
analytic results, with $p$ from~\eqref{eq:mpover2}.
We then constrain $b$ and $c_i$ such that the fit also reproduces the powers of $\Delta$ in these results.
At small $\Delta$ the analytic results of Sec.~\ref{subsec:AnalyticResults} with $\mu = m$ have the form
\begin{align} \label{eq:SigmaTk}
  \Delta^{D-1} \Sigma_D = t_0 + t_1 \Delta + t_2 \Delta^2 + t_3 \Delta^3 + p \, \Delta^{D-1} \ln \Delta
  + {\cal O}(\Delta^4) \, ,
\end{align}
where $t_k$ is the coefficient of $\Delta^{k+1-D}$ in~\eqref{eq:Sigma2Final}, \eqref{eq:Sigma3Final}
and~\eqref{eq:Sigma4Final}.
Expanding~\eqref{eq:SigmaFit} around $\Delta = 0$ gives
\begin{align} \label{eq:SigmaFitSeries}
  \Delta^{D-1} \Sigma_D = \sum_{i=0}^N c_i + p \, \Delta^{D-1} \ln \Delta
  + \sum_{k=1}^\infty \left( \frac{\Delta}{\Delta_{\rm max}} \right)^k
  \left( - \frac{b}{k} + (-1)^k \sum_{i=1}^N \binom{i/2}{k} c_i \right) \, ,
\end{align}
and we require that it reproduces~\eqref{eq:SigmaTk},
\begin{align} \label{eq:FitConstraints}
  \sum_{i=0}^N c_i = t_0 \, , \qquad
  - \frac{b}{k} + (-1)^k \sum_{i=1}^N \binom{i/2}{k} c_i = t_k \, \Delta_{\rm max}^k \, , \quad k = 1, 2, 3 \, .
\end{align}
These four conditions leave $N - 2$ free parameters, which we fit to the numerical points.

\begin{figure}[t]
  \centering
  \includegraphics[width=\textwidth]{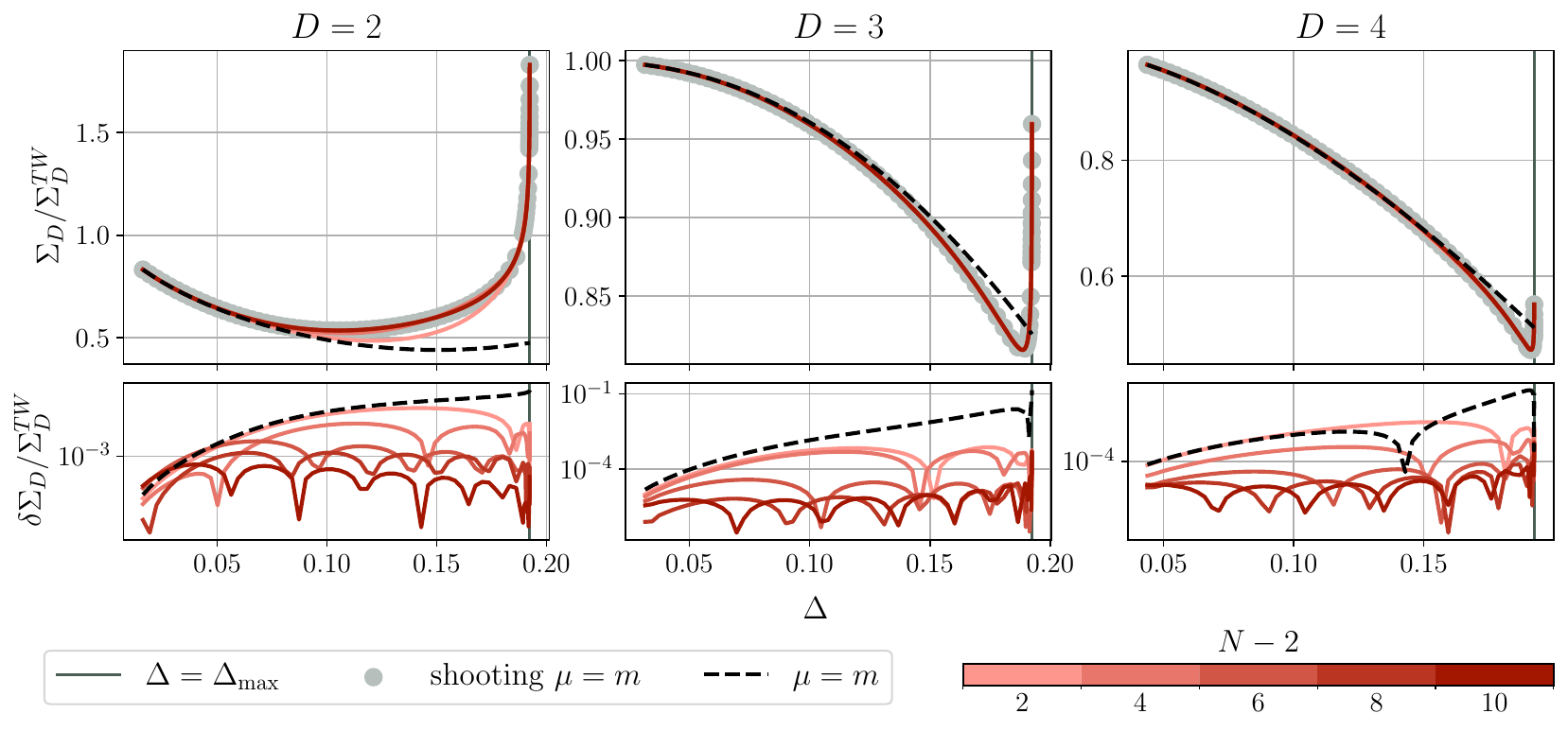}
  \caption{Fits~\eqref{eq:SigmaFit} of the numerical $\Sigma_D$ with the constraints~\eqref{eq:FitConstraints}, for
  2 to 10 free parameters (light to dark), together with the points and the analytic results at $\mu = m$ (dashed),
  normalized to $\Sigma_D^{\rm TW}$.
  The lower panels show the relative deviation of the fits and of the analytic results from the points.}
  \label{fig:SumFit}
\end{figure}

Fig.~\ref{fig:SumFit} shows the fits with 2 to 10 free parameters.
With six of them, given in Table~\ref{tab:FitParams}, the fit agrees with the points to better than $0.5\%$ in $D = 2$
and $0.1\%$ in $D = 3, 4$.
Together with~\eqref{eq:GammaD}, this gives the one-loop rate in $D = 2, 3, 4$ over the whole range
$0 < \Delta < \Delta_{\rm max}$.
\begin{table}[!htb]
  \centering
  \small
  \setlength{\tabcolsep}{4pt}
  \renewcommand{\arraystretch}{1.15}
  \caption{Coefficients $t_k$ and $p$ of the analytic results~\eqref{eq:SigmaTk} at $\mu = m$ (left), and the parameters
  of the fit~\eqref{eq:SigmaFit} with $N = 8$, which satisfy~\eqref{eq:FitConstraints} and have six free parameters
  (right).}
  \begin{tabular}[t]{l|r|r|r}
    & $D = 2$ & $D = 3$ & $D = 4$
    \\ \hline
    $t_0$ & $-1.395400$ & $1.106945$ & $0.3357751$ \\
    $t_1$ & $-2.104989$ & $0$ & $0$ \\
    $t_2$ & $3.988045$ & $-7.405802$ & $-7.327995$ \\
    $t_3$ & $-39.21763$ & $0$ & $1.867228$ \\
    $p$ & $-4$ & $-4/3$ & $-8$
  \end{tabular}
  \hspace{0.02\textwidth}
  \begin{tabular}[t]{l|r|r|r}
    & $D = 2$ & $D = 3$ & $D = 4$
    \\ \hline
    $b$ & $0.2782137$ & $-0.05529789$ & $-0.01344210$ \\
    $c_0$ & $-1.395868$ & $0.4885938$ & $-0.03102334$ \\
    $c_1$ & $-1.417587$ & $0.8857475$ & $0.3774223$ \\
    $c_2$ & $3.746175$ & $-0.3979612$ & $-0.2053586$ \\
    $c_3$ & $0.9712787$ & $0.8806611$ & $1.269452$ \\
    $c_4$ & $-35.32820$ & $-2.914217$ & $-2.610717$ \\
    $c_5$ & $105.9921$ & $6.259033$ & $3.210598$ \\
    $c_6$ & $-142.6323$ & $-7.342482$ & $-2.524405$ \\
    $c_7$ & $90.94082$ & $4.185175$ & $1.010324$ \\
    $c_8$ & $-22.27180$ & $-0.9376055$ & $-0.1605165$
  \end{tabular}
  \label{tab:FitParams}
\end{table}

%
\section{Conclusions and outlook}\label{sec:conclusions}
The main result of this work is the thin wall expansion of $\Sigma_D$, the logarithm of 
the functional determinant, relevant for vacuum decay calculations.
The expansion obtained spans four orders, from the leading
$\Delta^{1-D}$ up to $\Delta^{4-D}$, and is a substantial improvement on the result
of~\cite{thinwall}, which only had the leading term.
What organizes these orders is the separation between the low multipoles, 
$\nu \ll 1/\Delta$, and the generic ones, $\nu \sim 1/\Delta$, which resolve the thickness 
of the bubble wall.
The Mellin transform allows us to identify the contributions from the IR and UV behavior 
of the fluctuations and, in particular, to understand where the logarithms come from.
There are three sources of logarithms: the double pole of $F_0^*$ at $s = 0$, 
infrared and present in every dimension; the coincidence of a pole of $Z_D$ with 
an ultraviolet pole of $F^*$, which happens in even $D$ only and cancels
against the corresponding renormalization terms; and, in odd $D$, the 
coincidence of a pole of $Z_D$ with an infrared zero-mode pole of $F_{2n}^*$ 
at $s = 2n$, with $1 \leq n \leq (D-1)/2$.
Only the infrared ones survive in the rate, where they fix the power of $\Delta$ multiplying
the exponential.
The same bookkeeping accounts for the fact that the expansion is not uniform in $D$.
In $D = 3$, both odd powers of $\Delta$ are absent: the $1/\Delta$ term, which can only be
ultraviolet, cancels against the $\nu_0$ and $\nu_1$ subtractions, while the linear term
cancels twice over, once in the ultraviolet and once in the infrared.
The surviving logarithm is infrared and always sits at ${\cal O}(\Delta^0) \ln\Delta$. 
Thus, it is subleading compared to $\Delta^{1-D}$,
and the gap to the leading term widens with $D$.
Knowing which orders are empty is what fixes the powers to include in the numerical
fits.

The results we expect to be of most immediate use are the closed form rates
in~\eqref{eq:GammaD234}, which can serve as thin wall benchmarks in $D = 2, 3, 4$.
Alongside them, the complete numerics show how far outside the thin wall limit the closed
form still works reasonably well, and we provide fits covering the entire region.
While the final expressions are quoted for $D = 2, 3, 4$, much of the calculation is kept at
generic $D$: the bounce properties, the use of parity, and the shape of the $F_{2n}$.
Extending it to higher dimensions requires no new ingredients, but three things change.
From $D = 5$ on, the subtraction in~\eqref{eq:regpresc} reaches further, which raises the lower
edge of the convergence strip and brings additional ultraviolet poles of $F^*$ inside the
contour; the parity rule~\eqref{eq:MTparity} then no longer holds, and $\Sigma_5$ acquires a
$\Delta^{-3}$ term of the opposite parity, absent in $D = 2, 3, 4$.
In even $D \geq 6$, the single renormalization term is replaced by a sum over the
logarithmically divergent subtractions, one for each monomial of the degeneracy.
And from $D = 6$, the asymptotic coefficients are no longer given by the UV
integrals~\eqref{eq:Iasdef} alone: the derivative terms of the heat kernel coefficients
contribute as well, as in~\eqref{eq:b3}, and are canceled by a field dependent
counterterm~\eqref{eq:Lctder} with derivatives.

A by-product that is not tied to the thin wall limit is the orbital deformation of
Sec.~\ref{sec:ZeroRem}.
For a non-degenerate, normalizable radial zero mode, once the dependence of the determinant
on angular momentum is known near $\nu_1$, its slope and two moments of the bounce suffice to
remove the zero 
without solving another fluctuation equation.

Several extensions follow naturally from the methods used here, in particular from the use of
parity and the Mellin sum machinery.
The closest is the effect of additional scalars fluctuating around the bounce, which we take
up in a forthcoming paper~\cite{wip:TWExtendScalars}.
Fermions and gauge fields could be treated with the multipole counting and renormalization
of~\cite{Baratella:2025dum}, the gauge sector requiring a consistent treatment of the coupled
fluctuations and of the ghost contribution.
The $D = 3$ calculation applies to the statistical part of thermal nucleation in
dimensionally reduced scalar theories~\cite{GouldHirvonenThermal}, with the dynamical
prefactor to be computed separately; in cosmological applications one would then want to know
how the temperature dependence of the determinant affects both the nucleation temperature and
the duration of the transition.

Further afield, related problems arise in the decay of metastable strings by the nucleation
of segments of lower tension, and of domain walls by the nucleation of
holes~\cite{MoninVoloshinDefects}.
When the nucleated configuration is much larger than the thickness of the defect, one may ask
how the finite thickness modifies the decay rate obtained in the effective theory.
One could also place the bubble on a fixed, weakly curved background, with the bubble radius
much smaller than the curvature radius, and ask how the curvature modifies the spectrum of
the low multipoles, or include higher dimensional operators in the scalar theory.

Finally, one may wish to revisit the question of universality of the FV decay rate
raised by Voloshin~\cite{Voloshin:1985id, Voloshin:2004pb} and ask which properties
of the bounce action and the fluctuations are shared by a broad class of microscopic models.
For example, it would be interesting to match our microscopic calculation 
to an effective theory of the bubble wall~\cite{Garriga:1993fh, 
GouldHirvonenThermal}.

\acknowledgments

We would like to acknowledge discussions with Gianluca Lagnese, Sergei Rutkevich, 
Jose Ramon Espinosa, Gábor Takács, David Szász-Schagrin, and Pedro Schwaller.
MN, LU, and NP are supported by the Slovenian Research Agency under the research core 
funding No. P1-0035.
LU and MN are supported in part by the J1-60026 grant.
MN's work on this paper was supported in part by the research grants N1-0253 and 
the ARIS Fokus grant GV-2602.
MN would also like to thank the CERN theory department for their hospitality.

The authors used generative AI by OpenAI (ChatGPT) and Anthropic (Claude) for
assistance with calculations, literature search, and manuscript preparation.
All the results were reviewed by the authors, who take full responsibility
for the scientific content of this work.

\appendix

\section{The bounce solution} \label{app:bounce}

In this appendix, we construct the thin wall bounce order by order in $\Delta$, 
following~\cite{thinwall}.
We show that it goes from the true to the false vacuum at every order, and that 
the functions $\varphi_n$ of the field expansion can be chosen to have a definite
parity in $z$.

{\bf The bounce equation at order $n$.}
With the dimensionless potential~\eqref{eq:barV}, the bounce obeys
\begin{align} \label{eq:bounceEq}
  \varphi'' &= \bar V'(\varphi) - \frac{D-1}{z + r} \, \varphi' \, , 
  &
  \bar V'(\varphi) &= \frac12 \varphi \left( \varphi^2 - 1 \right) + \Delta \, ,
\end{align}
where the prime denotes a derivative with respect to $z = \rhot - r$, and we expand
\begin{align} \label{eq:bounceExp}
  \varphi(z) &= \sum_{n=0} \Delta^n \varphi_n(z) \, , &
  r &= \sum_{n=0} r_n \Delta^{n-1} \, .
\end{align}
The friction term starts at order $\Delta$, so at order zero, the bounce is 
solved by
\begin{equation} \label{eq:phi0}
  \varphi_0 = \tanh \frac{z - z_0}{2} \, .
\end{equation}
At the extrema $z \to \pm \infty$, it goes from $-1$ to $1$, so it connects
the TV and the FV.
We choose the solution to be centered at $z_0 = 0$ such that the leading order bounce 
$\varphi_0$ is odd.
The bounce equation for higher $\Delta^n$ orders of $\varphi_n$ is
\begin{align} \label{eq:phinEq}
  - \varphi_n'' + \frac12 \left( 3 \varphi_0^2 - 1 \right) \varphi_n &= Q_n,
  &
  Q_n &= \left[ \frac{D-1}{z + r} \, \varphi' - \bar V'(\varphi) \right]_{\Delta^n} \, ,
\end{align}
where $[\ldots]_{\Delta^n}$ selects the $n$-th order.
With the fixed parity of $\varphi_0$, the left-hand side preserves parity, so to 
establish the parity of $\varphi_n$, we only need to worry about the source term $Q_n$.
It consists of a friction term and the gradient of the potential that are evaluated 
from the lower $\varphi_{m<n}$ orders.
Expanding the friction term in powers of $\Delta$,
\begin{align} \label{eq:hpDef}
  \frac{1}{z + r} &= \sum_{p=1} \Delta^p h_p(z) \, , &
  h_1 &= \frac{1}{r_0} \, , &
  h_2 &= - \frac{z + r_1}{r_0^2} \, , &
  h_3 &= \frac{(z + r_1)^2}{r_0^3} - \frac{r_2}{r_0^2} \, , \dots
\end{align}
we can write the source explicitly as
\begin{equation} \label{eq:QnDef}
  Q_n = (D-1) \sum_{p+m=n} h_p \, \varphi_m' - \frac12 \sum_{a+b+c=n} \varphi_a \varphi_b \varphi_c - \delta_{n1} \, ,
\end{equation}
where $p, m, a, b, c < n$.
The newest radius coefficient $r_{n-1}$ enters only through $h_n$, multiplying $\varphi_0'$, 
so that for $n \geq 2$
\begin{equation} \label{eq:QnSplit}
  Q_n = -\frac{(D-1) \, r_{n-1}}{r_0^2} \, \varphi_0'+\hat Q_n \, .
\end{equation}
%
%
The first term is even for every $n$, so we cannot construct odd parity $\varphi_n(z)$
unless the $r_{n-1} = 0$.

{\bf Solving at order $\mathbf{n}$.}
The homogeneous part of~\eqref{eq:phinEq} has two solutions
\begin{align} \label{eq:Lambda12}
  \Lambda_1 (z) &= \varphi_0'(z) \, , &
  \Lambda_2 (z) &= \frac{6 z + 8 \sinh z + \sinh 2z}{4 (1 + \cosh z)} \, .
\end{align}
$\Lambda_1$ is even and decays on both sides, while $\Lambda_2$ is odd and grows 
exponentially on both sides.
The general solution of~\eqref{eq:phinEq} is constructed from them at each order
\begin{equation} \label{eq:phinGen}
  \varphi_n(z) = A_n \Lambda_1(z) + B_n \Lambda_2(z) + 
  \Lambda_1(z) \int_0^z \Lambda_2 (t) Q_n (t) \, {\rm d}t - 
  \Lambda_2(z) \int_0^z \Lambda_1 (t) Q_n (t) \, {\rm d}t \, .
\end{equation}
The third term stays finite away from the wall because the growth of its integral is 
compensated by the suppression of $\Lambda_1$.
The coefficient of the growing $\Lambda_2$ then has to vanish on both sides, which requires
\begin{align} \label{eq:solvability}
  B_n &= \int_0^\infty \Lambda_1 Q_n \, {\rm d}t = - \int_{-\infty}^0 \Lambda_1 Q_n \, {\rm d}t \, ,
  & &\Rightarrow &
  \int_{-\infty}^{\infty} \Lambda_1 Q_n \, {\rm d}t &= 0 \, .
\end{align}
This last condition on the source term fixes the radius.
At $n = 1$ the source is $Q_1 = (D-1) \varphi_0'/r_0 - 1$, and the condition gives $r_0 = (D-1)/3$.
For $n \geq 2$, inserting~\eqref{eq:QnSplit} gives
\begin{equation} \label{eq:rnSolv}
  r_{n-1} = \frac{r_0}{2} \int_{-\infty}^{\infty} \varphi_0' \, \hat Q_n \, {\rm d}t \, .
\end{equation}
The solution that does not grow on either side is
\begin{align} \label{eq:phinP}
  \varphi_n &= A_n \Lambda_1 + P_n \, , &
  P_n &= \Lambda_1 \int_0^z \Lambda_2 Q_n \, {\rm d}t + \Lambda_2 \int_z^\infty \Lambda_1 Q_n \, {\rm d}t \, ,
\end{align}
where the particular $P_n$ part of the solution trivially vanishes at $z = 0$.
The coefficient $A_n$ of the even homogeneous part is not fixed, and it plays a similar
role to $z_0$ at order zero.

{\bf The limits are the vacua.}
We now show that far from the wall each $\varphi_n$ tends to a constant, and that these constants build
the false vacuum on the right and the true vacuum on the left.
Here we call a term exponentially small if it vanishes as $e^{-|z|}$, up to powers of $z$.

We first go order by order.
At order zero, $\varphi_0$ tends to $\pm 1$, and $1 - \varphi_0^2 = 1/\cosh^2(z/2)$ is exponentially small.
We suppose that all the coefficients below order $n$ tend to constants, up to exponentially small terms.
Their derivatives are then exponentially small, and so are the friction terms in~\eqref{eq:QnDef}, since
the $h_p$ are polynomials in $z$.
The cubic terms tend to products of the limits, so $Q_n$ tends to a constant $Q_n(\pm\infty)$.
With $\frac12 (3 \varphi_0^2 - 1) = 1 - \frac32 (1 - \varphi_0^2)$, we write~\eqref{eq:phinEq} as
\begin{equation} \label{eq:phinFar}
  - \varphi_n'' + \varphi_n = Q_n(\pm\infty) + \Big( Q_n - Q_n(\pm\infty) \Big)
  + \frac32 \left( 1 - \varphi_0^2 \right) \varphi_n \, ,
\end{equation}
where the last two terms are exponentially small for a solution that does not grow.
Without them, the solutions are the constant $Q_n(\pm\infty)$ plus a combination of $e^{\pm z}$, and the
growing exponential is excluded.
The last two terms change the solution only by exponentially small terms, with one more power of $z$
when a term has the same exponent as the decaying $e^{-|z|}$.
So $\varphi_n$ tends to
\begin{equation}
  \varphi_n(\pm\infty) = Q_n(\pm\infty) \, ,
\end{equation}
up to exponentially small terms, and by induction this holds at every order.

It remains to identify the limits.
Far from the wall, $\varphi''$ and $\varphi'$ vanish at every order, and so does the friction term, which
contains $\varphi'$.
The full bounce equation~\eqref{eq:bounceEq} then reduces to the condition for a stationary point of the
potential,
\begin{equation} \label{eq:phinLimits}
  \bar V' \left( \varphi(\pm\infty) \right) = 0 \, ,
\end{equation}
at every order in $\Delta$.
Starting from the vacua $\pm 1$ of the symmetric potential at order zero, \eqref{eq:phinLimits} builds,
order by order, the false vacuum on the right and the true vacuum on the left.
For example, $Q_1(\pm\infty) = -1$ and $Q_2(\pm\infty) = \mp \frac32$ give
\begin{equation}
  \varphi_{\rm FV, TV} = \pm 1 - \Delta \mp \frac32 \Delta^2 + {\cal O}(\Delta^3) \, ,
\end{equation}
which solves $\bar V'(\varphi) = \frac12 \varphi (\varphi^2 - 1) + \Delta = 0$ to this order.
So the bounce goes from the true to the false vacuum at every order, although we only required that it
does not grow.

{\bf Parity of the bounce.}
We now show that the coefficients $A_n$ can be chosen such that
\begin{align} \label{eq:bounceParity}
  \varphi_n(-z)  &= (-1)^{n+1} \varphi_n(z) \, , & 
  r_{\text{odd}} &= 0 \, .
\end{align}
The left-hand side of~\eqref{eq:phinEq} preserves the parity of $\varphi_n$.
%
%
So $\varphi_n$ can have a definite parity only if the source $Q_n$ has the same parity.
The $r_{n-1}$ term in~\eqref{eq:QnSplit} is even for every $n$, so for $Q_n$ to be odd 
at even $n$, the odd radius coefficients have to vanish
\begin{align}
  r_{2n + 1} = 0 \, .
\end{align}
With only even $r_{2n} \neq 0$, the friction coefficients have the parity
\begin{equation} \label{eq:hpParity}
  h_p(-z) = (-1)^{p+1} h_p(z) \, .
\end{equation}
To see this, we expand the $1/\bar \rho$ in a geometric series
\begin{equation} \label{eq:hpSeries}
  \frac{1}{z + r} = \frac{\Delta}{r_0} \sum_{k=0} \left( - \frac{\Delta}{r_0} \right)^k
  \left( z + r_1 + r_2 \Delta + r_3 \Delta^2 + \dots \right)^k \, .
\end{equation}
Picking $z$ from $j$ of the $k$ brackets and the radius coefficients $r_{q_1}, \dots, r_{q_i}$ 
from the other $i = k - j$, we get a term proportional to
\begin{equation}
  z^j \, r_{q_1} \cdots r_{q_i} \, \Delta^{1 + k + (q_1 - 1) + \dots + (q_i - 1)}
  = z^j \, r_{q_1} \cdots r_{q_i} \, \Delta^{1 + j + q_1 + \dots + q_i} \, ,
\end{equation}
which belongs to $h_p$ with $p = 1 + j + q_1 + \dots + q_i$.
When all the $q$ are even, the power $j$ of $z$ therefore has the parity of $p + 1$.

We now go order by order.
At order zero, $\varphi_0$ is odd by our choice of $z_0$.
We suppose that the parities~\eqref{eq:bounceParity} hold for all the coefficients below order $n$.
In~\eqref{eq:QnDef}, the friction terms and the cubic terms then have the parities
\begin{align}
  (-1)^{p+1} (-1)^m &= (-1)^{n+1} \, , & (-1)^{a+b+c+3} &= (-1)^{n+1} \, ,
\end{align}
respectively, since the derivative flips the parity of $\varphi_m$ and the indices add up to $n$, 
and the constant in $Q_1$ is even.
So $Q_n$ has the parity of $\varphi_n$, once the odd radius coefficients are removed.

It remains to show that $\varphi_n$ then indeed has this parity.
If $Q_n$ has the parity $s = \pm 1$, substituting $t \to -t$ in~\eqref{eq:phinP} and 
using that $\Lambda_1$ is even and $\Lambda_2$ odd, gives
\begin{equation} \label{eq:PnParity}
  P_n(-z) = s \, P_n(z) - s \, \Lambda_2(z) \int_{-\infty}^{\infty} \Lambda_1 Q_n \, {\rm d}t \, ,
\end{equation}
and the last term vanishes by the solvability condition in~\eqref{eq:solvability}, so 
$P_n$ has the parity of $Q_n$.
At odd $n$, the even $A_n \Lambda_1$ in~\eqref{eq:phinP} does not change this, and $A_n$ 
stays free.
At even $n$, we have to set $A_n = 0$.
So the parities~\eqref{eq:bounceParity} hold at every order, in any $D$.
Summed over $n$, they give
\begin{align} \label{eq:bounceReflection}
  \varphi(-z; -\Delta) &= -\varphi(z; \Delta) \, , & r(-\Delta) &= -r(\Delta) \, .
\end{align}

{\bf The center of the wall.}
The coefficients $A_\text{odd}$ in~\eqref{eq:phinP} remain undetermined.
They decide where in the wall to place $z = 0$, which leaves the bounce as a 
function of $\rhot$ unchanged, so we can choose them as is most convenient.

For numerical work, one can put $z = 0$ at $\rhot = r_0/\Delta$.
All the $r_n$ with $n \geq 1$ then vanish, and the expansion can be compared with 
a numerical bounce at $z = \rhot - r_0/\Delta$, without any further shift.

For analytical work, it is convenient to put $z = 0$ where the field is halfway 
between the two vacua
\begin{equation} \label{eq:wallCenter}
  \varphi(0; \Delta) = \frac12 \big( \varphi_{\rm TV} + \varphi_{\rm FV} \big) = -\Delta + O(\Delta^3) \, .
\end{equation}
The right-hand side is odd in $\Delta$, because changing the sign of both $\varphi$ and $\Delta$ leaves $\bar V$ unchanged
and exchanges the two vacua.
At even orders this gives $\varphi_n(0) = 0$, as required by the parities, and at odd orders it fixes $A$.
With this choice, the first order is a constant, and up to second order we have\footnote{
The same $\varphi_1$, $\varphi_2$ and $r_2$ were found in~\cite{thinwall}, where $\varphi_3$ is also given.
There, the free coefficient at third order was fixed differently, and $\varphi_3$ does not satisfy~\eqref{eq:wallCenter}.}
\begin{align} \label{eq:r0r2}
 r &= \frac{r_0 + \Delta^2 r_2}{\Delta} + O(\Delta^3)\,, &
 r_0 &= \frac{D-1}{3} \, , &
 r_2 &=  \frac{\pi^2 - 6}{3r_0} + 6 - \pi^2 - 4 r_0  \, .
\end{align}
With the shorthands
\begin{align} \label{eq:tDef}
 \tanh \frac{z}{2} &\equiv t \, ,
 &
 {\rm sech}^2\frac{z}{2} &\equiv 1 - t^2 \, ,
\end{align}
the bounce is
\begin{equation} \label{eq:phi012}
    \varphi_0(z)  = t \, , \qquad  \varphi_1 = -1 \, , \qquad  \varphi_2(z)  = \frac{\varphi_2^{(-1)}(z)}{r_0} + \varphi_2^{(0)}(z) \, ,
\end{equation}
where
\begin{align}
  \varphi_2^{(-1)}(z) & = \frac{1 - t^2}{4} \Big( 3 \left( \text{Li}_2\left(-e^z\right)-\text{Li}_2\left(-e^{-z}\right) \right)
  - z + e^z z (\sinh z + 4)
  \nonumber \\
  & \qquad + \sinh z - 2 \log \left(e^z+1\right) \sinh z \, (\cosh z + 4) \Big) \, ,
  \\
  \varphi_2^{(0)} (z)& = - \frac{3}{2} \, t - \frac{3}{4} \, z \left( 1 - t^2 \right) .
\end{align}
The superscripts in $\varphi_2^{(n)}$ trace $r_0$ 
powers in the $\varphi_2(z)$ solution.

\section{Generic fluctuations to second order} \label{app:RnuCalc}

In this appendix, we derive the first three orders $F_0$, $F_1$ and $F_2$ of the
expansion~\eqref{eq:DefLnRnuFn}, and show that all the odd orders vanish.
A supplementary note accompanying this paper writes out the intermediate steps of this appendix and
of App.~\ref{app:HigherOrders}, and an accompanying Mathematica notebook checks their main steps and results.
Here and below, $R_\nu$ stands for $R_\nu(\rho \to \infty)$ of~\eqref{eq:SppDefdnu}.
We use $\bar\rho = m \rho$, the variable $z = \bar\rho - r$ and the shorthand $t = \tanh(z/2)$
of App.~\ref{app:bounce}, and a prime denotes a derivative with respect to $\bar\rho$ or $z$.
In units of $m^2$, the fluctuation operator~\eqref{eq:Sppnu} contains
$\bar V^{(2)} = \frac12 (3 \varphi^2 - 1)$, which in the two vacua is
\begin{equation} \label{eq:mTVFVexpa}
\begin{split}
  \bar V^{(2)}_{\rm TV} &= \frac{m_{\rm TV}^2}{m^2}
  = 1 + 3 \Delta - 3 \Delta^2 + \frac{15}{2} \Delta^3 + {\cal O}(\Delta^4) \, ,
  \\
  \bar V^{(2)}_{\rm FV} &= \frac{m_{\rm FV}^2}{m^2}
  = 1 - 3 \Delta - 3 \Delta^2 - \frac{15}{2} \Delta^3 + {\cal O}(\Delta^4) \, .
\end{split}
\end{equation}
We first write $\ln R_\nu$ as the sum of a part that contains only the solutions in the two vacua, and a
part that depends on the bounce.
We then treat the two parts in App.~\ref{app:interior} and App.~\ref{app:bouncepart}, respectively.

The solution $\psi_\nu$ of~\eqref{eq:Sppnu} is regular at the origin.
In the false vacuum, the regular solution is $\psi_{\nu \rm FV} = \sqrt{\bar\rho} \, I_\nu(m_{\rm FV} \rho)$.
Inside the bubble, the bounce sits at the true vacuum, and $\psi_\nu$ is proportional to
$\psi_{\nu \rm TV} = \sqrt{\bar\rho} \, I_\nu(m_{\rm TV} \rho)$, up to exponentially small terms.
We also use the solution $\psi_\nu^\infty$ that vanishes at $\bar\rho \to \infty$, which, as we show
below, lets us integrate half of the integrands in $\ln R_\nu$ exactly.
Outside the bubble, it is equal to $\psi_{\nu \rm FV}^\infty = \sqrt{\bar\rho} \, K_\nu(m_{\rm FV} \rho)$,
and we denote by $\psi_{\nu \rm TV}^\infty = \sqrt{\bar\rho} \, K_\nu(m_{\rm TV} \rho)$ the analogous
solution in the true vacuum.
We work with the logarithmic derivatives
\begin{align}
  g_\nu &= \frac{\psi_\nu'}{\psi_\nu} \, , &
  g_\nu^\infty &= \frac{\psi_\nu^{\infty \prime}}{\psi_\nu^\infty} \, ,
\end{align}
and in the same way $g_{\nu \rm TV}$, $g_{\nu \rm FV}$, $g_{\nu \rm TV}^\infty$ and
$g_{\nu \rm FV}^\infty$, which do not depend on how the solutions are normalized.

Since $\psi_\nu$ and $\psi_{\nu \rm FV}$ start in the same way at the origin, \eqref{eq:SppDefdnu}
gives
\begin{equation}
  \ln R_\nu = \int_0^\infty {\rm d}\bar\rho \left( g_\nu - g_{\nu \rm FV} \right) .
\end{equation}
We add and subtract $g_{\nu \rm TV}$ for $\bar\rho < r$, and get
\begin{equation} \label{lnRsplit}
  \ln R_\nu = \ln \frac{\psi_{\nu \rm TV}}{\psi_{\nu \rm FV}} \bigg|_0^r
  + \int_{-\infty}^0 {\rm d}z \left( g_\nu - g_{\nu \rm TV} \right)
  + \int_0^\infty {\rm d}z \left( g_\nu - g_{\nu \rm FV} \right) .
\end{equation}
In the first integral, we extended the lower limit from $z = -r$ to $-\infty$, which changes the
result only by exponentially small terms, since inside the bubble $g_\nu = g_{\nu \rm TV}$.
The first term contains only Bessel functions, and it is the term discussed in~\eqref{eq:Besselnu}.

Since $\psi_\nu$ and $\psi_\nu^\infty$ solve the same equation, the combination
\begin{equation} \label{eq:constRR}
  \psi_\nu' \psi_\nu^\infty - \psi_\nu \psi_\nu^{\infty \prime}
  = \psi_\nu \psi_\nu^\infty \left( g_\nu - g_\nu^\infty \right)
\end{equation}
does not depend on $\bar\rho$.
The logarithm of the right-hand side is therefore constant, and its derivative gives
\begin{equation} \label{eq:gplusg}
  g_\nu + g_\nu^\infty = \left( \ln \psi_\nu \psi_\nu^\infty \right)'
  = - \left( \ln \left( g_\nu - g_\nu^\infty \right) \right)' .
\end{equation}
The same holds in the vacua, where the combination is equal to one, since~\cite[Eq.~10.28.2]{DLMF}
\begin{equation}
  I_\nu'(x) K_\nu(x) - I_\nu(x) K_\nu'(x) = \frac{1}{x} \, .
\end{equation}
This gives
\begin{equation} \label{eq:gvacdiff}
  g_{\nu \rm TV} - g_{\nu \rm TV}^\infty
  = \frac{1}{\bar\rho \, I_\nu(m_{\rm TV} \rho) \, K_\nu(m_{\rm TV} \rho)} \, ,
\end{equation}
and in the same way in the false vacuum.

We now write the two integrals in~\eqref{lnRsplit} with
\begin{equation}
  g_\nu = \frac12 \left( g_\nu - g_\nu^\infty \right) + \frac12 \left( g_\nu + g_\nu^\infty \right) ,
\end{equation}
and in the same way for the vacua.
By~\eqref{eq:gplusg}, the parts with $g_\nu + g_\nu^\infty$ are integrals of derivatives.
The contributions at $z \to \pm \infty$ vanish, since there $g_\nu$ and $g_\nu^\infty$ approach their
vacuum values, see~\eqref{eq:approachVac} below, and $g_\nu - g_\nu^\infty$ at $z = 0$ cancels between
the two integrals, so they give
\begin{equation}
  \frac12 \ln \frac{g_{\nu \rm TV} - g_{\nu \rm TV}^\infty}{g_{\nu \rm FV} - g_{\nu \rm FV}^\infty}
  \bigg|_{z = 0}
  = \frac12 \ln \frac{I_\nu(m_{\rm FV} R_b) \, K_\nu(m_{\rm FV} R_b)}
  {I_\nu(m_{\rm TV} R_b) \, K_\nu(m_{\rm TV} R_b)} \, ,
\end{equation}
where we used~\eqref{eq:gvacdiff} at $\bar\rho = r$, and $R_b = r/m$ is the bubble radius.
In the first term of~\eqref{lnRsplit}, the factors $\sqrt{\bar\rho}$ cancel, and since
$I_\nu(x) \propto x^\nu$ at small $x$,
\begin{equation} \label{eq:lnRorigin}
  \ln \frac{\psi_{\nu \rm TV}}{\psi_{\nu \rm FV}} \bigg|_0^r
  = \ln \frac{I_\nu(m_{\rm TV} R_b)}{I_\nu(m_{\rm FV} R_b)} - \nu \ln \frac{m_{\rm TV}}{m_{\rm FV}} \, .
\end{equation}
Together, the two results give
\begin{align} \label{eq:lnRsym}
  \ln R_\nu &= - \nu \ln \frac{m_{\rm TV}}{m_{\rm FV}}
  + \frac12 \ln \frac{I_\nu(m_{\rm TV} R_b) \, K_\nu(m_{\rm FV} R_b)}
  {I_\nu(m_{\rm FV} R_b) \, K_\nu(m_{\rm TV} R_b)}
  \\
  & \quad + \frac12 \int_{-\infty}^0 {\rm d}z \left[ \left( g_\nu - g_\nu^\infty \right)
  - \left( g_{\nu \rm TV} - g_{\nu \rm TV}^\infty \right) \right]
  + \frac12 \int_0^\infty {\rm d}z \left[ \left( g_\nu - g_\nu^\infty \right)
  - \left( g_{\nu \rm FV} - g_{\nu \rm FV}^\infty \right) \right] , \nonumber
\end{align}
in which the solutions on the bounce enter only through $g_\nu - g_\nu^\infty$.
The first line contains only the vacuum solutions, evaluated at the bubble radius.
The second line depends on the bounce, and receives contributions only from around the wall, where the
bounce differs from the vacua, as we show in App.~\ref{app:bouncepart}.
We expand both lines in $\Delta$ at fixed $y$, and write
\begin{equation}
  F_n = F_n^{\rm vac} + F_n^{\rm bounce} \, ,
\end{equation}
for the contributions of the first and the second line, respectively.
For the vacuum part, we only need known expansions of the Bessel functions, while for the bounce part,
we need the solutions around the wall.

\subsection{The vacuum part} \label{app:interior}

The first line of~\eqref{eq:lnRsym} contains only Bessel functions at the bubble radius.
We expand them for a large order, write the result as an integral, and use it to show that the odd orders
vanish and to find $F_0^{\rm vac}$ and $F_2^{\rm vac}$.

Both the order $\nu = r_0 y/\Delta$ and the arguments $m_{\rm TV, FV} R_b \simeq r_0/\Delta$ of the
Bessel functions are large.
We write the arguments as
\begin{equation}
\begin{split}
  m_{\rm TV, FV}^2 R_b^2 &= \left( 1 + \alpha_{\rm TV, FV} \right) \frac{r_0^2}{\Delta^2} \, ,
  \\
  \nu^2 + m_{\rm TV, FV}^2 R_b^2 &= \left( k^2 + \alpha_{\rm TV, FV} \right) \frac{r_0^2}{\Delta^2} \, .
\end{split}
\end{equation}
With $R_b = r/m$, $r$ of~\eqref{eq:r0r2} and~\eqref{eq:mTVFVexpa}, we find
\begin{equation} \label{eq:alphaTVFV}
\begin{split}
  \alpha_{\rm TV, FV} &= \frac{m_{\rm TV, FV}^2}{m^2} \, \frac{(\Delta r)^2}{r_0^2} - 1
  \\
  &= \pm 3 \Delta + \left( \frac{2 r_2}{r_0} - 3 \right) \Delta^2
  \pm \left( \frac{15}{2} + \frac{6 r_2}{r_0} \right) \Delta^3 + {\cal O}(\Delta^4) \, ,
\end{split}
\end{equation}
with the upper sign in the true vacuum, so the $\alpha_{\rm TV, FV}$ are small, of order $\Delta$.
The expansion of the Bessel functions for a large argument at fixed order breaks down when the order
becomes comparable to the argument, which is the case here, so we use the expansion for a large order at
a fixed ratio of the argument to the order~\cite[Eqs.~10.41.3, 10.41.4]{DLMF},
\begin{equation} \label{eq:largeOrder}
\begin{split}
  I_\nu(m_{\rm TV, FV} R_b) &\simeq
  \frac{\exp \left\{ \frac{r_0}{\Delta} \left[ \sqrt{k^2 + \alpha}
  - y \, {\rm arcsinh} \frac{y}{\sqrt{1 + \alpha}} \right] \right\}}
  {\sqrt{2\pi r_0/\Delta} \, \left( k^2 + \alpha \right)^{1/4}}
  \bigg( 1 + \sum_{j \geq 1} \frac{u_j}{\nu^j} \bigg) \, ,
  \\
  K_\nu(m_{\rm TV, FV} R_b) &\simeq
  \frac{\pi \, \exp \left\{ - \frac{r_0}{\Delta} \left[ \sqrt{k^2 + \alpha}
  - y \, {\rm arcsinh} \frac{y}{\sqrt{1 + \alpha}} \right] \right\}}
  {\sqrt{2\pi r_0/\Delta} \, \left( k^2 + \alpha \right)^{1/4}}
  \bigg( 1 + \sum_{j \geq 1} \frac{(-1)^j u_j}{\nu^j} \bigg) \, ,
\end{split}
\end{equation}
with $\alpha = \alpha_{\rm TV, FV}$, respectively.
The $u_j$ are polynomials in $y/\sqrt{k^2 + \alpha}$ that contain only the powers $j, j+2, \dots, 3j$,
starting with
\begin{equation}
  u_1 = \frac{1}{24} \left( \frac{3 y}{\sqrt{k^2 + \alpha}} - \frac{5 y^3}{(k^2 + \alpha)^{3/2}} \right) .
\end{equation}
We insert~\eqref{eq:largeOrder} into the first line of~\eqref{eq:lnRsym}.
The prefactors cancel, and the first line becomes
\begin{equation} \label{eq:BesselUV}
\begin{split}
  & - \nu \ln \frac{m_{\rm TV}}{m_{\rm FV}}
  + \frac{r_0}{\Delta} \bigg[ \sqrt{k^2 + \alpha} - y \, {\rm arcsinh} \frac{y}{\sqrt{1 + \alpha}}
  \bigg]_{\alpha = \alpha_{\rm FV}}^{\alpha = \alpha_{\rm TV}}
  \\
  & + \frac12 \ln \frac{\big( 1 + \sum_j u_j^{\rm TV}/\nu^j \big)
  \big( 1 + \sum_j (-1)^j u_j^{\rm FV}/\nu^j \big)}
  {\big( 1 + \sum_j (-1)^j u_j^{\rm TV}/\nu^j \big) \big( 1 + \sum_j u_j^{\rm FV}/\nu^j \big)} \, ,
\end{split}
\end{equation}
where $u_j^{\rm TV, FV}$ are the $u_j$ at $\alpha = \alpha_{\rm TV, FV}$.
Since $1 + \alpha + y^2 = k^2 + \alpha$, the bracket changes with $\alpha$ as
\begin{equation}
  \frac{{\rm d}}{{\rm d}\alpha} \left[ \sqrt{k^2 + \alpha} - y \, {\rm arcsinh} \frac{y}{\sqrt{1 + \alpha}} \right]
  = \frac{1}{2 \sqrt{k^2 + \alpha}} + \frac{y^2}{2 (1 + \alpha) \sqrt{k^2 + \alpha}}
  = \frac{\sqrt{k^2 + \alpha}}{2 (1 + \alpha)} \, ,
\end{equation}
so the second term in~\eqref{eq:BesselUV} is
\begin{equation} \label{eq:vacInt}
  \frac{r_0}{2 \Delta} \int_{\alpha_{\rm FV}}^{\alpha_{\rm TV}} {\rm d}\alpha \,
  \frac{\sqrt{k^2 + \alpha}}{1 + \alpha} \, .
\end{equation}

We first show that the first line of~\eqref{eq:lnRsym} is even in $\Delta$.
Changing the sign of $\Delta$ at fixed $y$ changes the sign of $\nu$, and it exchanges $\alpha_{\rm TV}$
and $\alpha_{\rm FV}$.
Indeed, $\Delta r$ is even in $\Delta$ by~\eqref{eq:bounceReflection}, and the masses go into each other,
since changing the sign of both $\varphi$ and $\Delta$ leaves $\bar V$ unchanged and exchanges the two
vacua, see App.~\ref{app:bounce}.
So the first term of~\eqref{eq:BesselUV} does not change, and in~\eqref{eq:vacInt} both the factor
$1/\Delta$ and the integral change sign.
In the logarithm, $1/\nu^j$ gives a factor $(-1)^j$, and the $u_j$ depend on $\Delta$ only through
$\alpha$, so that
\begin{equation}
  \frac{u_j^{\rm TV}}{\nu^j} \to (-1)^j \, \frac{u_j^{\rm FV}}{\nu^j} \, , \qquad
  \frac{u_j^{\rm FV}}{\nu^j} \to (-1)^j \, \frac{u_j^{\rm TV}}{\nu^j} \, ,
\end{equation}
which maps the numerator of the logarithm into itself and the denominator into itself.
Hence $F_n^{\rm vac} = 0$ for all odd $n$.

For the even orders, we expand the integrand in~\eqref{eq:vacInt},
\begin{equation}
  \frac{\sqrt{k^2 + \alpha}}{1 + \alpha} = k + \left( \frac{1}{2k} - k \right) \alpha
  + \left( k - \frac{1}{2k} - \frac{1}{8k^3} \right) \alpha^2 + {\cal O}(\alpha^3) \, ,
\end{equation}
and integrate term by term.
By~\eqref{eq:alphaTVFV},
\begin{equation}
\begin{split}
  \alpha_{\rm TV} - \alpha_{\rm FV} &= 6 \Delta + \left( 15 + \frac{12 r_2}{r_0} \right) \Delta^3
  + {\cal O}(\Delta^5) \, ,
  \\
  \alpha_{\rm TV}^2 - \alpha_{\rm FV}^2 &= \left( \frac{24 r_2}{r_0} - 36 \right) \Delta^3
  + {\cal O}(\Delta^5) \, ,
  \\
  \alpha_{\rm TV}^3 - \alpha_{\rm FV}^3 &= 54 \, \Delta^3 + {\cal O}(\Delta^5) \, ,
\end{split}
\end{equation}
and the higher powers of $\alpha$ contribute to~\eqref{eq:vacInt} only from $\Delta^4$ on.
At leading order, \eqref{eq:vacInt} is $3 r_0 k$, and at order $\Delta^2$ it is
\begin{equation}
\begin{split}
  & \frac{r_0}{2} \bigg[ \left( 15 + \frac{12 r_2}{r_0} \right) k
  + \frac12 \left( \frac{1}{2k} - k \right) \left( \frac{24 r_2}{r_0} - 36 \right)
  + 18 \left( k - \frac{1}{2k} - \frac{1}{8k^3} \right) \bigg]
  \\
  & \qquad = \left( \frac{51}{2} \, k - \frac{9}{k} - \frac{9}{8k^3} \right) r_0 + \frac{3 r_2}{k} \, .
\end{split}
\end{equation}
The first term of~\eqref{eq:BesselUV} is given in~\eqref{eq:lnmTVmFV}, and contributes
$-3 r_0 y$ and $-\frac{51}{2} r_0 y \, \Delta^2$.
The logarithm in~\eqref{eq:BesselUV} is odd in $1/\nu$, since changing the sign of $1/\nu$ exchanges its
numerator and denominator.
To order $\Delta^2$, only $j = 1$ contributes, and the logarithm is $(u_1^{\rm TV} - u_1^{\rm FV})/\nu$.
At leading order, $y/\sqrt{k^2 + \alpha}$ is $y/k$, and it changes by $-3 y \Delta/k^3$ from the false to
the true vacuum, so that
\begin{equation}
  \frac{u_1^{\rm TV} - u_1^{\rm FV}}{\nu}
  = \frac{\Delta}{r_0 y} \, \frac{1}{24} \left( 3 - \frac{15 y^2}{k^2} \right)
  \left( - \frac{3 y \Delta}{k^3} \right) + {\cal O}(\Delta^4)
  = \frac{3 (4k^2 - 5)}{8 k^5 r_0} \, \Delta^2 + {\cal O}(\Delta^4) \, .
\end{equation}
Altogether,
\begin{equation} \label{eq:Fnin}
\begin{split}
  F_0^{\rm vac} &= 3 r_0 (k - y) \, ,
  \\
  F_2^{\rm vac} &= \left( \frac{51}{2} (k - y) - \frac{9}{k} - \frac{9}{8k^3} \right) r_0
  + \frac{3 r_2}{k} + \frac{3(4k^2 - 5)}{8 k^5 r_0} \, .
\end{split}
\end{equation}
At every order, all the terms in $F_n^{\rm vac}$, except those from $-\nu \ln (m_{\rm TV}/m_{\rm FV})$,
are functions of $k = \sqrt{1 + y^2}$, and therefore of $y^2$.
So the terms of $F_n^{\rm vac}$ that are linear in $y$, which are its only odd powers of $y$, come from
the first term of~\eqref{eq:lnRsym}, that is, from the condition at the origin.
In App.~\ref{app:HigherOrders}, we show that they are also the only odd powers of $y$ in $F_n$ at
small $y$.

\subsection{The bounce part} \label{app:bouncepart}

The second line of~\eqref{eq:lnRsym} contains the solutions around the wall, which we find order by
order in $\Delta$.
We first expand their equation and solve it at leading order.
We then show that, at every order, the solutions approach the vacuum solutions exponentially, which lets
us write $F_n^{\rm bounce}$ as a single integral over the bounce.
With the reflection of the bounce, this integral vanishes at the odd orders, and we compute it at the
leading and the second order.

{\bf Orders in $\mathbf{\Delta}$.}
From~\eqref{eq:Sppnu}, the logarithmic derivatives obey
\begin{equation} \label{geq}
  g_\nu' + g_\nu^2 = \frac{\nu^2 - \frac14}{\bar\rho^2} + \bar V^{(2)} \, ,
\end{equation}
and the same holds for $g_\nu^\infty$.
At fixed $y$, since $\Delta \bar\rho = \Delta (z + r) = r_0 + \Delta z + \Delta^2 r_2 + \dots$
by~\eqref{eq:r0r2}, the orbital term is
\begin{equation}
  \frac{\nu^2}{\bar\rho^2} = \frac{r_0^2 \, y^2}{(r_0 + \Delta z + \Delta^2 r_2 + \dots)^2} \, .
\end{equation}
With the bounce $\varphi = t - \Delta + \Delta^2 \varphi_2 + \dots$ of~\eqref{eq:phi012}, we have
$\bar V^{(2)} = 1 - \frac32 (1 - t^2) - 3 \Delta t + \Delta^2 (\frac32 + 3 t \varphi_2) + \dots$, and the
right-hand side of~\eqref{geq} becomes
\begin{equation} \label{eq:geqexp}
\begin{split}
  \frac{\nu^2 - \frac14}{\bar\rho^2} + \bar V^{(2)}
  &= k^2 - \frac32 \left( 1 - t^2 \right) + \Delta \left( - 3t - \frac{2 y^2}{r_0} \, z \right)
  \\
  & \quad + \Delta^2 \left( 3 t \varphi_2 + \frac32 + \frac{3 y^2}{r_0^2} \, z^2 - \frac{2 y^2 r_2}{r_0}
  - \frac{1}{4 r_0^2} \right) + {\cal O}(\Delta^3) \, .
\end{split}
\end{equation}
In the two vacua, we replace $\bar V^{(2)}$ by $\bar V^{(2)}_{\rm TV}$ and $\bar V^{(2)}_{\rm FV}$, which
gives
\begin{equation} \label{eq:geqvac}
  k^2 + \Delta \left( \pm 3 - \frac{2 y^2}{r_0} \, z \right)
  + \Delta^2 \left( - 3 + \frac{3 y^2}{r_0^2} \, z^2 - \frac{2 y^2 r_2}{r_0} - \frac{1}{4 r_0^2} \right)
  + {\cal O}(\Delta^3) \, ,
\end{equation}
with the upper sign in the true vacuum.
These are the values of~\eqref{eq:geqexp} far inside and far outside the bubble.

We expand $g_\nu = \sum_n \Delta^n g_\nu^{[n]}$, and in the same way $g_\nu^\infty$ and the vacuum
solutions.
At order $\Delta^n$, \eqref{geq} reads
\begin{equation} \label{eq:geqn}
  g_\nu^{[n] \prime} + \sum_{m=0}^{n} g_\nu^{[m]} g_\nu^{[n-m]}
  = \left( \frac{\nu^2 - \frac14}{\bar\rho^2} + \bar V^{(2)} \right)^{[n]} ,
\end{equation}
where the superscript $[n]$ denotes the coefficient of $\Delta^n$ at fixed $y$, as for $g_\nu$.
At $n = 0$, with $g_\nu^{[0]} = \psi_\nu^{[0] \prime}/\psi_\nu^{[0]}$, this is
\begin{equation} \label{ord0psieq}
  \psi_\nu^{[0] \prime \prime} = \left( k^2 - \frac{3}{2} \left( 1 - t^2 \right) \right)
  \psi_\nu^{[0]} \, .
\end{equation}
We insert $e^{kz}$ times a polynomial of degree two in $t$.
With $t' = (1 - t^2)/2$, the comparison of the powers of $t$ fixes the polynomial up to a factor, and the
solution that vanishes inside the bubble, at $z \to -\infty$, is
\begin{equation} \label{eq:psinu0}
  \psi_\nu^{[0]}(z) \propto e^{kz} \left( 4k^2 - 1 - 6k t + 3 t^2 \right) .
\end{equation}
At this order only the logarithmic derivative $g_\nu^{[0]}$ enters, so we do not need the normalization.
Far from the wall, $\psi_\nu^{[0]}$ behaves as $e^{kz}$ on both sides, since the polynomial tends to
$4k^2 + 6k + 2$ inside and to $4k^2 - 6k + 2$ outside, which do not vanish for $k > 1$.
Since~\eqref{ord0psieq} contains only $t^2$, the function $\psi_\nu^{[0]}(-z)$ is also a solution.
It vanishes outside the bubble, so it is the leading order of $\psi_\nu^\infty$, and
\begin{equation} \label{eq:ginf0}
  g_\nu^{\infty [0]}(z) = - g_\nu^{[0]}(-z) \, .
\end{equation}
At $n \geq 1$, the equations~\eqref{eq:geqn} are linear, since the terms with $m = 0$ and $m = n$ both
give $g_\nu^{[0]} g_\nu^{[n]}$,
\begin{equation} \label{eq:geqlin}
  g_\nu^{[n] \prime} + 2 g_\nu^{[0]} g_\nu^{[n]}
  = \left( \frac{\nu^2 - \frac14}{\bar\rho^2} + \bar V^{(2)} \right)^{[n]}
  - \sum_{m=1}^{n-1} g_\nu^{[m]} g_\nu^{[n-m]} \, ,
\end{equation}
and the same holds for $g_\nu^{\infty [n]}$, with $g_\nu^{\infty [0]}$ in place of $g_\nu^{[0]}$.
Since $\psi_\nu^{[0] \prime} = g_\nu^{[0]} \psi_\nu^{[0]}$, multiplying the left-hand side
of~\eqref{eq:geqlin} by $\psi_\nu^{[0]}(z)^2$ turns it into a derivative,
\begin{equation} \label{eq:psi2rule}
  \psi_\nu^{[0]}(z)^2 \left( g_\nu^{[n] \prime} + 2 g_\nu^{[0]} g_\nu^{[n]} \right)
  = \left( \psi_\nu^{[0]}(z)^2 \, g_\nu^{[n]} \right)' .
\end{equation}
So at each order, $g_\nu^{[n]}$ follows from the right-hand side by one integration, up to a constant
divided by $\psi_\nu^{[0]}(z)^2$.
For $g_\nu^{\infty [n]}$, the same holds with $\psi_\nu^{[0]}(-z)$, and in the vacua with $e^{\pm kz}$.
We use this several times below.

{\bf Approach to the vacua.}
Far from the wall, the bounce approaches the vacua, so we expect $g_\nu$ and $g_\nu^\infty$ to approach
the logarithmic derivatives in the vacua.
We need this, and the form of the vacuum solutions, to simplify $F_n^{\rm bounce}$ below.
We first find the vacuum solutions.
In the vacua, the leading-order solutions are $e^{\pm kz}$, so that $g_{\nu \rm TV, FV}^{[0]} = k$ and
$g_{\nu \rm TV, FV}^{\infty [0]} = -k$.
At $n \geq 1$, \eqref{eq:psi2rule} with $e^{kz}$ in place of $\psi_\nu^{[0]}$ gives
\begin{equation}
\begin{split}
  \left( e^{2kz} g_{\nu \rm TV, FV}^{[n]} \right)'
  &= e^{2kz} \bigg[ \left( \frac{\nu^2 - \frac14}{\bar\rho^2} + \bar V^{(2)}_{\rm TV, FV} \right)^{[n]}
  - \sum_{m=1}^{n-1} g_{\nu \rm TV, FV}^{[m]} g_{\nu \rm TV, FV}^{[n-m]} \bigg] .
\end{split}
\end{equation}
By~\eqref{eq:geqvac} and induction, the bracket is a polynomial in $z$, and so is one solution, whose
coefficients follow from comparing the powers of $z$.
Any other solution differs from it by a constant times $e^{-2kz}$, which grows toward the origin, so the
solution that is regular there is this polynomial.
For $g_{\nu \rm TV, FV}^{\infty [n]}$, we use $e^{-kz}$ instead, and the other solutions differ
by a constant times $e^{2kz}$, which grows outward, so the solution that vanishes at infinity is a
polynomial as well.

We now show that $g_\nu$ and $g_\nu^\infty$ approach these polynomials exponentially, on both sides of
the wall and at every order.
This follows from the bounce, which approaches its vacuum values exponentially at every order,
by~\eqref{eq:phinFar}.
Since the orbital terms are the same on the bounce and in the vacua, \eqref{eq:geqexp} differs
from~\eqref{eq:geqvac} only through $\bar V^{(2)} - \bar V^{(2)}_{\rm TV, FV}$, which vanishes as
$e^{-|z|}$, up to powers of $z$.
At leading order, \eqref{eq:psinu0} gives
\begin{equation}
  g_\nu^{[0]} - k = \frac{1 - t^2}{2} \, \frac{6t - 6k}{4k^2 - 1 - 6kt + 3t^2} \, ,
\end{equation}
which vanishes as $1 - t^2 \simeq 4 e^{-|z|}$ on both sides, since the denominator does not vanish
there.

At $n \geq 1$, we proceed by induction in $n$.
Inside the bubble, we compare $g_\nu^{[n]}$ with $g_{\nu \rm TV}^{[n]}$.
The true-vacuum version of~\eqref{eq:geqlin} has $g_{\nu \rm TV}^{[0]} = k$, and we subtract it
from~\eqref{eq:geqlin}.
On the left-hand side, we write
\begin{equation}
  2 g_\nu^{[0]} g_\nu^{[n]} - 2k \, g_{\nu \rm TV}^{[n]}
  = 2 g_\nu^{[0]} \left( g_\nu^{[n]} - g_{\nu \rm TV}^{[n]} \right)
  + 2 \left( g_\nu^{[0]} - k \right) g_{\nu \rm TV}^{[n]} \, ,
\end{equation}
and on the right-hand side the orbital terms cancel, which gives
\begin{equation} \label{eq:approachTV}
\begin{split}
  & \left( g_\nu^{[n]} - g_{\nu \rm TV}^{[n]} \right)'
  + 2 g_\nu^{[0]} \left( g_\nu^{[n]} - g_{\nu \rm TV}^{[n]} \right)
  = \left( \bar V^{(2)} - \bar V^{(2)}_{\rm TV} \right)^{[n]}
  - 2 \left( g_\nu^{[0]} - k \right) g_{\nu \rm TV}^{[n]}
  \\
  & \qquad - \sum_{m=1}^{n-1} \left( g_\nu^{[m]} g_\nu^{[n-m]}
  - g_{\nu \rm TV}^{[m]} g_{\nu \rm TV}^{[n-m]} \right) .
\end{split}
\end{equation}
The first term on the right-hand side vanishes as $e^{z}$, up to powers of $z$, by
App.~\ref{app:bounce}, and the second by the leading order.
For the sum, we write
\begin{equation}
  g_\nu^{[m]} g_\nu^{[n-m]} - g_{\nu \rm TV}^{[m]} g_{\nu \rm TV}^{[n-m]}
  = \left( g_\nu^{[m]} - g_{\nu \rm TV}^{[m]} \right) g_\nu^{[n-m]}
  + g_{\nu \rm TV}^{[m]} \left( g_\nu^{[n-m]} - g_{\nu \rm TV}^{[n-m]} \right) ,
\end{equation}
which vanishes in the same way by induction, since the lower orders grow at most as powers of $z$.
We write ${\cal O}(e^{z})$ for such terms, which vanish as $e^{z}$ up to powers of $z$.

To solve~\eqref{eq:approachTV}, we multiply it by $\psi_\nu^{[0]}(z)^2$, as in~\eqref{eq:psi2rule}.
Its left-hand side becomes the derivative of
$\psi_\nu^{[0]}(z)^2 (g_\nu^{[n]} - g_{\nu \rm TV}^{[n]})$, and its right-hand side becomes
$\psi_\nu^{[0]}(z)^2 \, {\cal O}(e^{z})$.
Inside the bubble, $\psi_\nu^{[0]}(z)^2$ behaves as $e^{2kz}$, and integrating from $-\infty$ gives
\begin{equation}
  \psi_\nu^{[0]}(z)^2 \left( g_\nu^{[n]} - g_{\nu \rm TV}^{[n]} \right) = C + {\cal O} \left( e^{(2k+1) z} \right) ,
\end{equation}
with a constant $C$.
After dividing by $\psi_\nu^{[0]}(z)^2$, the constant gives a term proportional to $e^{-2kz}$, which grows
deep inside the bubble, where $\psi_\nu$ is proportional to $\psi_{\nu \rm TV}$.
So $C = 0$, and
\begin{equation}
  g_\nu^{[n]} - g_{\nu \rm TV}^{[n]} = {\cal O} \left( e^{z} \right) .
\end{equation}

Outside the bubble, we compare with the false vacuum in the same way.
Now the right-hand side is ${\cal O}(e^{-z})$, while $\psi_\nu^{[0]}(z)^2$ grows as $e^{2kz}$, so
\begin{equation}
  \psi_\nu^{[0]}(z)^2 \left( g_\nu^{[n]} - g_{\nu \rm FV}^{[n]} \right) = C + {\cal O} \left( e^{(2k-1) z} \right) ,
\end{equation}
since $2k > 1$.
After dividing by $\psi_\nu^{[0]}(z)^2$, both terms vanish, for any $C$, and
\begin{equation}
  g_\nu^{[n]} - g_{\nu \rm FV}^{[n]} = {\cal O} \left( e^{-z} \right) .
\end{equation}
For $g_\nu^{\infty [n]}$, we multiply by $\psi_\nu^{[0]}(-z)^2$ instead, which exchanges the two sides.
The constant then gives a term that grows outside the bubble, and it vanishes because $\psi_\nu^\infty$
vanishes at infinity.
Altogether, on each side of the wall,
\begin{equation} \label{eq:approachVac}
  \left( g_\nu - g_\nu^\infty \right)^{[n]} = \left( g_{\nu \rm TV, FV} - g_{\nu \rm TV, FV}^\infty \right)^{[n]}
  + {\cal O} \left( e^{-|z|} \right) ,
\end{equation}
where the first term on the right-hand side is a polynomial in $z$.
This expansion at fixed $z$ treats the orbital term as a series in $\Delta z/r_0$, which converges only
for $|z| < r_0/\Delta$.
The exact integrands of the second line of~\eqref{eq:lnRsym} already vanish exponentially for
$|z| \gg 1$, so the region $|z| \gtrsim r_0/\Delta$ contributes only at order $e^{-r_0/\Delta}$, beyond every power of $\Delta$, and since by~\eqref{eq:approachVac} the coefficients of each order are also exponentially small there, at each order we may integrate over all $z$.

{\bf One integral.}
In the second line of~\eqref{eq:lnRsym}, the two integrals meet at the center of the wall, and each
subtracts a different vacuum.
We now write $F_n^{\rm bounce}$, the term of order $\Delta^n$ in this line, as a single integral that
contains only the bounce, without the vacuum terms.
Without them, however, the integrand does not vanish far from the wall, since by~\eqref{eq:approachVac}
it approaches the vacuum polynomials there, and its integral over all $z$ does not exist.
We therefore integrate it only over a large interval, from $-z_c$ to $z_c$, where $z_c$ lies far from
the wall on both sides.
Adding and subtracting the vacuum terms on the two sides, we get
\begin{equation} \label{eq:zcsplit}
\begin{split}
  \frac12 \int_{-z_c}^{z_c} {\rm d}z \left( g_\nu - g_\nu^\infty \right)^{[n]}
  &= \frac12 \int_{-z_c}^0 {\rm d}z \left( g_{\nu \rm TV} - g_{\nu \rm TV}^\infty \right)^{[n]}
  + \frac12 \int_0^{z_c} {\rm d}z \left( g_{\nu \rm FV} - g_{\nu \rm FV}^\infty \right)^{[n]}
  \\
  & \quad + \frac12 \int_{-z_c}^0 {\rm d}z \left[ \left( g_\nu - g_\nu^\infty \right)
  - \left( g_{\nu \rm TV} - g_{\nu \rm TV}^\infty \right) \right]^{[n]}
  \\
  & \quad + \frac12 \int_0^{z_c} {\rm d}z \left[ \left( g_\nu - g_\nu^\infty \right)
  - \left( g_{\nu \rm FV} - g_{\nu \rm FV}^\infty \right) \right]^{[n]} .
\end{split}
\end{equation}
In the first line, the vacuum terms are polynomials in $z$, so their integrals from $z = 0$ are
polynomials in $z_c$ without a constant term.
In the last two lines, the integrands vanish exponentially by~\eqref{eq:approachVac}, so up to
exponentially small terms in $z_c$, these lines are the second line of~\eqref{eq:lnRsym} at order
$\Delta^n$, which does not depend on $z_c$.
So for large $z_c$, the left-hand side of~\eqref{eq:zcsplit} is a polynomial in $z_c$, and its
constant term is $F_n^{\rm bounce}$,
\begin{equation} \label{eq:Fnbounce}
  F_n^{\rm bounce} = \left[ \frac12 \int_{-z_c}^{z_c} {\rm d}z \left( g_\nu - g_\nu^\infty \right)^{[n]}
  \right]_{z_c^0} ,
\end{equation}
where $[\dots]_{z_c^0}$ denotes this constant term.\footnote{
For example, $\int_{-z_c}^{z_c} t^2 \, {\rm d}z = 2 z_c - 4$, up to exponentially small terms, with the
constant term $-4$.
In general, the constant term of $\int_{-z_c}^{z_c} t^n z^m {\rm d}z$ is
$\int_{-\infty}^{\infty} \left[ t^n - ({\rm sign} \, z)^n \right] z^m {\rm d}z$.}
So $z_c$ only serves to separate the terms that grow with the interval, and it drops out.
In the same way, when we integrate a derivative from $-z_c$ to $z_c$, the function whose derivative we integrate approaches, in all cases below, a polynomial in $z$ on each side of the wall, and the constant term of the boundary terms is the
difference of the values of the two polynomials at $z = 0$.
In this form, $F_n^{\rm bounce}$ contains only the bounce, on an interval that does not change under
$z \to -z$.

{\bf Reflection and odd orders.}
Under $(z, \Delta) \to (-z, -\Delta)$ at fixed $y$, we have $\nu \to -\nu$ and $r \to -r$, and the bounce
changes sign, by~\eqref{eq:bounceReflection}.
We now show that this exchanges $g_\nu$ and $g_\nu^\infty$, which makes the odd orders
of~\eqref{eq:Fnbounce} vanish.
In the right-hand side of~\eqref{geq}, $\nu^2$ does not change, $\bar\rho = z + r$ only changes sign,
and $\bar V^{(2)} = \frac12 (3 \varphi^2 - 1)$ does not change.
The left-hand side does not change either if we replace $g_\nu(z)$ by $- g_\nu(-z)$, since
\begin{equation}
  \frac{{\rm d}}{{\rm d}z} \left( - g_\nu(-z) \right) + \left( - g_\nu(-z) \right)^2
  = \left( g_\nu' + g_\nu^2 \right) (-z) \, .
\end{equation}
So if $g_\nu$ solves~\eqref{geq}, then $- g_\nu(-z)$, taken at $-\Delta$, solves it as well.
At order $\Delta^n$, this means that the functions $- (-1)^n g_\nu^{[n]}(-z)$ solve the same
equations~\eqref{eq:geqn} as $g_\nu^{[n]}(z)$.
At $n = 0$, $- g_\nu^{[0]}(-z)$ is $g_\nu^{\infty [0]}$, by~\eqref{eq:ginf0}.
At $n \geq 1$, if the lower orders agree, $- (-1)^n g_\nu^{[n]}(-z)$ and $g_\nu^{\infty [n]}$ solve the
same linear equation~\eqref{eq:geqlin}, with $g_\nu^{\infty [0]}$ in place of $g_\nu^{[0]}$.
By~\eqref{eq:psi2rule}, two such solutions differ by a constant divided by $\psi_\nu^{[0]}(-z)^2$, which
grows as $e^{2kz}$ outside the bubble.
Both approach a polynomial in $z$ there, $g_\nu^{\infty [n]}$ by~\eqref{eq:approachVac}, and
$- (-1)^n g_\nu^{[n]}(-z)$ because $g_\nu^{[n]}$ approaches a polynomial inside the bubble, so the
constant vanishes.
By induction, we therefore have
\begin{equation} \label{eq:greflect}
  g_\nu^{\infty [n]}(z) = - (-1)^n \, g_\nu^{[n]}(-z) \, .
\end{equation}

For odd $n$, \eqref{eq:greflect} gives $(g_\nu - g_\nu^\infty)^{[n]}(z) = g_\nu^{[n]}(z) - g_\nu^{[n]}(-z)$.
This is odd in $z$, so its integral in~\eqref{eq:Fnbounce} vanishes, and $F_n^{\rm bounce} = 0$.
Together with $F_n^{\rm vac} = 0$, we find
\begin{equation} \label{eq:FoddZero}
  F_{2n+1} = 0 \, ,
\end{equation}
for all $n$ and in any $D$.
For even $n$, \eqref{eq:greflect} gives $(g_\nu - g_\nu^\infty)^{[n]}(z) = g_\nu^{[n]}(z) + g_\nu^{[n]}(-z)$,
and~\eqref{eq:Fnbounce} becomes
\begin{equation} \label{eq:Fneven}
  F_n^{\rm bounce} = \left[ \int_{-z_c}^{z_c} {\rm d}z \, g_\nu^{[n]} \right]_{z_c^0} .
\end{equation}
This is the form we use for the even orders.
In the calculations below, we keep only the constant terms in $z_c$, and write integrals from $-z_c$ to
$z_c$ without the bracket.

{\bf Leading order.}
We now compute the even orders $F_0$ and $F_2$.
At $n = 0$, the integral in~\eqref{eq:Fneven} is $\ln \psi_\nu^{[0]}$ between $-z_c$ and $z_c$.
By~\eqref{eq:psinu0}, this is $2 k z_c$ plus the logarithm of the polynomial between $t = -1$ and
$t = 1$, up to exponentially small terms, so
\begin{equation} \label{extInt0}
  F_0^{\rm bounce} = \ln \left( 4k^2 - 1 - 6kt + 3t^2 \right) \Big|_{t = -1}^{t = 1}
  = \ln \frac{4k^2 - 6k + 2}{4k^2 + 6k + 2}
  = \ln \frac{(k-1)(2k-1)}{(k+1)(2k+1)} \, ,
\end{equation}
and together with $F_0^{\rm vac}$ in~\eqref{eq:Fnin}, this gives the leading order
\begin{equation}
  F_0 = 3 r_0 (k - y) + \ln \frac{(k-1)(2k-1)}{(k+1)(2k+1)} \, ,
\end{equation}
which is~\eqref{eq:F0}.

{\bf Second order.} \label{app:firstandsecond}
At second order, we integrate $g_\nu^{[2]}$ in~\eqref{eq:Fneven} without solving for it.
With the product of the two leading-order solutions, we write the integral through the right-hand side
of the equation for $g_\nu^{[2]}$.
This leaves one integral with the second-order bounce $\varphi_2$ and one with $(g_\nu^{[1]})^2$, which we
evaluate in turn.
We first collect the equations we need.
At the first two orders, \eqref{geq} gives
\begin{equation} \label{gndiff}
\begin{split}
  g_\nu^{[1] \prime} + 2 g_\nu^{[0]} g_\nu^{[1]} &= - 3t - \frac{2 y^2}{r_0} \, z \, ,
  \\
  g_\nu^{[2] \prime} + 2 g_\nu^{[0]} g_\nu^{[2]} &= 3 t \varphi_2 + \frac32 + \frac{3 y^2}{r_0^2} \, z^2
  - \frac{2 y^2 r_2}{r_0} - \frac{1}{4 r_0^2} - \left( g_\nu^{[1]} \right)^2 \, ,
\end{split}
\end{equation}
and in the vacua the same equations hold with $g_{\nu \rm TV, FV}^{[0]} = k$ in place of $g_\nu^{[0]}$,
and with the right-hand sides of~\eqref{eq:geqvac}.
There, the solutions are polynomials in $z$, by~\eqref{eq:psi2rule} with $e^{kz}$.
At first order, the right-hand side is $\pm 3 - 2 y^2 z/r_0$, and comparing the powers of $z$ in
$g_{\nu \rm TV, FV}^{[1] \prime} + 2k g_{\nu \rm TV, FV}^{[1]}$ fixes first the coefficient of $z$, $-y^2/(k r_0)$, and then the constant,
$(\pm 3 + y^2/(k r_0))/(2k)$.
At second order, the terms of order $\Delta^2$ in~\eqref{eq:geqvac} are the same in the two vacua, so
the difference $g_{\nu \rm TV}^{[2]} - g_{\nu \rm FV}^{[2]}$ obeys the same equation with the right-hand
side
\begin{equation}
  - \left( g_{\nu \rm TV}^{[1]} - g_{\nu \rm FV}^{[1]} \right) \left( g_{\nu \rm TV}^{[1]} + g_{\nu \rm FV}^{[1]} \right)
  = - \frac{3 y^2}{k^3 r_0} \left( 1 - 2 k z \right) ,
\end{equation}
and comparing the powers of $z$ in the same way gives
\begin{equation} \label{g1TVFV}
  g_{\nu \rm TV, FV}^{[1]} = \pm \frac{3}{2k} + \frac{y^2}{2 k^2 r_0} \left( 1 - 2 k z \right) , \qquad
  g_{\nu \rm TV}^{[2]} - g_{\nu \rm FV}^{[2]} = \frac{3 y^2}{k^4 r_0} \left( k z - 1 \right) ,
\end{equation}
with the upper sign in the true vacuum.

We now turn to the product of the two leading-order solutions, $\psi_\nu^{[0]}(z) \psi_\nu^{[0]}(-z)$.
Unlike the logarithmic derivative, the product depends on the constant factor that we left open
in~\eqref{eq:psinu0}, so we fix this factor first.
At leading order, the constant combination~\eqref{eq:constRR} of the two solutions is
\begin{equation}
  \psi_\nu^{[0] \prime}(z) \, \psi_\nu^{[0]}(-z) + \psi_\nu^{[0]}(z) \, \psi_\nu^{[0] \prime}(-z) \, ,
\end{equation}
where $\psi_\nu^{[0] \prime}(-z)$ is the derivative evaluated at $-z$.
For $\psi_\nu^{[0]} = e^{kz} (4k^2 - 1 - 6kt + 3t^2)$, far outside the bubble both terms approach $k$ times
the product of the values of the polynomial at $t = 1$ and $t = -1$, so the combination is
\begin{equation}
  2k \left( 4k^2 - 6k + 2 \right) \left( 4k^2 + 6k + 2 \right) = 8 k \left( 4k^2 - 1 \right) y^2 \, .
\end{equation}
We now fix the normalization in~\eqref{eq:psinu0} by dividing by the square root of this constant,
\begin{equation} \label{eq:psinu0norm}
  \psi_\nu^{[0]}(z) = \frac{e^{kz} \left( 4k^2 - 1 - 6k t + 3 t^2 \right)}{\sqrt{8 k (4k^2 - 1) \, y^2}} \, ,
\end{equation}
so that
\begin{equation} \label{eq:constcomb}
  \psi_\nu^{[0] \prime}(z) \, \psi_\nu^{[0]}(-z) + \psi_\nu^{[0]}(z) \, \psi_\nu^{[0] \prime}(-z) = 1 \, .
\end{equation}
Multiplying out the two polynomials, and splitting the result by its poles in $k$, the product of the two
solutions is
\begin{equation} \label{Gdef}
  \psi_\nu^{[0]}(z) \, \psi_\nu^{[0]}(-z)
  = \frac{1}{2k} + \frac{3 \left( 1 - t^2 \right)^2}{8 k \left( k^2 - 1 \right)}
  + \frac{3 \, t^2 \left( 1 - t^2 \right)}{2 k \left( 4k^2 - 1 \right)} \, .
\end{equation}
It is even in $z$ and goes to $1/(2k)$ on both sides of the wall.
Its second term contains the square of the translational zero mode, $\varphi_0' = (1 - t^2)/2$, and has
a pole at $k = 1$, that is, at $y = 0$.
By~\eqref{eq:constRR}, the combination~\eqref{eq:constcomb} is also equal to
$\psi_\nu^{[0]}(z) \psi_\nu^{[0]}(-z) \, (g_\nu^{[0]} - g_\nu^{\infty [0]})$, so the derivative of the
product is
\begin{equation}
  \left( \psi_\nu^{[0]}(z) \, \psi_\nu^{[0]}(-z) \right)'
  = \psi_\nu^{[0]}(z) \, \psi_\nu^{[0]}(-z) \left( g_\nu^{[0]} + g_\nu^{\infty [0]} \right)
  = 2 g_\nu^{[0]} \, \psi_\nu^{[0]}(z) \, \psi_\nu^{[0]}(-z) - 1 \, .
\end{equation}
This gives, for any function $f$,
\begin{equation}
  \frac{{\rm d}}{{\rm d}z} \left( \psi_\nu^{[0]}(z) \, \psi_\nu^{[0]}(-z) \, f \right)
  = - f + \psi_\nu^{[0]}(z) \, \psi_\nu^{[0]}(-z) \left( f' + 2 g_\nu^{[0]} f \right) .
\end{equation}
We take $f = g_\nu^{[2]}$ and integrate,
\begin{equation} \label{mastereq}
  \int_{-z_c}^{z_c} {\rm d}z \, g_\nu^{[2]}
  = - \psi_\nu^{[0]}(z) \, \psi_\nu^{[0]}(-z) \, g_\nu^{[2]} \Big|_{-z_c}^{z_c}
  + \int_{-z_c}^{z_c} {\rm d}z \, \psi_\nu^{[0]}(z) \, \psi_\nu^{[0]}(-z)
  \left( g_\nu^{[2] \prime} + 2 g_\nu^{[0]} g_\nu^{[2]} \right) ,
\end{equation}
where the last bracket is given by~\eqref{gndiff}.
At $z = \pm z_c$, up to exponentially small terms, the product is $1/(2k)$, and $g_\nu^{[2]}$ is equal to
the vacuum polynomials $g_{\nu \rm FV}^{[2]}(z_c)$ and $g_{\nu \rm TV}^{[2]}(-z_c)$, respectively.
The part of the boundary term that does not depend on $z_c$ comes from their constant terms, and
by~\eqref{g1TVFV} it is
\begin{equation}
  \frac{g_{\nu \rm TV}^{[2]}(0) - g_{\nu \rm FV}^{[2]}(0)}{2k} = - \frac{3 y^2}{2 k^5 r_0} \, .
\end{equation}
Altogether,
\begin{equation} \label{J2parts}
\begin{split}
  F_2^{\rm bounce} &= - \frac{3 y^2}{2 k^5 r_0}
  + \int_{-z_c}^{z_c} {\rm d}z \, \psi_\nu^{[0]}(z) \, \psi_\nu^{[0]}(-z)
  \left( 3 t \varphi_2 + \frac32 + \frac{3 y^2}{r_0^2} \, z^2 - \frac{2 y^2 r_2}{r_0} - \frac{1}{4 r_0^2} \right)
  \\
  & \quad - \int_{-z_c}^{z_c} {\rm d}z \, \psi_\nu^{[0]}(z) \, \psi_\nu^{[0]}(-z) \left( g_\nu^{[1]} \right)^2 .
\end{split}
\end{equation}
We evaluate the integral in the first line, and then the integral in the second line.

In the first line, the second-order bounce $\varphi_2$ enters, but we do not need its explicit form
in~\eqref{eq:phi012}.
By~\eqref{eq:phinEq} and~\eqref{eq:QnDef}, it obeys
\begin{equation}
  - \varphi_2'' + \frac12 \left( 3 t^2 - 1 \right) \varphi_2 = Q_2 \, , \qquad
  Q_2 = - \frac32 \, t - \frac{3}{2 r_0} \, z \left( 1 - t^2 \right) .
\end{equation}
We look for a function $\tilde \varphi_2$ that obeys the same equation with
$3t \psi_\nu^{[0]}(z) \psi_\nu^{[0]}(-z)$ on the right-hand side.
A combination of $t$, $t^3$ and $z (1 - t^2)$ works, and comparing the coefficients gives
\begin{equation} \label{phitilde}
  \tilde \varphi_2 = \frac{3 \left( 8k^4 - 10k^2 + 5 \right) t - 9 t^3}{4 k (4k^2 - 1) \, y^2}
  + \frac{3 \left( 2k^2 + 1 \right)}{2 k \left( 4k^2 - 1 \right)} \, z \left( 1 - t^2 \right) .
\end{equation}
Integrating by parts twice, we can replace $3 t \psi_\nu^{[0]}(z) \psi_\nu^{[0]}(-z) \varphi_2$ by
$\tilde \varphi_2 Q_2$ in the integral, since the boundary terms contain $\varphi_2'$ or
$\tilde \varphi_2'$, which vanish away from the wall.
The integrand then becomes a polynomial in $t$ and $z$, and the integral in the first line
of~\eqref{J2parts} is elementary,\footnote{
The integrals of polynomials in $t$ and $z$ in this appendix give, after integrations by parts,
rational numbers and $\pi^2$, for example $\int (1-t^2) \, {\rm d}z = 4$ and
$\int (1-t^2) \, z^2 {\rm d}z = 4 \pi^2/3$.}
\begin{equation} \label{IWresult}
\begin{split}
  & \frac{9 (2k^2 - 1)}{k (4k^2 - 1)}
  - \frac{1}{r_0} \left[ \frac{3 (8k^4 - 22k^2 + 17)}{2k y^2 (4k^2 - 1)}
  + \frac{2 \pi^2 (2k^2 + 1)}{k (4k^2 - 1)} + \frac{6 (2k^2 - 1) \, r_2}{k (4k^2 - 1)} \right]
  \\
  & + \frac{1}{r_0^2} \left[ \frac{3 \pi^2 (2k^2 - 1)}{k (4k^2 - 1)}
  - \frac{3 (26k^2 - 25)}{4 k y^2 (4k^2 - 1)} \right] .
\end{split}
\end{equation}

The integral in the second line of~\eqref{J2parts} needs $g_\nu^{[1]}$.
By~\eqref{eq:psi2rule}, the first equation in~\eqref{gndiff} gives
\begin{equation} \label{eq:g1int}
  \left( \psi_\nu^{[0]}(z)^2 \, g_\nu^{[1]} \right)'
  = \psi_\nu^{[0]}(z)^2 \left( - 3t - \frac{2 y^2}{r_0} \, z \right) ,
\end{equation}
where $\psi_\nu^{[0]}(z)^2 g_\nu^{[1]}$ vanishes inside the bubble.
The right-hand side is $e^{2kz}$ times a polynomial in $t$ and $z$, and we write it as a derivative, as
far as this is possible.
For powers of $t$, we have
\begin{equation} \label{eq:dpoly}
  \frac{{\rm d}}{{\rm d}z} \left( e^{2kz} t^j \right)
  = e^{2kz} \left( - \frac{j}{2} \, t^{j+1} + 2k \, t^j + \frac{j}{2} \, t^{j-1} \right) .
\end{equation}
Consider first the term with $-3t$ in~\eqref{eq:g1int}, which is $e^{2kz}$ times a polynomial of degree
five in $t$.
We look for $e^{2kz}$ times a polynomial $p$ of degree four whose derivative reproduces it, and compare
the coefficients of $t^5, t^4, \dots, t^0$ on the two sides.
Starting from $t^5$, each comparison fixes one coefficient of $p$, from the highest one down: $t^5$
fixes the coefficient of $t^4$ in $p$, then $t^4$ that of $t^3$, $t^3$ that of $t^2$, and $t^2$ that of
$t$.
The comparison of $t^1$ is then an extra condition, because $t^1$ comes only from the terms with $t$
and $t^2$ in $p$, whose coefficients are already fixed.
In general, it is not satisfied, and a remainder proportional to $e^{2kz} t$ is left.
Finally, $t^0$ fixes the constant term of $p$.
Since $(1 - t)/2 = 1/(1 + e^z)$, the remainder can be written as
\begin{equation} \label{eq:tremainder}
  e^{2kz} t = \frac{{\rm d}}{{\rm d}z} \left( \frac{e^{2kz}}{2k} \right) - 2 \, \frac{e^{2kz}}{1 + e^z} \, .
\end{equation}
For the term with $z$, we first find a polynomial $q$ of degree three such that
\begin{equation}
  e^{2kz} \left( 4k^2 - 1 - 6kt + 3t^2 \right)^2 = \frac{{\rm d}}{{\rm d}z} \left( e^{2kz} q \right) ,
\end{equation}
in the same way, and this time the extra condition on $t^1$ is satisfied.
We then integrate by parts once,
\begin{equation}
  z \, e^{2kz} \left( 4k^2 - 1 - 6kt + 3t^2 \right)^2
  = \frac{{\rm d}}{{\rm d}z} \left( z \, e^{2kz} q \right) - e^{2kz} q \, ,
\end{equation}
and treat the last term like the term with $-3t$, with $p$ of degree two, which gives a second remainder
proportional to $e^{2kz} t$.
Collecting the derivatives, and writing the two remainders with~\eqref{eq:tremainder}, we find
\begin{equation} \label{eq:decomp}
  \psi_\nu^{[0]}(z)^2 \left( - 3t - \frac{2 y^2}{r_0} \, z \right)
  = \frac{{\rm d}}{{\rm d}z} \left( e^{2kz} L \right)
  + \frac{3 \left( 4 (r_0 - 1) k^2 + 2 - r_0 \right)}{r_0 k (4k^2 - 1)} \, \frac{e^{2kz}}{1 + e^z} \, ,
\end{equation}
where $L$ is the polynomial
\begin{equation} \label{eq:Lpoly}
\begin{split}
  8k (4k^2 - 1) \, y^2 \, L &= - \frac{3}{2k} \big[ 16k^4 - 20k^2 - 9k + 4 + 36k^2 t
  - 6k \left( 8k^2 + 1 \right) t^2
  \\
  & \qquad \qquad + 36k^2 t^3 - 9k t^4 \big]
  \\
  & \quad + \frac{2 y^2}{r_0 k^2} \Big[ 4k^4 + 12k^3 + 7k^2 - 6k + 1 - 24k^3 t + 6k^2 t^2
  \\
  & \qquad \quad - 2kz \left( 4k^4 + k^2 + 1 - 3k \left( 4k^2 + 1 \right) t + 12k^2 t^2
  - 3k t^3 \right) \Big] .
\end{split}
\end{equation}
The coefficient of the last term in~\eqref{eq:decomp} is $-2$ times the total remainder of $e^{2kz} t$,
and its square multiplies $\psi'(2k)$ in~\eqref{eq:F2psi}.
One can check~\eqref{eq:decomp} by taking the derivative, with $t' = (1 - t^2)/2$.
Integrating~\eqref{eq:g1int}, we obtain $g_\nu^{[1]}$ in closed form,
\begin{equation} \label{g1closed}
  \psi_\nu^{[0]}(z)^2 \, g_\nu^{[1]} = e^{2kz} L
  + \frac{3 \left( 4 (r_0 - 1) k^2 + 2 - r_0 \right)}{r_0 k (4k^2 - 1)}
  \int_{-\infty}^z {\rm d}z' \, \frac{e^{2kz'}}{1 + e^{z'}} \, .
\end{equation}
The last integral is a hypergeometric function, which we do not need explicitly.

To integrate $(g_\nu^{[1]})^2$, we use that the combination~\eqref{eq:constcomb} is equal to one, so that
\begin{equation}
  \frac{{\rm d}}{{\rm d}z} \, \frac{\psi_\nu^{[0]}(-z)}{\psi_\nu^{[0]}(z)} = - \frac{1}{\psi_\nu^{[0]}(z)^2}
  \, , \qquad
  \frac{\psi_\nu^{[0]}(z) \, \psi_\nu^{[0]}(-z)}{\psi_\nu^{[0]}(z)^4}
  = - \frac12 \, \frac{{\rm d}}{{\rm d}z} \frac{\psi_\nu^{[0]}(-z)^2}{\psi_\nu^{[0]}(z)^2} \, .
\end{equation}
In the second line of~\eqref{J2parts}, we write the factor in front of $(g_\nu^{[1]})^2$ as this derivative
times $\psi_\nu^{[0]}(z)^4$, integrate by parts, and use~\eqref{eq:g1int},
\begin{equation} \label{Kibp}
\begin{split}
  \int_{-z_c}^{z_c} {\rm d}z \, \psi_\nu^{[0]}(z) \, \psi_\nu^{[0]}(-z) \left( g_\nu^{[1]} \right)^2
  &= \int_{-z_c}^{z_c} {\rm d}z \, \psi_\nu^{[0]}(-z)^2 \left( - 3t - \frac{2 y^2}{r_0} \, z \right)
  \psi_\nu^{[0]}(z)^2 \, g_\nu^{[1]}
  \\
  & \quad - \frac12 \left( \psi_\nu^{[0]}(z) \, \psi_\nu^{[0]}(-z) \, g_\nu^{[1]} \right)^2
  \Big|_{-z_c}^{z_c} \, .
\end{split}
\end{equation}
In the integral on the right-hand side, the last factor is~\eqref{g1closed}, which has two terms.
In the term with $e^{2kz} L$, we keep the first factor, $\psi_\nu^{[0]}(-z)^2 (-3t - 2y^2 z/r_0)$, as it
is, which gives the second line of~\eqref{Kdouble} below.
In the term with the integral of $e^{2kz'}/(1 + e^{z'})$, we write the first factor
with~\eqref{eq:decomp} at $-z$, since $-3t - 2y^2 z/r_0$ is odd in $z$,
\begin{equation}
  \psi_\nu^{[0]}(-z)^2 \left( - 3t - \frac{2 y^2}{r_0} \, z \right)
  = \frac{{\rm d}}{{\rm d}z} \left( e^{-2kz} L(-z) \right)
  - \frac{3 \left( 4 (r_0 - 1) k^2 + 2 - r_0 \right)}{r_0 k (4k^2 - 1)} \, \frac{e^{-2kz}}{1 + e^{-z}} \, ,
\end{equation}
where $L(-z)$ is $L$ with $z \to -z$, and therefore $t \to -t$.
We integrate the term with the derivative by parts once more, which gives the third line
of~\eqref{Kdouble}.
Its boundary term at $z = -z_c$ contains the integral of $e^{2kz'}/(1 + e^{z'})$ up to $-z_c$, which is
$e^{-2k z_c}/(2k)$ up to exponentially small terms.
The last term gives the fourth line.
Up to terms that vanish for $z_c \to \infty$, we get
\begin{equation} \label{Kdouble}
\begin{split}
  & \int_{-z_c}^{z_c} {\rm d}z \, \psi_\nu^{[0]}(-z)^2 \left( - 3t - \frac{2 y^2}{r_0} \, z \right)
  \psi_\nu^{[0]}(z)^2 \, g_\nu^{[1]}
  \\
  & \quad = \int_{-z_c}^{z_c} {\rm d}z \, \frac{(4k^2 - 1 + 6kt + 3t^2)^2}{8k (4k^2 - 1) \, y^2}
  \left( - 3t - \frac{2 y^2}{r_0} \, z \right) L
  \\
  & \quad - \frac{3 \left( 4 (r_0 - 1) k^2 + 2 - r_0 \right)}{2 r_0 k (4k^2 - 1)}
  \left[ \int_{-z_c}^{z_c} {\rm d}z \, (1 - t) \, L(-z) + \frac{1}{k} \, L \Big|_{z = z_c} \right]
  \\
  & \quad - \left( \frac{3 \left( 4 (r_0 - 1) k^2 + 2 - r_0 \right)}{r_0 k (4k^2 - 1)} \right)^2
  \int_{-\infty}^\infty {\rm d}z \int_{-\infty}^z {\rm d}z' \,
  \frac{e^{-2k(z - z')}}{\left( 1 + e^{-z} \right) \left( 1 + e^{z'} \right)} \, .
\end{split}
\end{equation}
The last term is the only double integral, and it comes from the last terms of~\eqref{eq:decomp}
and of its reflection.
With $z' = z + \ln w$, it is
\begin{equation} \label{eq:psiprime}
\begin{split}
  \int_0^1 {\rm d}w \, w^{2k - 1} \int_{-\infty}^\infty {\rm d}z \, \frac{e^z}{(1 + e^z)(1 + w e^z)}
  &= \int_0^1 {\rm d}w \, w^{2k - 1} \, \frac{- \ln w}{1 - w}
  \\
  &= \sum_{j \geq 0} \frac{1}{(2k + j)^2} = \psi'(2k) \, ,
\end{split}
\end{equation}
so that the last line of~\eqref{Kdouble} is $-F_2^\psi$ of~\eqref{eq:F2psi}.
This is the origin of the derivative of the digamma function in $F_2$.

All the other terms in~\eqref{Kibp} and~\eqref{Kdouble} are polynomials in $t$ and $z$, or their
integrals, and we only need their parts that do not depend on $z_c$.
There are three of them.
The integrals in the second and third lines of~\eqref{Kdouble} give
\begin{equation} \label{Kpiece1}
\begin{split}
  & \frac{27 (4k - 3)}{4 k^2 y^2 (4k^2 - 1)}
  + \frac{1}{r_0} \left[ \frac{9 (k - 1)(2k + 3)(8k^2 + 4k - 1)}{4 k^3 (k + 1)(2k - 1)(2k + 1)^2}
  - \frac{\pi^2 y^2}{2 k^3} \right]
  \\
  & + \frac{1}{r_0^2} \left[ \frac{\pi^2 \left( 24k^6 - 30k^4 + 13k^2 - 1 \right)}{k^3 (4k^2 - 1)^2}
  - \frac{3 \left( 14k^3 + k^2 - 4k + 1 \right)}{k^3 (2k - 1)(2k + 1)^2} \right] .
\end{split}
\end{equation}
In the term with $L$ at $z = z_c$, the part independent of $z_c$ is $L$ at $t = 1$ and $z = 0$,
\begin{equation}
  L \big|_{t = 1, \, z = 0} = \frac{(k - 1)(2k - 1)(y^2 - 3 k r_0)}{4 k^3 r_0 (k + 1)(2k + 1)} \, .
\end{equation}
In the boundary term of~\eqref{Kibp}, the product is $1/(2k)$ and $g_\nu^{[1]}$ is equal
to~\eqref{g1TVFV} at $z = \pm z_c$.
Its part independent of $z_c$ comes from the constant terms of~\eqref{g1TVFV}, and is
\begin{equation}
  - \frac{1}{8 k^2} \left[ \left( \frac{y^2}{2 k^2 r_0} - \frac{3}{2k} \right)^2
  - \left( \frac{y^2}{2 k^2 r_0} + \frac{3}{2k} \right)^2 \right]
  = \frac{3 y^2}{8 k^5 r_0} \, .
\end{equation}
Adding the three parts and the double integral, the integral in the second line of~\eqref{J2parts},
without its minus sign, is
\begin{equation} \label{Kresult}
\begin{split}
  & \frac{9 \left( 4k^4 + 12k^3 - 5k^2 - 6k + 1 \right)}{8 k^4 y^2 (4k^2 - 1)}
  + \frac{1}{r_0} \left[ \frac{9 (k - 1)(4k^2 + 2k - 1)}{2 k^4 (4k^2 - 1)}
  - \frac{\pi^2 y^2}{2 k^3} \right] - F_2^\psi
  \\
  & + \frac{1}{r_0^2} \left[ \frac{\pi^2 \left( 24k^6 - 30k^4 + 13k^2 - 1 \right)}{k^3 (4k^2 - 1)^2}
  - \frac{3 \left( 52k^5 + 14k^4 - 22k^3 + k^2 + 4k - 1 \right)}{4 k^5 (2k - 1)(2k + 1)^2} \right] .
\end{split}
\end{equation}

Inserting~\eqref{IWresult} and~\eqref{Kresult} into~\eqref{J2parts}, adding $F_2^{\rm vac}$
of~\eqref{eq:Fnin}, and using $r_2$ of~\eqref{eq:r0r2} and $\nu_1 = D/2 = (3 r_0 + 1)/2$, we obtain the
second order,
\begin{equation} \label{eq:F2app}
  F_2 = \frac{51}{2} \, r_0 \left( k - y \right) + F_2^{\rm rat} + F_2^\psi \, ,
\end{equation}
with the rational part
\begin{equation} \label{eq:F2ratapp}
\begin{split}
  r_0^2 \, F_2^{\rm rat} &= - \frac{\nu_1^2 \, k}{k^2 - 1}
  + \frac{3 \left( 87 - 138 r_0 + 95 r_0^2 - 28 r_0^3 \right)}{4k}
  + \frac{9 (r_0 - 2)}{k^2}
  \\
  & \quad - \frac{9 \left( (r_0 - 2)^3 - 2 \right)}{8k^3}
  - \frac{9 (r_0 - 2)^2}{8k^4} - \frac{3 (r_0 - 2)}{8k^5}
  \\
  & \quad - \frac{2 \left( 69 r_0^2 - 156 r_0 + 118 \right) k + 36 r_0 - 81}{4k^2 - 1}
  - \frac{9}{(2k + 1)^2}
  \\
  & \quad - \frac{\pi^2}{2} \left( \frac{r_0 - 2}{k^3} + \frac{(2 r_0 - 1)(3 r_0 - 8)}{k}
  + 24 k \left( \frac{2 r_0 - 1}{4k^2 - 1} + \frac{1}{(4k^2 - 1)^2} \right) \right) ,
\end{split}
\end{equation}
and the part with the derivative of the digamma function
\begin{equation}
  F_2^\psi = \left( \frac{3 \left( 4 (r_0 - 1) k^2 + 2 - r_0 \right)}{r_0 k \left( 4k^2 - 1 \right)} \right)^2
  \psi'(2k) \, .
\end{equation}
This is $F_2$ of~\eqref{eq:F2}, \eqref{eq:F2rat} and~\eqref{eq:F2psi}.
Its pole at $y = 0$, from the first term of $F_2^{\rm rat}$, agrees with the one that the zero modes
require, see App.~\ref{app:HigherOrders}.

\section{Higher orders} \label{app:HigherOrders}

In App.~\ref{app:RnuCalc}, we showed that all the odd orders in~\eqref{eq:DefLnRnuFn} vanish.
In this appendix, we show that all orders have the form~\eqref{eq:largeyFn} at high multipoles, and that
the even orders have the form~\eqref{eq:F2ny0} at low multipoles.
We do not need to solve for the higher orders.
At high multipoles, we use the form~\eqref{eq:lnRsym} of $\ln R_\nu$ and the fact that the fluctuation
equation contains $k$ only through $k^2$.
At low multipoles, we write $R_\nu$ as a product and use the translational zero mode.

{\bf High multipoles.}
At large $y$, every $F_n$ contains only odd powers of $1/y$, starting with $1/y$, as
in~\eqref{eq:largeyFn}.
We show this for the two lines of~\eqref{eq:lnRsym} separately.

For the first line, we use~\eqref{eq:BesselUV} with~\eqref{eq:vacInt}.
At large $y$,
\begin{equation}
  \sqrt{k^2 + \alpha} = \sqrt{y^2 + 1 + \alpha}
  = y + \frac{1 + \alpha}{2y} - \frac{(1 + \alpha)^2}{8 y^3} + \dots \, ,
\end{equation}
where all the terms after the first one contain odd powers of $1/y$.
In~\eqref{eq:vacInt}, the first term gives
\begin{equation}
  \frac{r_0 y}{2 \Delta} \ln \frac{1 + \alpha_{\rm TV}}{1 + \alpha_{\rm FV}}
  = \frac{r_0 y}{2 \Delta} \ln \frac{m_{\rm TV}^2}{m_{\rm FV}^2} = \nu \ln \frac{m_{\rm TV}}{m_{\rm FV}} \, ,
\end{equation}
by~\eqref{eq:alphaTVFV}, which cancels the first term of~\eqref{eq:BesselUV}, and the other terms give
odd powers of $1/y$, starting with $1/y$.
The logarithm in~\eqref{eq:BesselUV} is odd in $1/\nu = \Delta/(r_0 y)$, as we saw in
App.~\ref{app:RnuCalc}, and its coefficients are polynomials in
$y/\sqrt{k^2 + \alpha_{\rm TV, FV}} = (1 + (1 + \alpha_{\rm TV, FV})/y^2)^{-1/2}$, which are series in
$1/y^2$.
So the first line contains only odd powers of $1/y$, starting with $1/y$.

For the second line of~\eqref{eq:lnRsym}, we show that its integrands contain only odd powers of $k$,
starting with $1/k$.
We write the right-hand side of~\eqref{geq}, with
$\nu^2 = r_0^2 (k^2 - 1)/\Delta^2$, as
\begin{equation} \label{eq:rhsk}
  \frac{\nu^2 - \frac14}{\bar\rho^2} + \bar V^{(2)}
  = \frac{r_0^2}{(\Delta \bar\rho)^2} \, k^2 + \bar V^{(2)} - \frac{r_0^2 + \Delta^2/4}{(\Delta \bar\rho)^2}
  \, , \qquad \Delta \bar\rho = r_0 + \Delta z + \Delta^2 r_2 + \dots \, ,
\end{equation}
so that $k$ enters only through $k^2$.
At large $k$, we insert into~\eqref{geq} a series in $1/k$ that starts at order $k$, and compare the
powers of $k$.
At order $k^2$, the square of the first term must give $r_0^2 k^2/(\Delta \bar\rho)^2$, and for
$\psi_\nu$, which grows toward the outside, the first term is $r_0 k/(\Delta \bar\rho)$.
At order $k$, the derivative of the first term and twice its product with the second term must cancel.
At order $k^0$, the derivative and the square of the second term, and twice the product of the first and
the third term, must add up to the $k$-independent part of~\eqref{eq:rhsk}.
Since
\begin{equation}
  \left( \frac{r_0}{\Delta \bar\rho} \right)' + 2 \, \frac{r_0}{\Delta \bar\rho} \, \frac{1}{2 \bar\rho} = 0
  \, , \qquad
  \left( \frac{1}{2 \bar\rho} \right)' + \left( \frac{1}{2 \bar\rho} \right)^2
  = - \frac{\Delta^2/4}{(\Delta \bar\rho)^2} \, ,
\end{equation}
this gives
\begin{equation} \label{eq:glargek}
  g_\nu = \frac{r_0}{\Delta \bar\rho} \, k + \frac{1}{2 \bar\rho}
  + \frac{\Delta \bar\rho}{2 r_0 k} \left( \bar V^{(2)} - \frac{r_0^2}{(\Delta \bar\rho)^2} \right)
  + {\cal O} \left( \frac{1}{k^2} \right) .
\end{equation}
Since~\eqref{eq:rhsk} contains only $k^2$, the series with $k \to -k$ is also a solution, and it
decays toward the outside, since it starts with $-r_0 k/(\Delta \bar\rho)$.
As in the reflection argument of App.~\ref{app:RnuCalc}, the logarithmic derivatives of two solutions
differ only by a constant divided by the product of the two solutions, by~\eqref{eq:constRR}, which here
grows toward the outside.
So the series with $k \to -k$ is $g_\nu^\infty$, up to terms that are exponentially small at large $k$, and
\begin{equation}
  g_\nu - g_\nu^\infty = \frac{2 r_0}{\Delta \bar\rho} \, k
  + \frac{\Delta \bar\rho}{r_0 k} \left( \bar V^{(2)} - \frac{r_0^2}{(\Delta \bar\rho)^2} \right)
  + {\cal O} \left( \frac{1}{k^3} \right)
\end{equation}
contains only odd powers of $k$.
The same holds in the vacua, with $\bar V^{(2)}_{\rm TV, FV}$ in place of $\bar V^{(2)}$.
The terms of order $k$ and the orbital terms are the same on the bounce and in the vacua, so the
integrands in the second line of~\eqref{eq:lnRsym} are
\begin{equation}
  \frac{\Delta \bar\rho}{r_0 k} \left( \bar V^{(2)} - \bar V^{(2)}_{\rm TV, FV} \right)
  + {\cal O} \left( \frac{1}{k^3} \right) .
\end{equation}
They vanish away from the wall, are odd in $k$, and start at order $1/k$.
For example, at leading order in $\Delta$, the second line of~\eqref{eq:lnRsym} is
\begin{equation}
  \frac12 \int_{-\infty}^\infty {\rm d}z \left( - \frac{3 (1 - t^2)}{2k} \right)
  + {\cal O} \left( \frac{1}{k^3} \right)
  = - \frac{3}{k} + {\cal O} \left( \frac{1}{k^3} \right) ,
\end{equation}
the first term of the expansion of $F_0^{\rm bounce}$ in~\eqref{extInt0}.
Since
\begin{equation}
  \frac{1}{k^{2j + 1}} = \frac{1}{y^{2j + 1}} \left( 1 + \frac{1}{y^2} \right)^{-j - 1/2} ,
\end{equation}
the second line also contains only odd powers of $1/y$, starting with $1/y$.
Hence, at every order,
\begin{equation} \label{eq:largeyResult}
  F_n(y \to \infty) = \sum_{j \geq 0} \frac{f_{-2j-1}^{[n]}}{y^{2j+1}} \, ,
\end{equation}
which is~\eqref{eq:largeyFn}.
Here we expand in $1/k$ before we expand the coefficients in $\Delta$, so we assume that the two
expansions can be exchanged.
The explicit $F_0$ and $F_2$ support this, since their coefficients~\eqref{eq:F0yinf}
and~\eqref{eq:fnlarge} at large $y$ agree with $I_1$ and $I_3$ of~\eqref{eq:I1Delta2}
and~\eqref{eq:I3Delta2}, which come from the large-$\nu$ behavior at fixed $\Delta$.

{\bf Even orders at low multipoles.}
At low multipoles, it is convenient to write $R_\nu$ as a product, in which each solution enters only on
its own side of the wall.
We show that, apart from a factor from the origin, the coefficients of this product are regular functions
of $y^2$ at $y = 0$, and that the factor that depends on the bounce vanishes at the zero mode.
Together, these two properties give the form~\eqref{eq:F2ny0}.
We first derive the product.
We normalize $\psi_\nu$ such that it is equal to $\psi_{\nu \rm TV}$ inside the bubble, which changes it
only by a constant factor that does not enter the logarithmic derivatives.
Since $I_\nu(x) \propto x^\nu$ at small $x$, at the origin
\begin{equation}
  \psi_\nu = \psi_{\nu \rm TV} \simeq \left( \frac{m_{\rm TV}}{m_{\rm FV}} \right)^\nu \psi_{\nu \rm FV} \, .
\end{equation}
Outside the bubble, $\psi_\nu$ is a combination of $\psi_{\nu \rm FV}$ and $\psi_{\nu \rm FV}^\infty$, and
by~\eqref{eq:SppDefdnu}, the coefficient of $\psi_{\nu \rm FV}$ is $(m_{\rm TV}/m_{\rm FV})^\nu R_\nu$.
Since the vacuum combination is equal to one, \eqref{eq:constRR} evaluated outside the bubble gives
\begin{equation} \label{eq:constOut}
  \psi_\nu' \psi_\nu^\infty - \psi_\nu \psi_\nu^{\infty \prime}
  = \left( \frac{m_{\rm TV}}{m_{\rm FV}} \right)^\nu R_\nu \, .
\end{equation}
At the center of the wall, $z = 0$, which we write as the argument $0$ below, the same combination is $\psi_\nu \psi_\nu^\infty (g_\nu - g_\nu^\infty)$,
by~\eqref{eq:constRR}.
The ratios $\psi_\nu/\psi_{\nu \rm TV}$ and $\psi_\nu^\infty/\psi_{\nu \rm FV}^\infty$ go to one inside and
outside the bubble, respectively, and their logarithmic derivatives are $g_\nu - g_{\nu \rm TV}$ and
$g_\nu^\infty - g_{\nu \rm FV}^\infty$, so that
\begin{equation}
\begin{split}
  \psi_\nu(0) &= \psi_{\nu \rm TV}(0) \, \exp \int_{-\infty}^0 {\rm d}z \left( g_\nu - g_{\nu \rm TV} \right) ,
  \\
  \psi_\nu^\infty(0) &= \psi_{\nu \rm FV}^\infty(0) \, \exp \left[ - \int_0^\infty {\rm d}z
  \left( g_\nu^\infty - g_{\nu \rm FV}^\infty \right) \right] .
\end{split}
\end{equation}
At $z = 0$, where $\bar\rho = r$, we have
$\psi_{\nu \rm TV}(0) \, \psi_{\nu \rm FV}^\infty(0) = r \, I_\nu(m_{\rm TV} R_b) \, K_\nu(m_{\rm FV} R_b)$, and
comparing with~\eqref{eq:constOut} gives
\begin{equation} \label{eq:RnuHat}
  R_\nu = \left( \frac{m_{\rm FV}}{m_{\rm TV}} \right)^{\nu}
  r \, I_\nu(m_{\rm TV} R_b) \, K_\nu(m_{\rm FV} R_b) \, R_\nu^{\rm bounce} \, ,
\end{equation}
where
\begin{equation} \label{eq:Rbounce}
  R_\nu^{\rm bounce} = \left( g_\nu - g_\nu^\infty \right) \Big|_{z = 0}
  \exp \left[ \int_{-\infty}^0 {\rm d}z \left( g_\nu - g_{\nu \rm TV} \right)
  - \int_0^\infty {\rm d}z \left( g_\nu^\infty - g_{\nu \rm FV}^\infty \right) \right] .
\end{equation}
The first factor in~\eqref{eq:RnuHat} comes from the origin, the Bessel functions contain only the
vacuum solutions, and $R_\nu^{\rm bounce}$ depends on the bounce, since the integrands
in~\eqref{eq:Rbounce} vanish away from the wall.

The reflection of App.~\ref{app:RnuCalc} simplifies~\eqref{eq:Rbounce} further.
By~\eqref{eq:greflect}, at order $\Delta^n$ the first factor in~\eqref{eq:Rbounce} is
$(1 + (-1)^n) \, g_\nu^{[n]}(0)$.
Far outside the bubble, \eqref{eq:greflect} also relates the vacuum polynomials,
\begin{equation}
  g_{\nu \rm FV}^{\infty [n]}(z) = - (-1)^n g_{\nu \rm TV}^{[n]}(-z) \, ,
\end{equation}
so at order $\Delta^n$ the second integral in~\eqref{eq:Rbounce} is $-(-1)^n$ times the first one.
Hence $R_\nu^{\rm bounce}$ contains only even powers of $\Delta$, and it depends only on $g_\nu$ inside the
bubble,
\begin{equation} \label{eq:Rbounceeven}
  R_\nu^{\rm bounce} = 2 \, g_\nu(0) \, \exp \left[ 2 \int_{-\infty}^0 {\rm d}z
  \left( g_\nu - g_{\nu \rm TV} \right) \right] ,
\end{equation}
where $g_\nu$ and $g_{\nu \rm TV}$ stand for the sums of their even orders.

We first evaluate the product at leading order.
By~\eqref{eq:largeOrder} and~\eqref{eq:vacInt}, the Bessel factor is
\begin{equation}
  r \, I_\nu(m_{\rm TV} R_b) \, K_\nu(m_{\rm FV} R_b) \simeq \frac{e^{3 r_0 k}}{2k} \, ,
\end{equation}
and $(m_{\rm FV}/m_{\rm TV})^\nu \simeq e^{-3 r_0 y}$.
By~\eqref{eq:psinu0},
\begin{equation}
  2 \, g_\nu^{[0]}(0) = \frac{8 k (k^2 - 1)}{4k^2 - 1} \, , \qquad
  \int_{-\infty}^0 {\rm d}z \left( g_\nu^{[0]} - k \right) = \ln \frac{4k^2 - 1}{2 (k + 1)(2k + 1)} \, ,
\end{equation}
where the integral is the logarithm of the polynomial in~\eqref{eq:psinu0} between $t = -1$ and $t = 0$,
and~\eqref{eq:Rbounceeven} gives
\begin{equation} \label{eq:RhatLO}
  R_\nu^{\rm bounce [0]} = 2k \, \frac{(k-1)(2k-1)}{(k+1)(2k+1)} \, ,
\end{equation}
which behaves as $y^2/6$ at small $y$.
Its zero at $y = 0$ comes from the factor $k^2 - 1 = y^2$ in $2 g_\nu^{[0]}(0)$.
At $k = 1$, the solution~\eqref{eq:psinu0} is proportional to $e^z (1 - t)^2 = 1/\cosh^2(z/2)$, which is
even in $z$, so that $g_\nu^{[0]}$ vanishes at $z = 0$.
This is the leading order of the zero mode, which we discuss below.
Together, the three factors give $F_0$ of~\eqref{eq:F0}.

We now show the first property, that apart from $(m_{\rm FV}/m_{\rm TV})^\nu$, the coefficients of the expansion
of~\eqref{eq:RnuHat} at fixed $y$ are regular functions of $y^2$ around $y = 0$.
For the Bessel factor, this follows as for the first line of~\eqref{eq:lnRsym} in App.~\ref{app:RnuCalc}.
By~\eqref{eq:largeOrder}, its prefactor is
\begin{equation}
  \frac{\Delta r}{2 r_0 \left[ \left( k^2 + \alpha_{\rm TV} \right) \left( k^2 + \alpha_{\rm FV} \right) \right]^{1/4}} \, ,
\end{equation}
its exponent is~\eqref{eq:vacInt}, and its series contain the $u_j/\nu^j$.
At every order, these are functions of $k = \sqrt{1 + y^2}$, and so is the logarithm of the Bessel
factor, whose leading term $e^{3 r_0 k}/(2k)$ does not vanish.

For $R_\nu^{\rm bounce}$, it is enough to show that there is no pole at $k = 1$, since
$k = \sqrt{1 + y^2}$ is regular in $y^2$ at $y = 0$.
By~\eqref{eq:Rbounceeven}, we need $g_\nu$ only at $z \leq 0$.
There, the vacuum solutions $g_{\nu \rm TV}^{[n]}$ are polynomials in $z$, found by dividing by $2k$ at
each order, so they have poles at $k = 0$ only.
Multiplying~\eqref{eq:approachTV} by $\psi_\nu^{[0]}(z)^2$, as in~\eqref{eq:psi2rule}, and integrating
from $-\infty$ gives
\begin{equation} \label{eq:gTVint}
\begin{split}
  g_\nu^{[n]}(z) - g_{\nu \rm TV}^{[n]}(z) &= \frac{1}{\psi_\nu^{[0]}(z)^2} \int_{-\infty}^z {\rm d}z' \,
  \psi_\nu^{[0]}(z')^2 \bigg[ \left( \bar V^{(2)} - \bar V^{(2)}_{\rm TV} \right)^{[n]}
  \\
  & \qquad - 2 \left( g_\nu^{[0]} - k \right) g_{\nu \rm TV}^{[n]} - \sum_{m=1}^{n-1} \left( g_\nu^{[m]} g_\nu^{[n-m]}
  - g_{\nu \rm TV}^{[m]} g_{\nu \rm TV}^{[n-m]} \right) \bigg]_{z'} \, ,
\end{split}
\end{equation}
where the last bracket is evaluated at $z'$, and the constant factor of $\psi_\nu^{[0]}$ cancels.
At $z \leq 0$, we have $t \leq 0$, so that $4k^2 - 1 - 6kt + 3t^2 \geq 4k^2 - 1$, and
$\psi_\nu^{[0]}$ does not vanish for $k$ around one.
So $g_\nu^{[0]}$ at $z \leq 0$ has no pole at $k = 1$, and by induction with~\eqref{eq:gTVint}, neither
have the higher orders, nor $R_\nu^{\rm bounce}$.
By contrast, the product $\psi_\nu^{[0]}(z) \psi_\nu^{[0]}(-z)$ of~\eqref{Gdef}, which connects the two
sides of the wall, has a pole at $k = 1$ in its second term.

Next, we show the second property, that $R_\nu^{\rm bounce}$ vanishes at the zero mode.
The translational zero mode $\bar\rho^{(D-1)/2} \, {\rm d}\varphi/{\rm d}\bar\rho$ solves the
fluctuation equation at $\nu = \nu_1$.
It is regular at the origin and vanishes at infinity, so $\psi_\nu$ and $\psi_\nu^\infty$ are both
proportional to it.
Then $g_\nu = g_\nu^\infty$, and the first factor in~\eqref{eq:Rbounce} vanishes at $\nu = \nu_1$ for any
$\Delta$.
We need the same statement for the expansion at fixed $y$.
The orbital term contains $\nu$ only through $\nu^2/\bar\rho^2 = r_0^2 y^2/(\Delta \bar\rho)^2$, with
$y^2 = \nu^2 \Delta^2/r_0^2$.
The expansion at fixed $y$ keeps this term at leading order, while the expansion at fixed $\nu$ counts it
as order $\Delta^2$.
Otherwise, the two use the same equations and conditions.
In particular, by~\eqref{eq:Rbounceeven}, $R_\nu^{\rm bounce}$ depends only on $g_\nu$ at $z \leq 0$,
which in both expansions is fixed by the condition that $\psi_\nu$ is proportional to $\psi_{\nu \rm TV}$
deep inside the bubble.
Since the coefficients of the expansion at fixed $y$ are regular in $y^2$, setting
$y^2 = \nu_1^2 \Delta^2/r_0^2$ in each of them and expanding again in $\Delta$ only reorders the terms,
and gives the expansion at fixed $\nu = \nu_1$.
Hence the series $R_\nu^{\rm bounce}$ vanishes at $y^2 = \nu_1^2 \Delta^2/r_0^2$.
For example, at order $\Delta^2$, we have $R_\nu^{\rm bounce} = R_\nu^{\rm bounce [0]} + \Delta^2 R_\nu^{\rm bounce [2]}$,
and with~\eqref{eq:RhatLO} the condition reads
\begin{equation}
  R_\nu^{\rm bounce} \Big|_{y^2 = \nu_1^2 \Delta^2/r_0^2}
  = \frac{\nu_1^2 \Delta^2}{6 r_0^2} + \Delta^2 R_\nu^{\rm bounce [2]} \Big|_{y = 0} + {\cal O}(\Delta^4) = 0 \, .
\end{equation}
Then $\ln R_\nu^{\rm bounce}$ contains
\begin{equation}
  \Delta^2 \, \frac{R_\nu^{\rm bounce [2]}}{R_\nu^{\rm bounce [0]}}
  \simeq \Delta^2 \, \frac{- \nu_1^2/(6 r_0^2)}{y^2/6} = - \frac{\nu_1^2 \Delta^2}{r_0^2 \, y^2}
\end{equation}
at small $y$, which is the pole of $F_2$ in~\eqref{eq:F2f-2}.

Finally, we combine the two properties.
Since each coefficient $R_\nu^{\rm bounce [2n]}$ is regular in $y^2$, its difference from its value at
$y^2 = \nu_1^2 \Delta^2/r_0^2$ is $y^2 - \nu_1^2 \Delta^2/r_0^2$ times a function that is regular in
$y^2$.
We multiply these differences by $\Delta^{2n}$ and sum over $n$.
The values at $y^2 = \nu_1^2 \Delta^2/r_0^2$ add up to zero, by the zero mode, so $R_\nu^{\rm bounce}$
is $y^2 - \nu_1^2 \Delta^2/r_0^2$ times a series in $\Delta$ whose coefficients are regular at $y = 0$.
By~\eqref{eq:RhatLO}, its leading coefficient is $R_\nu^{\rm bounce [0]}/y^2$, which does not vanish
there.
Taking the logarithm of~\eqref{eq:RnuHat}, we get
\begin{equation} \label{eq:lnRzero}
\begin{split}
  \ln R_\nu &= - \nu \ln \frac{m_{\rm TV}}{m_{\rm FV}}
  + \ln \left[ r \, I_\nu(m_{\rm TV} R_b) \, K_\nu(m_{\rm FV} R_b) \right]
  + \ln \frac{R_\nu^{\rm bounce}}{y^2 - \nu_1^2 \Delta^2/r_0^2}
  \\
  & \quad + \ln y^2 - \sum_{n \geq 1} \frac{\Delta^{2n}}{n} \left( \frac{\nu_1}{r_0 \, y} \right)^{2n} .
\end{split}
\end{equation}
We now read off the term of order $\Delta^{2n}$, with $n \geq 1$, term by term.
In the first term, $\ln (m_{\rm TV}/m_{\rm FV})$ contains only odd powers of $\Delta$, since the two
masses go into each other when $\Delta$ changes sign, see App.~\ref{app:bounce}.
With $\nu = r_0 y/\Delta$, the first term therefore gives at order $\Delta^{2n}$ the term linear in $y$
\begin{equation}
  - r_0 \, y \left[ \ln \frac{m_{\rm TV}}{m_{\rm FV}} \right]_{\Delta^{2n+1}} \, .
\end{equation}
The coefficients of the next two terms are regular in $y^2$, so they give only even powers of $y$.
The term $\ln y^2$ belongs to $F_0$, and the sum gives the pole $- \frac1n (\nu_1/r_0 y)^{2n}$.
Altogether,
\begin{equation} \label{eq:F2nResult}
\begin{split}
  F_{2n}(y \sim 0) &= - \frac{1}{n} \left( \frac{\nu_1}{r_0 \, y} \right)^{2n} + f_1^{[2n]} \, y
  + \sum_{j \geq 0} f_{2j}^{[2n]} \, y^{2j} \, ,
  \\
  f_1^{[2n]} &= - r_0 \left[ \ln \frac{m_{\rm TV}}{m_{\rm FV}} \right]_{\Delta^{2n+1}} \, ,
\end{split}
\end{equation}
which is~\eqref{eq:F2ny0}.
So every $F_{2n}$ with $n \geq 1$ has a single pole $y^{-2n}$, which comes from the zero modes, a single odd
power of $y$, which comes from the condition at the origin, and otherwise only even powers of $y$.

%
\section{Residues} \label{app:SummaryD234}

In this Appendix, we collect all the residues that enter into the Mellin sum for the low $D=2,3,4$
dimensions.

{\bf Two dimensions.}
The UV double poles at $s = 1$ follow from~\eqref{eq:ResDm1D}, the one at $s = 0$ from~\eqref{eq:ResF0s0D}, 
and the simple poles from~\eqref{eq:ResSimple},
\begin{align} \nonumber
  {\cal R}^{[0]}_{1,2} &= \frac{2 r_0}{\Delta} \left( \text{FP}_{1,2}^{[0]} - f_{-1}^{[0]} \left(
    \gamma_E - 1 - \ln \frac{\Delta}{r_0} \right) \right) \, ,
  \\ \nonumber
  {\cal R}^{[2]}_{1,2} &= \Delta \left( \frac{19 - 6 \pi^2}{6} \left(
    1 - \gamma_E + \ln \frac{\Delta}{r_0} \right) + \frac{2}{3} \text{FP}^{[2]}_{1,2} \right) \, ,
  \\ \nonumber
  {\cal R}^{[0]}_{0,2} &= - 6 \ln \frac{\Delta}{r_0} + 2 \ln (2 \pi) - 3 \left( 1 - \ln 12 \right) \, , \qquad
  {\cal R}^{[2]}_{0,2} = -3 f_0^{[2]} \Delta^2 \, ,
  \\ \label{eq:ResD2}
  {\cal R}^{[0]}_{-1,2} &= \frac{13 \Delta}{2} \, , \qquad {\cal R}^{[0]}_{-2,2} = -12 \, \Delta^2 \, , \qquad
  {\cal R}^{[2]}_{2,2} = 2 - \frac{\pi^2}{3} \, .
\end{align}
The coefficients and $\zeta$ values are those of Table~\ref{tab:inputs}, with $Z_2(p) = 2 \zeta(p, 2)$.
The finite part next to the double pole of $F_2^*$ contains $F_{2\psi}^*$ at $s = 1$,
\begin{align} \nonumber
  \text{FP}^{[2]}_{1,2} &=\frac{191}{2} + 3 \pi^2 + \left(\frac{19}{4} - \frac{3\pi^2}{2} \right)
  \ln 2 + \frac{82 \sqrt3\pi}{3} - \frac{\sqrt 3 \pi^3}{2} - \frac{2385\pi}{32} + F_{2\psi}^*(1) \, ,
  \\ \label{eq:FP21D2}
  F_{2\psi}^*(1) &= 9 \int_1^\infty \dd k \, \frac{\left( 5 - 8 k^2 \right)^2 \psi'(2k)}{k \sqrt{k^2-1}
  \left( 4 k^2 - 1 \right)^2} \simeq 10.62 \, ,
\end{align}
where we put $r_0 = 1/3$ in~\eqref{eq:F2psistar}\footnote{Even here, one can
get a nice closed form envelope for the integral by using
$1/z + 1/(2z^2) + 1/(6 z^3) - 1/(30 z^5) < \psi'(z) < 1/z + 1/(2 z^2) + 1/(6 z^3)$.
The upper boundary is then given by $U_2 = 1357/8 + 2385 \pi/32 - 289 \sqrt3 \pi/4$,
and the lower boundary is $L_2 = U_2 - 915/120 + 42 \sqrt 3 \pi/30$, which differ by only 0.7 permille.
}.
These enter into $\Sigma_2$ of~\eqref{eq:Sigma2Assembly} order by order in $\Delta$
\begin{align}
  \Sigma_2 \big|_{\Delta^{-1}} &= {\cal R}^{[0]}_{1,2} + \tilde I_1^{[0]} - 2 I_1^{[0]}
  = -\frac{18 - \pi \sqrt3}{9 \Delta} - \frac{5}{3 \Delta} \ln \frac{\mu}{m} \, ,
  \\
  \Sigma_2 \big|_{\Delta^0} &= {\cal R}^{[0]}_{0,2} + {\cal R}^{[2]}_{2,2} + \Sigma^{\text{zm}}_2 
  + \ln |R_{\nu_0}| + 2 \ln (m^2 R'_{\nu_1}) = -4 \ln \Delta + \ln \frac{\pi^2}{81} \, ,
  \\
  \begin{split}
  \Sigma_2 \big|_{\Delta^1} &= {\cal R}^{[0]}_{-1,2} + {\cal R}^{[2]}_{1,2} 
  + \Delta^2 \left( \tilde I_1^{[2]} - 2 I_1^{[2]} \right) + 2 \ln (m^2 R'_{\nu_1})
  \\
  &= \Delta \left[ \frac{287}{4} - \frac{795 \pi}{16} + \frac{164 \sqrt3 \pi}{9} - 
  \frac{\sqrt3 \pi^3}{3} + \frac23 F_{2\psi}^*(1) + \left( \frac{19}{6} - \pi^2 \right)
  \ln \frac{\mu}{m} \right] \, ,
  \end{split}
  \\
  \begin{split} \label{eq:Sigma2Delta2}
  \Sigma_2 \big|_{\Delta^2} &= {\cal R}^{[0]}_{-2,2} + {\cal R}^{[2]}_{0,2} + \ln |R_{\nu_0}| 
  + 2 \ln (m^2 R'_{\nu_1})
  \\ 
  &= \left( -12 - 3 f_0^{[2]} + f_0^{[2]} + \frac{141}{4} - 9 \pi^2 \right) \Delta^2
  = \left( 20 - 6 \pi^2 \right) \Delta^2 \, .
  \end{split}
\end{align}

{\bf Three dimensions.}
At $s = 2$ the pole of $Z_3$ is simple for $F_0^*$, which is regular there, and double for $F_2^*$, where it
meets the zero-mode pole.
From~\eqref{eq:ResDm1D}, \eqref{eq:ResSimple} and~\eqref{eq:ResF0s0D} we get
\begin{align} \nonumber
  {\cal R}^{[0]}_{2,3} &= \frac{2 r_0^2 F_0^*(2)}{\Delta^2} = \frac{20 + 9 \ln 3}{27 \Delta^2} \, , \qquad
  {\cal R}^{[0]}_{1,3} = - \frac{8 r_0}{\Delta} \, , \qquad {\cal R}^{[0]}_{-1,3} = 10 \frac{\Delta}{r_0} \, ,
  \\ \nonumber
  {\cal R}^{[0]}_{0,3} &= -4 \zeta'(-1, 5/2) - \frac{47}{6} \ln \frac{\Delta}{r_0} - \frac{47}{12} \left( 2 - \ln 12\right) \, ,
  \\ \label{eq:ResD3}
  {\cal R}^{[2]}_{2,3} &= \frac{8}{9} \text{FP}_{2,3}^{[2]} + \frac{9}{2} \left(
  \frac{8}{3} - \gamma_E - 2 \ln 2 + \ln \frac{\Delta}{r_0} \right) \, , \qquad
  {\cal R}^{[2]}_{1,3} = \frac{16}{3} \Delta \, .
\end{align}
The finite part of $F_2^*$ next to its pole at $s = 2$ contains $F_{2\psi}^*$ at $s = 2$ and $r_0 = 2/3$,
\begin{align} \nonumber
  \text{FP}_{2,3}^{[2]} &= \frac{1124 + 2106 \ln 2 - 2259 \ln 3
  + 9 \pi^2 (4 - 15 \ln 3)}{96} + F_{2\psi}^*(2) \, ,
  \\ \label{eq:FPF2D3s2}
    F_{2\psi}^*(2) &= 36\int_1^\infty \dd k \, \frac{\left( k^2 - 1 \right)^2 \psi'(2k)}{
    k \left( 4 k^2 - 1 \right)^2} \simeq 0.707 \, .
\end{align}
Here $r_0 = 2/3$ makes the numerator in~\eqref{eq:F2psi} vanish at $k = 1$, which is the factor $(k^2 - 1)^2$ above,
and the $\psi'$ piece consequently starts at ${\cal O}(y^4)$ in the IR expansion.
Its MT therefore has no poles at $s = 0, -2$.
At the same time
\begin{align}
  p_s(0) &= - 6 \left( 3r_0 - 2 \right)^2 \, , & p_s(-2) &= -4 \left( 3 r_0 - 2 \right) \left( 9 r_0 - 2 \right) \, ,
\end{align}
both vanish at $r_0 = 2/3$.
Consequently, the residues $f_0^{[2]}$ and $f_2^{[2]}$ come entirely from the first term in~\eqref{eq:F2star}.
The poles of the complete transform remain; it is only the contributions from the cosecant and $\psi'$ terms
that disappear.
In $D = 3$ these poles lie outside the contour, because they would contribute only from ${\cal O}(\Delta^2)$ on.

Putting these into~\eqref{eq:Sigma3Assembly} order by order gives
\begin{align} \label{eq:Sigma3Orderm21}
  \Sigma_3 \big|_{\Delta^{-2}} &= {\cal R}^{[0]}_{2,3} = \frac{20 + 9 \ln 3}{27 \Delta^2} \, ,
  \qquad
  \Sigma_3 \big|_{\Delta^{-1}} = {\cal R}^{[0]}_{1,3} - 4 I_1^{[0]} = 0 \, ,
  \\ 
  \Sigma_3 \big|_{\Delta^0} &= {\cal R}^{[0]}_{0,3} + {\cal R}^{[2]}_{2,3} + \Sigma^{\text{zm}}_3 + \ln |R_{\nu_0}| + 3 \ln (m^2 R'_{\nu_1})
  \\ \nonumber
  &= - \frac43 \ln\Delta + \frac{407}{27} + \frac{\pi^2}{3} + \frac{62}{3} \ln 2
  - \left( \frac{76}{3} + \frac{5 \pi^2}{4} \right) \ln 3 - 4\zeta'(-1) + \frac89 F_{2\psi}^*(2) \, ,
  \\ \label{eq:Sigma3Order1}
  \Sigma_3 \big|_{\Delta^1} &= {\cal R}^{[0]}_{-1,3} + {\cal R}^{[2]}_{1,3} - 4 \Delta^2 I_1^{[2]} + \ln |R_{\nu_0}| + 3 \ln (m^2 R'_{\nu_1})
  \\ \nonumber
  &= \left( 15 + \frac{16}{3} - \frac{16}{3} - \frac32 - \frac{27}{2} \right) \Delta = 0 \, .
\end{align}

{\bf Four dimensions.}
The UV double poles at $s = 3$ follow from~\eqref{eq:ResDm1D}, the one at $s = 0$ from~\eqref{eq:ResF0s0D}, 
and the simple poles from~\eqref{eq:ResSimple},
\begin{align} \nonumber
  {\cal R}^{[0]}_{3,4} &= \frac{1}{\Delta^{3}} \left( \text{FP}_{3,4}^{[0]} + \frac{3}{8} \left(\psi(3) + \ln \Delta \right) \right) \, ,
  \\ \nonumber
  {\cal R}_{3,4}^{[2]} & = \frac{1}{\Delta} \left( \text{FP}_{3,4}^{[2]} -\frac{
    3( 9 + 4 \pi^2 )}{16} \left( \psi(3) + \ln \Delta \right) \right) \, ,
  \\ \nonumber
  {\cal R}^{[0]}_{0,4} &= -2 \zeta'\left( -2, 3 \right) - 10 \ln \Delta - 5 \left( 3 - \ln 12 \right) \, ,
  \\ \label{eq:ResD4}
  {\cal R}^{[0]}_{1,4} &= - \frac{37}{8 \Delta} \, , \qquad {\cal R}_{2,4}^{[2]} = - 4 \zeta(0,3) = 10 \, .
\end{align}
The finite part next to the double pole of $F_2^*$ contains $F_{2\psi}^*$ at $s = 3$ and $r_0 = 1$,
\begin{align} \nonumber
  \text{FP}_{3,4}^{[2]} &=
  \frac{-1047 - 324 \ln2 + 810 \pi - 368 \sqrt3 \pi + 32 \sqrt3 \pi^3 - 48 \pi^2 -
  144 \pi^2 \ln2}{192}
  \\ \nonumber
  & \quad + F_{2\psi}^*(3) \, ,
  \\ \label{eq:FPF2D4s3}
    F_{2\psi}^*(3) &= 9 \int_1^\infty \dd k\, \frac{\sqrt{k^2-1}\,\psi'(2k)} {k(4k^2-1)^2} \simeq 0.0628 \, .
\end{align}
Here $r_0 = 1$ makes the large-$k$ tail of the integrand in~\eqref{eq:F2psistar} start only at $k^{s-8}$, so
$F_{2\psi}^*$ has no poles at $s = 3, 4, 5, 6$.
Consistently, $p_s(4) = p_s(6) = 0$ at $r_0 = 1$, so the corresponding cosecant poles are absent as well.
The odd UV poles at $s = 3, 5$ remain in the first term of~\eqref{eq:F2star}.
Their residues, such as $f_{-3}^{[2]}$, can therefore be obtained in closed form, while the finite parts, such as
$\text{FP}^{[2]}_{3,4}$, also receive the regular contribution $F_{2\psi}^*(3)$ from the convergent integral~\eqref{eq:F2psistar}.
The same pole families describe $F_2^*$ in higher dimensions, with some individual poles removed by zeros of their residues.

Putting these into~\eqref{eq:Sigma4Assembly} order by order gives
\begin{align} \nonumber
  \Sigma_4 \big|_{\Delta^{-3}} &= {\cal R}^{[0]}_{3,4} + \tilde I_3^{[0]} - \frac32 I_3^{[0]}
  = \frac{1}{\Delta^3} \left( \frac{27 - 2 \sqrt3 \pi}{48} + \frac38 \ln \frac{\mu}{m} \right) \, ,
  \\ \nonumber
  \Sigma_4 \big|_{\Delta^{-1}} &= {\cal R}^{[0]}_{1,4} + {\cal R}^{[2]}_{3,4} + \Delta^2 \tilde I_3^{[2]} - 3 I_1^{[0]}
  - \frac32 \Delta^2 I_3^{[2]}
  \\ \nonumber
  &= \frac{1}{\Delta} \left( - \frac{129}{16} - \frac{9 \pi^2}{8} + \frac{135 \pi}{32} - \frac{23 \sqrt3 \pi}{12}
  + \frac{\sqrt3 \pi^3}{6} + F_{2\psi}^*(3) - \frac{3(9+4\pi^2)}{16} \ln \frac{\mu}{m} \right) \, ,
  \\ \label{eq:Sigma4Orders}
  \Sigma_4 \big|_{\Delta^0} &= {\cal R}^{[0]}_{0,4} + {\cal R}^{[2]}_{2,4} + \Sigma^{\text{zm}}_4 + \ln |R_{\nu_0}| + 4 \ln (m^2 R'_{\nu_1})
  = -8 \ln \Delta + 4 \ln \frac{\pi}{2} + \frac{\zeta(3)}{2\pi^2} \, .
\end{align}
The UV logarithms of $\Delta$ and the $\gamma_E$ terms cancel at ${\cal O}(\Delta^{-3})$ and ${\cal O}(\Delta^{-1})$,
together with all the $\ln 2$ terms at ${\cal O}(\Delta^{-1})$, and the coefficient of $\ln \Delta$ collects $-10$
from ${\cal R}_{0,4}$ and $2$ from $\ln |R_{\nu_0}|$, in agreement with~\eqref{eq:mpover2}.

%
\begin{table}[t]
  \centering
  \small
  \renewcommand{\arraystretch}{1.35}
  \begin{tabular}{l|c|c|c}
    & $D = 2$ & $D = 3$ & $D = 4$
    \\ \hline
    $r_0$, \ $x = \Delta/r_0$ & $1/3$, \ $3\Delta$ & $2/3$, \ $3\Delta/2$ & $1$, \ $\Delta$
    \\
    $\nu_0$, \ $\nu_1$, \ $\nu_2$ & $0$, \ $1$, \ $2$ & $1/2$, \ $3/2$, \ $5/2$ & $1$, \ $2$, \ $3$
    \\
    $\delta_D$ & $2$  & $2$ & $1$ 
    \\
    contour $c$ & $5/2$ & $5/2$ & $7/2$
    \\
    poles of $F_0^*$ inside & $1, 0, -1, -2$ & $2, 1, 0, -1$ & $3, 1, 0$
    \\
    poles of $F_2^*$ inside & $2, 1, 0$ & $2, 1$ & $3, 2$
    \\ \hline
    $f_{-3}^{[0]}$, \ $f_{-1}^{[0]}$ & --, \ $-5/2$ & --, \ $-2$ & $3/8$, \ $-3/2$
    \\
    $f_1^{[0]}$, \ $f_2^{[0]}$ & $-1$, \ $2/3$ & $-2$, \ -- & --, \ --
    \\
    $\text{FP}^{[0]}_{D-1,D}$ & $-\frac{11}{4} - \frac52 \ln 2 + \frac{\pi \sqrt3}{6}$
    & $F_0^*(2) = \frac56 + \frac38 \ln 3$ & $\frac{3}{32} + \frac38 \ln 2 - \frac{\pi \sqrt3}{24}$
    \\
    $f_{-3}^{[2]}$, \ $f_{-2}^{[2]}$ & --, \ $-9$ & --, \ $-81/16$ & $-\frac{3(9+4\pi^2)}{16}$, \ $-4$
    \\
    $f_{-1}^{[2]}$, \ $f_0^{[2]}$ & $\frac{19 - 6\pi^2}{4}$, \ $\frac{13}{8} - \frac{3\pi^2}{2}$ & $2$, \ -- & --, \ --
    \\ \hline
    $\psi(\nu_2)$ & $1 - \gamma_E$ & $\frac83 - \gamma_E - 2 \ln 2$ & $\frac32 - \gamma_E$
    \\
    $\zeta(-2, \nu_2)$ & $-1$ & $-\frac52$ & $-5$
    \\
    $\zeta(-1, \nu_2)$ & $-\frac{13}{12}$ & $-\frac{47}{24}$ & $-\frac{37}{12}$
    \\
    $\zeta(0, \nu_2)$ & $-\frac32$ & $-2$ & $-\frac52$
    \\
    $\zeta'(2 - D, \nu_2)$ & $-\frac12 \ln 2\pi$ & $\frac32 \ln 3 - \frac{49}{24} \ln 2 - \frac12 \zeta'(-1)$
    & $4 \ln 2 - \frac{\zeta(3)}{4 \pi^2}$
    \\
    $\zeta(2, \nu_2)$ & $\frac{\pi^2}{6} - 1$ & -- & --
  \end{tabular}
  \caption{Inputs for the sums in $D = 2, 3, 4$: the radius $r_0$ and the Mellin variable $x$, 
  the first three multipoles, the degeneracy $d_\nu = \delta_D \nu^{D-2}$ and the renormalized 
  part in~\eqref{eq:Itildedef}, the contour and the poles
  it encloses, the coefficients $f_{-p}^{[2n]}$ of $y^{-p}$ in $F_{2n}$ with the finite parts 
  of $F_0^*$ at $s = D - 1$ (in $D = 3$ the regular value $F_0^*(2)$), and the values of $\psi$ 
  and of the Hurwitz $\zeta$ at $\nu_2$.
  A dash marks an entry that does not enter.}  
  \label{tab:inputs}
\end{table}

\newpage
\bibliographystyle{JHEP} 
\bibliography{bibnote}

\end{document}